\documentclass[journal,onecolumn,10pt,draftcls]{IEEEtran}
\usepackage[T1]{fontenc}
\usepackage{amsmath,amssymb,bm}
\usepackage{empheq}
\usepackage{bbm}
\usepackage{cite}
\usepackage{graphicx,xcolor}
\usepackage[caption=false,font=footnotesize]{subfig}
\usepackage{needspace}
\usepackage[hidelinks]{hyperref}
\allowdisplaybreaks[1]
\newcommand{\rv}[1]{\bm{\mathsf{#1}}}  
\newtheorem{theorem}{Theorem}
\newtheorem{proposition}{Proposition}
\newtheorem{lemma}{Lemma}
\newtheorem{corollary}{Corollary}
\newtheorem{definition}{Definition}
\newtheorem{remark}{Remark}

\begin{document}
\title{\huge Diversity, Multiplexing, and Sensing: A Fundamental Tradeoff in Integrated Sensing and Communications}
\author{Dongsheng Peng, Lei Yu, Ping Chen, and Jun Chen
  \thanks{Dongsheng Peng and Ping Chen are with the School of Information and Communication Engineering, and also with the State Key Laboratory of Extreme Environment Optoelectronic Dynamic Measurement Technology and Instrument, North University of China, Taiyuan 030051, China (e-mail: b20240518@st.nuc.edu.cn; chenping@nuc.edu.cn).}
  \thanks{Lei Yu is with the School of Statistics and Data Science, LPMC, KLM-DASR, and LEBPS, Nankai University, Tianjin 300071, China (e-mail: leiyu@nankai.edu.cn).}
  \thanks{Jun Chen is with the Department of Electrical and Computer Engineering, McMaster University, Hamilton, ON L8S 4K1, Canada (e-mail: chenjun@mcmaster.ca).}
}
\maketitle
\begin{abstract}
Integrated sensing and communications (ISAC), envisioned as a key technology for next-generation wireless networks, employs a common waveform to simultaneously convey information and estimate the environmental state. We show that, over multiple-input multiple-output (MIMO) quasi-static fading channels, sharing this waveform gives rise to a fundamental tradeoff among diversity, multiplexing, and sensing. For a given multiplexing gain~$r$ and sensing gain~$s$, we derive upper and lower bounds on the diversity gain~$d$ and prove that they match whenever the block length is at least the total number of transmit and communication receive antennas, thereby characterizing the optimal diversity gain~$d^\star(r,s)$ exactly. In this regime, $d^\star(r,s)$ is piecewise linear in~$r$ for every~$s$.
\end{abstract}

\section{Introduction}\label{sec:intro}

Emerging applications such as autonomous driving, the low-altitude economy, and intelligent manufacturing place new demands on wireless networks, which must not only convey information reliably but also sense the environment accurately. Integrated sensing and communications (ISAC)~\cite{Liu2022JSAC,LiuA2022Survey} accomplishes both tasks with a shared hardware platform and a common transmit waveform, thereby improving spectral, energy, and hardware efficiency. However, sensing and communication (S\&C) differ in their functional requirements and performance metrics, and reconciling the two within a unified signal design is a fundamental problem in ISAC. Characterizing the performance tradeoff between S\&C is therefore essential to understanding the fundamental limits of ISAC systems and to guiding their design.

From an information-theoretic perspective, Kobayashi et al.~\cite{Kobayashi2018ISIT} modeled monostatic ISAC as a memoryless state-dependent channel with generalized feedback, over which the transmitter sends a message while estimating the channel state from the generalized feedback signal. For independent and identically distributed (i.i.d.) states, they characterized the optimal tradeoff between the communication rate and the sensing distortion through the capacity--distortion function $C(D)$. This framework was later extended to multiple-access~\cite{Kobayashi2019MAC} and broadcast~\cite{Ahmadipour2021BC,Ahmadipour2024TIT} channels.

\begin{figure}[!t]
	\centering
	\includegraphics[width=0.6\linewidth]{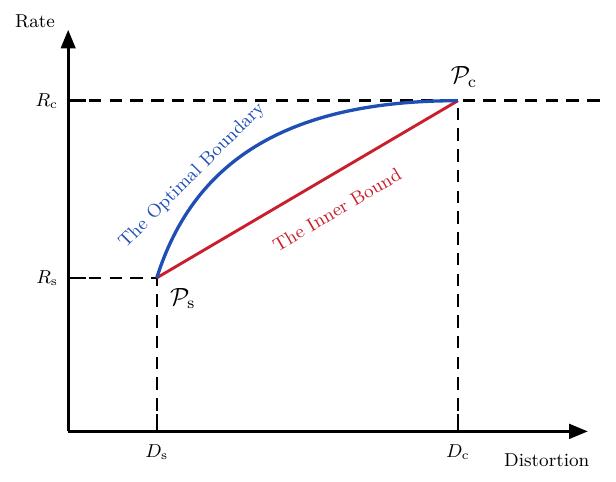}
	\caption{Distortion--rate region.}
	\label{fig:rd_region}
\end{figure}
Xiong et al.~\cite{Xiong2023TIT} extended the framework of~\cite{Kobayashi2018ISIT} to multiple-input multiple-output (MIMO) Gaussian channels, adopted the Cram\'er--Rao bound (CRB) as the sensing metric, and characterized the S\&C tradeoff through the CRB--rate region. Fig.~\ref{fig:rd_region} illustrates the basic structure of such regions, with a general sensing distortion on the horizontal axis. The optimal tradeoff boundary is delimited by the sensing-optimal corner point $\mathcal{P}_{\mathrm{s}}$ and the communication-optimal corner point $\mathcal{P}_{\mathrm{c}}$. Under the CRB metric, $\mathcal{P}_{\mathrm{c}}$ is achieved by Gaussian signaling, whereas $\mathcal{P}_{\mathrm{s}}$ is asymptotically achieved at high signal-to-noise ratio (SNR) by signals uniformly distributed over the Stiefel manifold. The gap between the two corner points reflects a two-fold S\&C tradeoff: the subspace tradeoff (ST), which concerns the allocation of transmit resources between the sensing and communication subspaces, and the deterministic--random tradeoff (DRT), which arises because sensing favors signals with a deterministic sample covariance matrix, whereas communication relies on signal randomness to convey information. Time sharing between the two corner-point schemes yields an inner bound connecting them, and the optimal boundary lies on or above this inner bound. Away from the corner points, however, the optimal boundary is generally difficult to characterize exactly. Wang et al.~\cite{Wang2026TIT} adopted the minimum mean-squared error (MMSE) as the sensing distortion metric and studied the optimal boundary of the MMSE--rate region. Using the calculus of variations, they derived a necessary condition for Pareto-optimal input distributions, proved that, except at $\mathcal{P}_{\mathrm{c}}$, no continuous distribution with full support satisfies this condition, and proposed a Blahut--Arimoto-type algorithm to approximate the boundary numerically. They also showed that the ST and the DRT persist under the MMSE metric.

Most representative information-theoretic studies of ISAC~\cite{Kobayashi2018ISIT,Ahmadipour2024TIT,Xiong2023TIT,Wang2026TIT,Chen2026TCOM,Peng2026Bistatic,Yang2026Noncoherent} measure communication performance by the ergodic rate or by the rate achievable for a given channel realization, and require the error probability to vanish as the code length grows; consequently, they do not capture transmission reliability under quasi-static fading. In a quasi-static fading channel, the channel remains constant over an entire codeword. When the instantaneous channel realization cannot support the required transmission rate, reliable decoding is impossible even with optimal coding. The higher the transmission rate, the more likely this event becomes, which gives rise to a tradeoff between rate and reliability. Zheng and Tse~\cite{Zheng2003TIT} characterized this relation at high SNR through the diversity--multiplexing tradeoff (DMT), where the multiplexing gain $r$ is the slope of the rate versus $\log\mathrm{SNR}$, and the diversity gain $d$ is the SNR exponent of the error probability. For a Rayleigh-fading MIMO channel with $M$ transmit and $N_{\mathrm{c}}$ receive antennas, when the block length satisfies $T\geq M+N_{\mathrm{c}}-1$,\footnote{This condition stems from the Gaussian random-coding achievability proof of Zheng and Tse. Lattice space--time codes~\cite{ElGamal2004TIT}, explicit space--time codes based on cyclic division algebras~\cite{Elia2006TIT}, and approximately universal codes~\cite{Tavildar2006TIT} were subsequently shown to achieve the optimal DMT as well; among these results, that of~\cite{Elia2006TIT} requires only that the block length be at least the number of transmit antennas $M$.} the optimal DMT curve $d^\star(r)$ is the piecewise-linear function connecting the points
\begin{align}
  \big(k,\,(M-k)(N_{\mathrm{c}}-k)\big),
  \label{eq:zt_dmt}
\end{align}
where $k=0,1,\ldots,\min\{M,N_{\mathrm{c}}\}$. In ISAC systems, however, the transmitted signal must also satisfy a sensing performance constraint, which may alter the classical DMT. This raises a natural question: what is the fundamental tradeoff among diversity, multiplexing, and sensing once a sensing constraint is introduced into the classical DMT framework?

Viewed in the context of Fig.~\ref{fig:rd_region}, prior DMT studies have primarily focused on the two extremes of the S\&C tradeoff. At the communication-optimal end $\mathcal{P}_{\mathrm{c}}$, the classical DMT considers communication performance only. Chen et al.~\cite{Chen2026arXiv} further examined the performance of DMT-optimal space--time codes in single-target detection and defined the sensing diversity order as the SNR exponent of the miss-detection probability. They proved that a class of DMT-optimal space--time codes, such as perfect codes, has no sensing blind spots and can therefore achieve the optimal DMT and the maximum sensing diversity order simultaneously. At the sensing-optimal end $\mathcal{P}_{\mathrm{s}}$, Du et al.~\cite{Du2026arXiv} studied the DMT of MIMO ISAC systems under the sensing-optimal constraint. In this case, every codeword lies on a generalized Stiefel manifold, and they exploited the geometry of this manifold to derive an upper bound on the DMT. In a follow-up work~\cite{Du2026SDMT}, Du et al. proved that this upper bound is achievable for sufficiently large block lengths and studied the three-way tradeoff between the two ends by relaxing the sensing constraint. However, this work still requires all codewords to share the same deterministic sample covariance matrix at each SNR; it therefore captures only the ST and not the DRT. Even when the sensing constraint is fully relaxed, a gap caused by the DRT remains between the resulting tradeoff and the classical DMT. Hence, the entire transition region between the classical DMT and the DMT under the sensing-optimal constraint has yet to be characterized.

To address this question, we study the fundamental tradeoff among diversity, multiplexing, and sensing at high SNR, taking the estimation of the full target response matrix (TRM) as the sensing task. We introduce the sensing gain $s$, establish a unified analytical framework for the diversity--multiplexing--sensing tradeoff (DMST), and characterize the diversity gain $d$ for given $r$ and $s$. As $s$ increases from $0$ to $1$, the optimal diversity--multiplexing curve transitions continuously from the classical DMT of Zheng and Tse~\cite{Zheng2003TIT} to the DMT under the sensing-optimal constraint studied by Du et al.~\cite{Du2026arXiv}, and it remains unchanged for $s\geq 1$. Our main contributions are summarized as follows.
\begin{enumerate}
\item \textbf{Sensing gain.} We define the sensing gain $s$ as the SNR exponent of the normalized gap between the actual and optimal sensing distortions. This definition accommodates a variety of common sensing metrics, including the MMSE, the Bayesian CRB (BCRB), the sensing mutual information, and the logarithmic loss. For the estimation of the full TRM, the sensing-optimal covariance matrix tends to the identity matrix at high SNR, in agreement with the isotropic input preferred by communication; hence, the ST vanishes, and only the DRT remains between S\&C. We further prove that, for $s\in(0,1]$, achieving a sensing gain of $s$ requires the sample covariance matrices of almost all codewords to concentrate, in the SNR-exponent sense, within a neighborhood of radius $\mathrm{SNR}^{-s/2}$ around the sensing-optimal covariance matrix, thereby translating the sensing requirement into a geometric constraint on the transmit signal space.

\item \textbf{Characterization of the optimal DMST.} For given $r$ and $s$, we derive upper and lower bounds on the diversity gain $d$ and prove that they match when $T\geq M+N_{\mathrm{c}}$, thereby obtaining the optimal diversity gain $d^\star(r,s)$. In this regime, $d^\star(r,s)$ is the optimal value of a linear program, and its piecewise-linear dependence on $r$ is characterized by a greedy algorithm. Furthermore, when $T\geq\max\{M+N_{\mathrm{c}},\,(M+N_{\mathrm{c}}+2)^2/16\}$, for every $s\in[0,1]$, $d^\star(\cdot,s)$ alternately connects the following two groups of corner points:
\begin{align}
  &\left(k-\frac{sk^2}{2T},\,(M-k)(N_{\mathrm{c}}-k)\right), \\
  &\left(k+s-\frac{s(k+1)^2}{2T},\,(M-k)(N_{\mathrm{c}}-k)-s(M+N_{\mathrm{c}}-1-2k)\right),
\end{align}
where the first group consists of the primary corner points, with $k=0,1,\ldots,\min\{M,N_{\mathrm{c}}\}$, and the second group consists of the intermediate corner points, with $k=0,1,\ldots,\min\{M,N_{\mathrm{c}}\}-1$. As $s$ increases from $0$ to $1$, $d^\star(\cdot,s)$ transitions continuously from the classical DMT to the DMT under the sensing-optimal constraint, and it remains unchanged for $s\geq 1$.

\item \textbf{Insights and extensions.} To shed light on the mechanism underlying the DMST, we specialize the system model to the scalar case and interpret the impact of the sensing constraint on diversity and multiplexing from three perspectives: sphere packing, $C(D)$, and constellation design. The preceding results concern the estimation of the full TRM, for which only the DRT exists between S\&C. In sensing tasks with a specific parametric structure, such as multi-target parameter estimation, the sensing-optimal signal may concentrate its energy on only a few spatial directions; the ST then reappears and interacts with the DRT, which makes the DMST more difficult to characterize. We provide a preliminary analysis of this case, which heuristically reveals the distinct effects of the ST and the DRT on the maximum diversity and multiplexing gains.
\end{enumerate}

The remainder of this paper is organized as follows. Section~\ref{sec:model} introduces the system model, defines the S\&C performance metrics, including the multiplexing, diversity, and sensing gains, and analyzes the geometric constraint that the sensing gain imposes on the sample covariance matrix. Section~\ref{sec:main} presents the main result, i.e., the optimal DMST, and then proves the upper bound on $d^\star(r,s)$, the lower bound, and the condition under which the two bounds match. Section~\ref{sec:discussion} interprets the mechanism underlying the DMST in the scalar case from several perspectives and discusses multi-target parameter estimation. Section~\ref{sec:conclusion} concludes the paper.

\subsection*{Notation}
We use $\mathsf{a}$, $\rv{a}$, and $\rv{A}$ to denote random scalars, vectors, and matrices, respectively, and $a$, $\bm{a}$, and $\bm{A}$ to denote their deterministic counterparts; sets are denoted by $\mathcal{A}$. The symbols $\mathbb{R}$ and $\mathbb{C}$ denote the fields of real and complex numbers, respectively, $\bm{I}_M$ denotes the $M\times M$ identity matrix, and $\bm{0}$ denotes an all-zero matrix or vector. The operator $\otimes$ denotes the Kronecker product; $(\cdot)^T$, $(\cdot)^*$, and $(\cdot)^H$ denote the transpose, complex conjugate, and conjugate transpose, respectively; and $[\bm{A}]_{i,:}$ denotes the $i$th row of $\bm{A}$. The operators $\operatorname{tr}(\cdot)$, $\det(\cdot)$, $\operatorname{rank}(\cdot)$, $\operatorname{vec}(\cdot)$, $\operatorname{col}(\cdot)$, and $\operatorname{diag}(\cdot)$ denote the trace, determinant, rank, vectorization, column space, and construction of a diagonal matrix, respectively. We use $\|\cdot\|_2$ for the Euclidean norm of a vector or the spectral norm of a matrix, and $\|\cdot\|_F$ for the Frobenius norm. The relation $\bm{A}\succeq\bm{B}$ ($\bm{A}\succ\bm{B}$) means that $\bm{A}-\bm{B}$ is positive semidefinite (positive definite), and $\lambda_i(\bm{A})$, $\lambda_{\max}(\bm{A})$, and $\lambda_{\min}(\bm{A})$ denote the $i$th largest, the largest, and the smallest eigenvalues of a Hermitian matrix $\bm{A}$, respectively. We write $(x)^+:=\max\{x,0\}$, which is applied entrywise to vectors, and $\mathbbm{1}\{\cdot\}$ for the indicator function. The notations $\Pr(\cdot)$, $\mathbb{E}_{\mathsf{x}}[\cdot]$, and $\operatorname{Cov}(\cdot)$ denote probability, expectation, and covariance, respectively. The circularly symmetric complex Gaussian distribution with mean $\bm{\mu}$ and covariance $\bm{\Sigma}$ is denoted by $\mathcal{CN}(\bm{\mu},\bm{\Sigma})$, the $M$-dimensional complex Wishart distribution with $T$ degrees of freedom and scale matrix $\bm{\Sigma}$ by $\mathcal{CW}_M(T,\bm{\Sigma})$, and the uniform distribution by $\operatorname{Unif}(\cdot)$. The function $\log(\cdot)$ denotes the natural logarithm, and $I(\cdot;\cdot)$, $H(\cdot)$, and $h(\cdot)$ denote the mutual information, discrete entropy, and differential entropy, respectively. We follow the exponential notation of~\cite{Zheng2003TIT}, with the convention $\log 0:=-\infty$. For a nonnegative function $f(\rho)$ and a positive function $g(\rho)$, $f(\rho)\,\dot{\leq}\,g(\rho)$ means that $\limsup_{\rho\to\infty}\frac{\log(f(\rho)/g(\rho))}{\log\rho}\leq 0$, and $\dot{\geq}$ and $\doteq$ are defined similarly. In particular, for $b\in\mathbb{R}$, $f(\rho)\doteq\rho^b$ means that $\lim_{\rho\to\infty}\frac{\log f(\rho)}{\log\rho}=b$. Finally, $f(\rho)\asymp g(\rho)$ means that $f(\rho)/g(\rho)$ is bounded and bounded away from zero for all sufficiently large $\rho$.

\section{System Model}\label{sec:model}

\subsection{Signal Model}

\begin{figure}[!t]
	\centering
	\includegraphics[width=0.6\linewidth]{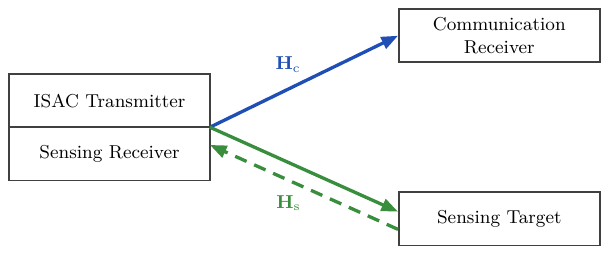}
	\caption{System model of monostatic MIMO ISAC.}
	\label{fig:system}
\end{figure}

Consider the monostatic MIMO ISAC system shown in Fig.~\ref{fig:system}. The ISAC transmitter (Tx) is equipped with $M$ transmit antennas, and the sensing and communication receivers (Rxs) are equipped with $N_{\mathrm{s}}$ and $N_{\mathrm{c}}$ receive antennas, respectively, with the sensing Rx colocated with the Tx. Within a transmission block of length $T$ ($T\geq M$), the Tx emits an ISAC signal $\rv{X}\in\mathbb{C}^{M\times T}$, which conveys information to the communication Rx and, after being reflected by the target, is received by the sensing Rx to estimate the environmental state. Owing to the colocation, $\rv{X}$ is known to the sensing Rx and can serve as the reference signal for sensing. The signals received at the communication Rx and the sensing Rx are respectively given by
\begin{subequations}
\begin{align}
  \rv{Y}_{\mathrm{c}} &= \sqrt{\frac{\rho_{\mathrm{c}}}{M}}\,\rv{H}_{\mathrm{c}}\rv{X} + \rv{Z}_{\mathrm{c}}, \label{eq:model_c}\\
  \rv{Y}_{\mathrm{s}} &= \sqrt{\frac{\rho_{\mathrm{s}}}{M}}\,\rv{H}_{\mathrm{s}}\rv{X} + \rv{Z}_{\mathrm{s}}, \label{eq:model_s}
\end{align}
\end{subequations}
where $\rv{H}_{\mathrm{c}}\in\mathbb{C}^{N_{\mathrm{c}}\times M}$ is the communication channel matrix. We consider a quasi-static Rayleigh fading channel, i.e., $\rv{H}_{\mathrm{c}}$ remains constant within a transmission block, and its entries are i.i.d. $\mathcal{CN}(0,1)$; $\rv{H}_{\mathrm{c}}$ is known to the communication Rx but not to the Tx. The matrix $\rv{H}_{\mathrm{s}}\in\mathbb{C}^{N_{\mathrm{s}}\times M}$ is the TRM to be estimated,\footnote{The TRM may have different parametric structures under different target models. We focus on the estimation of the full TRM without exploiting its specific parametric structure. Related target models can be found in~\cite{Tang2010TSP,Tang2019TSP}.} which remains constant within a transmission block and is modeled as a zero-mean random matrix.\footnote{We assume that the prior distribution of $\rv{H}_{\mathrm{s}}$ has a finite second moment ($\mathbb{E}[\|\rv{H}_{\mathrm{s}}\|_F^2]<\infty$), admits a probability density on $\mathbb{C}^{N_{\mathrm{s}}\times M}$ that satisfies the regularity conditions of the Bayesian information inequality~\cite{VanTrees2007}, and has a finite prior Fisher information matrix $\bm{J}_{\mathrm{P}}$ with respect to the vector formed by stacking the real and imaginary parts of $\operatorname{vec}(\rv{H}_{\mathrm{s}})$.} Following~\cite{Yang2026Noncoherent,Lu2024TSP}, we define its statistical correlation matrix as
\begin{align}
  \bm{R}_{\bm{H}}:=\mathbb{E}\bigl[\rv{H}_{\mathrm{s}}^{H}\rv{H}_{\mathrm{s}}\bigr].
  \label{eq:RH}
\end{align}
The expectation in~\eqref{eq:RH} is taken with respect to the prior distribution of $\rv{H}_{\mathrm{s}}$, rather than as a time average over multiple transmission blocks; the sensing performance can therefore be defined within a single transmission block. The matrices $\rv{Z}_{\mathrm{c}}\in\mathbb{C}^{N_{\mathrm{c}}\times T}$ and $\rv{Z}_{\mathrm{s}}\in\mathbb{C}^{N_{\mathrm{s}}\times T}$ represent the additive white Gaussian noise (AWGN) at the communication Rx and the sensing Rx, respectively, with i.i.d. $\mathcal{CN}(0,1)$ entries, and $\rho_{\mathrm{c}}$ and $\rho_{\mathrm{s}}$ are the communication and sensing SNRs, respectively. Moreover, $\rv{H}_{\mathrm{c}}$, $\rv{H}_{\mathrm{s}}$, $\rv{X}$, $\rv{Z}_{\mathrm{c}}$, and $\rv{Z}_{\mathrm{s}}$ are mutually independent.

Let $\rv{R}_{\rv{X}}:=T^{-1}\rv{X}\rv{X}^{H}$ denote the sample covariance matrix of the transmitted signal. We impose the average transmit power constraint
\begin{align}
  \frac{1}{T}\mathbb{E}\bigl[\|\rv{X}\|_{F}^{2}\bigr]=\mathbb{E}\bigl[\operatorname{tr}(\rv{R}_{\rv{X}})\bigr]\leq M.
  \label{eq:power}
\end{align}

\subsection{Problem Formulation}
Following the classical DMT framework of Zheng and Tse~\cite{Zheng2003TIT}, we introduce the sensing gain as a third asymptotic performance metric to characterize the fundamental tradeoff among communication reliability, transmission rate, and sensing performance.

\subsubsection{Communication Performance}
Consider a family of codes $\{\mathcal{C}_{\rho_{\mathrm{c}}}\}$ indexed by $\rho_{\mathrm{c}}$. For a given $\rho_{\mathrm{c}}$, the transmitted signal $\rv{X}$ is drawn uniformly from the codebook $\mathcal{C}_{\rho_{\mathrm{c}}}$, which contains at least two codewords, and the transmission rate is
\begin{align}
  R(\rho_{\mathrm{c}}) := \frac{1}{T}\log|\mathcal{C}_{\rho_{\mathrm{c}}}|,
  \label{eq:rate}
\end{align}
and the corresponding average error probability is
\begin{align}
  P_e(\rho_{\mathrm{c}}) := \Pr\bigl(\widehat{\rv{X}}\neq\rv{X}\bigr),
  \label{eq:pe}
\end{align}
where $\widehat{\rv{X}}$ is the decision made by the communication Rx based on $(\rv{Y}_{\mathrm{c}},\rv{H}_{\mathrm{c}})$, and the probability is averaged jointly over the codeword, the communication channel, and the noise. The code family $\{\mathcal{C}_{\rho_{\mathrm{c}}}\}$ is said to achieve the multiplexing gain $r$ and the diversity gain $d$ if
\begin{align}
  r &= \lim_{\rho_{\mathrm{c}}\to\infty}\frac{R(\rho_{\mathrm{c}})}{\log\rho_{\mathrm{c}}}, \label{eq:mux}\\
  d &= -\lim_{\rho_{\mathrm{c}}\to\infty}\frac{\log P_e(\rho_{\mathrm{c}})}{\log\rho_{\mathrm{c}}}. \label{eq:div}
\end{align}

\subsubsection{Sensing Performance}
We consider the following four sensing metrics, for each of which the sensing distortion depends on the transmitted signal $\rv{X}$ only through the sample covariance matrix $\rv{R}_{\rv{X}}$. Given $\rv{R}_{\rv{X}}=\bm{R}$, the corresponding sensing distortion is denoted by $\Phi(\bm{R})$ and is defined for the four metrics, respectively, as
\begin{align}
  \Phi_{\mathrm{MMSE}}(\bm{R})
  &:= \frac{1}{MN_{\mathrm{s}}}\mathbb{E}\Bigl[\bigl\|\rv{H}_{\mathrm{s}}-\mathbb{E}[\rv{H}_{\mathrm{s}}\mid\rv{Y}_{\mathrm{s}},\rv{X}=\bm{X}]\bigr\|_{F}^{2}\Bigm|\rv{X}=\bm{X}\Bigr], \label{eq:phi_mmse}\\
  \Phi_{\mathrm{BCRB}}(\bm{R})
  &:= \frac{1}{MN_{\mathrm{s}}}\operatorname{tr}\Bigl[\Bigl(\bm{J}_{\mathrm{P}}+\frac{2\rho_{\mathrm{s}}T}{M}\mathcal{L}(\bm{R})\Bigr)^{-1}\Bigr], \label{eq:phi_bcrb}\\
  \Phi_{\mathrm{MI}}(\bm{R})
  &:= -\frac{1}{MN_{\mathrm{s}}}I(\rv{H}_{\mathrm{s}};\rv{Y}_{\mathrm{s}}\mid\rv{X}=\bm{X}), \label{eq:phi_mi}\\
  \Phi_{\log}(\bm{R})
  &:= \frac{1}{MN_{\mathrm{s}}}h(\rv{H}_{\mathrm{s}}\mid\rv{Y}_{\mathrm{s}},\rv{X}=\bm{X}), \label{eq:phi_log}
\end{align}
where $\mathcal{L}(\bm{R})$ is the real-valued representation of $\bm{R}^{T}\otimes\bm{I}_{N_{\mathrm{s}}}$, given explicitly in~\eqref{eq:real_representation} in Appendix~\ref{app:optimal_covariance}. The BCRB is a Bayesian lower bound on the MMSE, i.e., $\Phi_{\mathrm{BCRB}}(\bm{R})\leq\Phi_{\mathrm{MMSE}}(\bm{R})$. For the sensing mutual information, we take its negative as the sensing distortion, so that all four metrics are cast as minimization problems. By the relation between mutual information and conditional differential entropy,
\begin{align}
  \Phi_{\log}(\bm{R}) = \frac{1}{MN_{\mathrm{s}}}h(\rv{H}_{\mathrm{s}}) + \Phi_{\mathrm{MI}}(\bm{R}),
  \label{eq:log_loss}
\end{align}
where $\Phi_{\log}(\bm{R})$ is the minimum normalized expected logarithmic loss, attained when the true posterior density is used as the probability estimate.\footnote{The probability densities in the logarithmic loss are taken with respect to the Lebesgue measure on $\mathbb{R}^{2MN_{\mathrm{s}}}$. The excess expected logarithmic loss of any estimated density over that of the true posterior density is a conditional relative entropy and hence nonnegative; therefore, the true posterior density attains the minimum expected logarithmic loss.}

Since the transmitted signal $\rv{X}$ is random, for any of the above $\Phi$, the average sensing distortion and its optimal value under the average power constraint~\eqref{eq:power} are respectively defined as
\begin{align}
  D &:= \mathbb{E}_{\rv{X}}\bigl[\Phi(\rv{R}_{\rv{X}})\bigr], \label{eq:distortion}\\
  D^\star &:= \inf_{P_{\rv{X}}} \mathbb{E}_{\rv{X}}\bigl[\Phi(\rv{R}_{\rv{X}})\bigr]. \label{eq:optimal_distortion}
\end{align}
Correspondingly, the sensing-optimal covariance matrix $\bm{R}_{\bm{X}}^{\star}$ is defined as a minimizer of $\Phi$, i.e.,
\begin{align}
  \bm{R}_{\bm{X}}^{\star}\in\arg\min_{\substack{\bm{R}\succeq\bm{0}\\ \operatorname{tr}(\bm{R})\leq M}}\Phi(\bm{R}).
  \label{eq:distortion_bound}
\end{align}
When $\Phi$ is convex,\footnote{\label{fn:convexity}For any prior, the functions $\Phi$ corresponding to the BCRB~\cite{Xiong2023TIT}, the sensing mutual information, and the logarithmic loss~\cite{Reeves2018ISIT} are convex, whereas the function $\Phi$ corresponding to the MMSE need not be convex~\cite{Guo2011TIT}. For the MMSE, neither Proposition~\ref{prop:covariance_concentration} nor Theorem~\ref{thm:optimal_dmst} with $s\in[0,1)$ relies on convexity. For $s\geq 1$, Theorem~\ref{thm:optimal_dmst} requires only the assumption that, at sufficiently high SNR, $\Phi_{\mathrm{MMSE}}$ is convex in an SNR-independent neighborhood of $\bm{I}_M$. This assumption suffices to guarantee that $D^\star=\Phi_{\mathrm{MMSE}}(\bm{R}_{\bm{X}}^{\star})$, as proved in Appendix~\ref{app:covariance_concentration}.} Jensen's inequality yields $D\geq\Phi\bigl(\mathbb{E}_{\rv{X}}[\rv{R}_{\rv{X}}]\bigr)\geq\Phi(\bm{R}_{\bm{X}}^{\star})$. When $\rv{R}_{\rv{X}}=\bm{R}_{\bm{X}}^{\star}$, both inequalities hold with equality, and hence $D^\star=\Phi(\bm{R}_{\bm{X}}^{\star})$. If $\Phi$ is strictly convex, then $\bm{R}_{\bm{X}}^{\star}$ is unique, and $D=D^\star$ if and only if $\rv{R}_{\rv{X}}=\bm{R}_{\bm{X}}^{\star}$ almost surely~\cite{Xiong2023TIT}, i.e., all codewords lie on the generalized Stiefel manifold $\mathcal{S}_{T,M}(T\bm{R}_{\bm{X}}^{\star})$. For any $\bm{B}\succeq\bm{0}$, this manifold is defined as
\begin{align}
  \mathcal{S}_{T,M}(\bm{B}) := \bigl\{\bm{X}\in\mathbb{C}^{M\times T} \,\big|\, \bm{X}\bm{X}^{H} = \bm{B}\bigr\}.
  \label{eq:stiefel}
\end{align}
In particular, $\mathcal{S}_{T,M}:=\mathcal{S}_{T,M}(\bm{I}_M)$ is the complex Stiefel manifold, and $\mathcal{S}_{T,M}(T\bm{I}_M)=\sqrt{T}\,\mathcal{S}_{T,M}$.

\begin{table}[!t]
\centering
\caption{Distortion $D$ and Normalization Factor $a$ for Different Sensing Metrics}
\label{tab:normalization}
\renewcommand{\arraystretch}{1.3}
\begin{tabular}{lcc}
\hline
Sensing metric & Distortion $D$ & Normalization factor $a$ \\
\hline
MMSE & $D_{\mathrm{MMSE}}$ & $D_{\mathrm{MMSE}}^\star$ \\
BCRB & $D_{\mathrm{BCRB}}$ & $D_{\mathrm{BCRB}}^\star$ \\
Sensing mutual information & $-I_{\mathrm{s}}$ & $I_{\mathrm{s}}^\star$ \\
Logarithmic loss & $D_{\log}$ & $I_{\mathrm{s}}^\star$ \\
\hline
\end{tabular}
\end{table}
Since S\&C share the same transmit power, we assume that $\rho_{\mathrm{s}}=\kappa\rho_{\mathrm{c}}$, where $\kappa>0$ is independent of the SNR. The sensing gain is defined as
\begin{align}
  s &:= -\lim_{\rho_{\mathrm{s}}\to\infty}\frac{\log\bigl((D-D^\star)/a\bigr)}{\log\rho_{\mathrm{s}}} \nonumber\\
  &= -\lim_{\rho_{\mathrm{c}}\to\infty}\frac{\log\bigl((D-D^\star)/a\bigr)}{\log\rho_{\mathrm{c}}+\log\kappa} \nonumber\\
  &= -\lim_{\rho_{\mathrm{c}}\to\infty}\frac{\log\bigl((D-D^\star)/a\bigr)}{\log\rho_{\mathrm{c}}},
  \label{eq:sensing_gain}
\end{align}
where $a>0$ is a metric-dependent normalization factor listed in Table~\ref{tab:normalization}. In the table, $D_{\mathrm{MMSE}}$, $D_{\mathrm{BCRB}}$, and $D_{\log}$ denote the average sensing distortions under the respective metrics; $I_{\mathrm{s}}:=-\mathbb{E}_{\rv{X}}[\Phi_{\mathrm{MI}}(\rv{R}_{\rv{X}})]$ denotes the normalized average sensing mutual information, and $I_{\mathrm{s}}^\star$ denotes its supremum under the average power constraint~\eqref{eq:power}. Hence, for the sensing mutual information, $D=-I_{\mathrm{s}}$ and $D^\star=-I_{\mathrm{s}}^\star$. In particular, if $D=D^\star$ for all sufficiently large $\rho_{\mathrm{s}}$, then $s=\infty$.

For notational simplicity, we hereafter write $\rho:=\rho_{\mathrm{c}}$ and denote the code family by $\{\mathcal{C}_{\rho}\}$. Combining the above communication and sensing performance measures, we define the three asymptotic performance metrics in a unified manner as follows.
\begin{definition}
\label{def:dms}
Whenever the corresponding limits exist, the multiplexing gain $r$, the diversity gain $d$, and the sensing gain $s$ of a code family $\{\mathcal{C}_{\rho}\}$ are respectively defined as
\begin{align}
  r &:= \lim_{\rho\to\infty}\frac{R(\rho)}{\log\rho},\\
  d &:= -\lim_{\rho\to\infty}\frac{\log P_e(\rho)}{\log\rho},\\
  s &:= -\lim_{\rho\to\infty}\frac{\log\bigl((D-D^\star)/a\bigr)}{\log\rho}.
\end{align}
\end{definition}
\begin{remark}
As in the classical DMT framework, Definition~\ref{def:dms} allows the transmission rate, the error probability, and the normalized distortion gap $(D-D^\star)/a$ to scale with the SNR simultaneously. Because different sensing metrics have different scales and $D^\star$ itself varies with the SNR, the decay exponents of $D-D^\star$ under different metrics are not comparable. Dividing by $a$ removes this effect, so that $(D-D^\star)/a$ measures how far the actual sensing performance deviates from the optimum in relative terms. The fundamental tradeoff among communication reliability, transmission rate, and sensing performance can therefore be characterized within a unified asymptotic framework.
\end{remark}

A gain triple $(d,r,s)$ is said to be achievable if there exists a code family that satisfies the average power constraint~\eqref{eq:power} and simultaneously achieves $d$, $r$, and $s$. We define the optimal DMST as follows.
\begin{definition}
\label{def:dmst}
For given $r\geq 0$ and $s\in[0,\infty]$, the optimal diversity gain is defined as
\begin{align}
  d^\star(r,s) := \sup\bigl\{d : \exists\,s'\geq s,\ (d,r,s')\ \text{is achievable}\bigr\},
  \label{eq:dmst}
\end{align}
and the function $d^\star(r,s)$ is called the optimal DMST.
\end{definition}

We now analyze the constraint that the sensing gain imposes on the transmitted signal, beginning with the asymptotic structure of the sensing-optimal covariance matrix at high SNR.
\begin{proposition}
\label{prop:optimal_covariance}
In TRM estimation, for any sensing metric in Table~\ref{tab:normalization}, the sensing-optimal covariance matrix converges to the identity matrix, i.e.,
\begin{align}
  \lim_{\rho\to\infty}\bm{R}_{\bm{X}}^{\star} = \bm{I}_M.
  \label{eq:asymptotic_covariance}
\end{align}
\end{proposition}
\begin{IEEEproof}
See Appendix~\ref{app:optimal_covariance}.
\end{IEEEproof}

\begin{remark}
Under the distortion definitions in Table~\ref{tab:normalization}, when the smallest eigenvalue of $\bm{R}$ does not vanish as the SNR grows, the dominant term of the MMSE and the BCRB at high SNR is proportional to $\operatorname{tr}(\bm{R}^{-1})/\rho$, whereas the dominant $\bm{R}$-dependent term in the distortions corresponding to the sensing mutual information and the logarithmic loss is $-\frac{1}{M}\log\det\bm{R}$. Under the power constraint, both are uniquely minimized by $\bm{I}_M$. Since communication also favors isotropic inputs~\cite{Zheng2003TIT}, the ST vanishes in this task, and only the DRT remains between S\&C.
\end{remark}

\begin{remark}
For the Gaussian prior
$\operatorname{vec}(\rv{H}_{\mathrm{s}})
\sim\mathcal{CN}\bigl(\bm{0},
\frac{1}{N_{\mathrm{s}}}\bm{R}_{\bm{H}}^{T}
\otimes\bm{I}_{N_{\mathrm{s}}}\bigr)$,
the sensing-optimal covariance matrix is the same for all the sensing metrics in Table~\ref{tab:normalization} and admits a closed-form expression~\cite{Bell1993TIT,Yang2007TAES}. Let
$\bm{R}_{\bm{H}}=\bm{U}_{\bm{H}}
\bm{\Lambda}_{\bm{H}}\bm{U}_{\bm{H}}^{H}$
be the eigendecomposition of $\bm{R}_{\bm{H}}$. When $\bm{R}_{\bm{H}}$ is invertible,
\begin{align}
  \bm{R}_{\bm{X}}^{\star}
  = \frac{MN_{\mathrm{s}}}{\kappa\rho T}
  \,\bm{U}_{\bm{H}}
  \bigl(\nu\bm{I}_M-\bm{\Lambda}_{\bm{H}}^{-1}\bigr)^{+}
  \bm{U}_{\bm{H}}^{H},
  \label{eq:R_waterfilling}
\end{align}
where $\nu$ is determined by $\operatorname{tr}(\bm{R}_{\bm{X}}^{\star})=M$. For sufficiently large $\rho$, all diagonal entries inside $(\cdot)^{+}$ are positive, and~\eqref{eq:R_waterfilling} reduces to
\begin{align}
  \bm{R}_{\bm{X}}^{\star}
  = \bm{I}_M + \frac{MN_{\mathrm{s}}}{\kappa\rho T}
  \Bigl(\frac{\operatorname{tr}(\bm{R}_{\bm{H}}^{-1})}{M}
  \bm{I}_M-\bm{R}_{\bm{H}}^{-1}\Bigr).
  \label{eq:R_asymptotic}
\end{align}
Therefore, $\bm{R}_{\bm{X}}^{\star}\to\bm{I}_M$ as $\rho\to\infty$.
\end{remark}

Since only the DRT remains between S\&C at high SNR, the key to characterizing the DMST lies in revealing how the sensing gain restricts the randomness of the sample covariance matrix, which the following proposition quantifies.
\begin{proposition}
\label{prop:covariance_concentration}
In TRM estimation, for any sensing metric in Table~\ref{tab:normalization}, if a code family satisfies the average power constraint~\eqref{eq:power} and has a sensing gain of at least $s\in(0,1]$, then, for any $\epsilon\in(0,s/2)$,
\begin{align}
  \Pr\bigl(\|\rv{R}_{\rv{X}}-\bm{R}_{\bm{X}}^{\star}\|_F>\rho^{-s/2+\epsilon}\bigr)\leq\rho^{-2\epsilon+o(1)}.
  \label{eq:covariance_concentration}
\end{align}
\end{proposition}
\begin{IEEEproof}
See Appendix~\ref{app:covariance_concentration}.
\end{IEEEproof}
Proposition~\ref{prop:covariance_concentration} shows that, to achieve a sensing gain of at least $s$, the sample covariance matrices of almost all codewords must concentrate, in the SNR-exponent sense, within a neighborhood of radius $\rho^{-s/2}$ around $\bm{R}_{\bm{X}}^{\star}$. Geometrically, as $s$ increases over $(0,1]$, the codewords gradually contract toward the generalized Stiefel manifold $\mathcal{S}_{T,M}(T\bm{R}_{\bm{X}}^{\star})$, and the randomness available for carrying information decreases accordingly, which reflects the DRT. This conclusion relies only on the convexity and the local quadratic growth of $\Phi$ (for the nonconvex MMSE, of its convex lower bound; see Appendix~\ref{app:covariance_concentration}) rather than on its specific form, and thus provides a unified necessary condition for all the sensing metrics in Table~\ref{tab:normalization}. In Section~\ref{sec:main}, we combine it with the achievability analysis to prove that these sensing metrics yield the same optimal DMST.

\section{Main Results}\label{sec:main}
In this section, we characterize the optimal DMST for the estimation of the full TRM. Section~\ref{subsec:optimal_curve} presents the expression of $d^\star(r,s)$ and its piecewise-linear structure, Sections~\ref{subsec:converse} and~\ref{subsec:achievability} prove its upper and lower bounds, respectively, and Section~\ref{subsec:matching} proves that the two bounds match when $T\geq M+N_{\mathrm{c}}$.

\subsection{The Optimal Tradeoff Curve}\label{subsec:optimal_curve}
Our main result is given by the following theorem.\footnote{This theorem applies to every sensing metric in Table~\ref{tab:normalization}. For a Gaussian prior, it holds for all four metrics and every $s\in[0,\infty]$. For a general non-Gaussian prior, it holds for the BCRB, the sensing mutual information, and the logarithmic loss for every $s\in[0,\infty]$; for the MMSE, it holds without any convexity assumption for $s\in[0,1)$ and under the local convexity assumption of footnote~\ref{fn:convexity} for $s\geq 1$.}

\begin{theorem}
\label{thm:optimal_dmst}
Let $T\geq M+N_{\mathrm{c}}$ and $K:=\min\{M,N_{\mathrm{c}}\}$. For any $r\geq 0$ and $s\in[0,\infty]$, the optimal DMST is given by
\begin{align}
  d^\star(r,s) = \inf_{\bm{\alpha}\in\mathcal{A}(r,s)} \sum_{i=1}^{K}(M+N_{\mathrm{c}}+1-2i)\alpha_i,
  \label{eq:optimal_dmst}
\end{align}
where
\begin{align}
  \mathcal{A}(r,s) := \bigl\{\bm{\alpha}\in\mathbb{R}^K \,\big|\, 0\leq\alpha_1\leq\cdots\leq\alpha_K,\ \mathcal{I}_s(\bm{\alpha})\leq Tr\bigr\}
  \label{eq:outage_set}
\end{align}
and, for any $\bm{\alpha}\in\mathbb{R}^K$ with $\alpha_1\leq\cdots\leq\alpha_K$,
\begin{align}
  \mathcal{I}_s(\bm{\alpha}) := \frac{1}{2}\sum_{i=1}^{K}\Bigl[(2T-2i+1)(1-\alpha_i)^+ + (2i-1)(1-s-\alpha_i)^+\Bigr].
  \label{eq:outage_prelog}
\end{align}
In particular, the maximum diversity gain $d^\star_{\max}(s):=d^\star(0,s)$ and the maximum multiplexing gain $r^\star_{\max}(s):=\sup\{r\mid d^\star(r,s)>0\}$ are respectively given by
\begin{align}
  d^\star_{\max}(s) &= MN_{\mathrm{c}}, \label{eq:max_diversity}\\
  r^\star_{\max}(s) &=
  \begin{cases}
    K-\dfrac{K^2}{2T}s, & 0\leq s\leq 1,\\[1.5ex]
    K-\dfrac{K^2}{2T}, & s>1.
  \end{cases}
  \label{eq:max_gains}
\end{align}
\end{theorem}

The proof of Theorem~\ref{thm:optimal_dmst} is given in Sections~\ref{subsec:converse}--\ref{subsec:matching}. Before that, we solve the optimization problem in Theorem~\ref{thm:optimal_dmst} to characterize the optimal DMST explicitly. When $s\geq 1$, since $\alpha_i\geq 0$ on the set $\mathcal{A}(r,s)$ in~\eqref{eq:outage_set}, we always have $(1-s-\alpha_i)^+=0$, so that $\mathcal{I}_s(\bm{\alpha})=\mathcal{I}_1(\bm{\alpha})$ and thus
\begin{align}
  d^\star(r,s)=d^\star(r,1).
  \label{eq:saturation}
\end{align}
Moreover, truncating any $\alpha_i>1$ to $1$ leaves $\mathcal{I}_s(\bm{\alpha})$ unchanged and does not increase the objective function. It therefore suffices to consider $s\in[0,1]$ and $\alpha_i\in[0,1]$.

Let $u_i:=1-\alpha_i$. Then $\mathcal{I}_s(\bm{\alpha})=\sum_{i=1}^{K}\psi_i(u_i)$, where
\begin{align}
  \psi_i(u) &:= \frac{1}{2}\Bigl[(2T-2i+1)u+(2i-1)(u-s)^+\Bigr] \notag\\
  &= \begin{cases}
    \dfrac{2T-2i+1}{2}\,u, & 0\leq u\leq s,\\[6pt]
    \dfrac{s(2T-2i+1)}{2}+T(u-s), & s<u\leq 1.
  \end{cases}
  \label{eq:psi_piecewise}
\end{align}
Thus, the slope of $\psi_i$ changes at $u=s$, so that each spatial mode contributes two linear segments. Under the constraint $\mathcal{I}_s(\bm{\alpha})\leq Tr$, the two segments of the $i$th mode occupy multiplexing gains of $[\psi_i(s)-\psi_i(0)]/T$ and $[\psi_i(1)-\psi_i(s)]/T$ and reduce the diversity gain by $s(M+N_{\mathrm{c}}+1-2i)$ and $(1-s)(M+N_{\mathrm{c}}+1-2i)$, respectively. Hence,~\eqref{eq:optimal_dmst} involves at most $2K$ linear segments, which leads to the following corollary.
\begin{corollary}
\label{cor:piecewise_linear_dmst}
Let $T\geq M+N_{\mathrm{c}}$ and $s\in[0,1]$. For $i=1,\ldots,K$, the $i$th spatial mode consists of two linear segments, whose multiplexing-gain widths and absolute slopes are respectively given by
\begin{subequations}\label{eq:stage1}
  \begin{empheq}[left=\empheqlbrace]{align}
    \Delta r_i^{(1)} &= \frac{s(2T-2i+1)}{2T}, \label{eq:stage1_r}\\
    \gamma_i^{(1)} &= \frac{2T(M+N_{\mathrm{c}}+1-2i)}{2T-2i+1}, \label{eq:stage1_g}
  \end{empheq}
\end{subequations}
\begin{subequations}\label{eq:stage2}
  \begin{empheq}[left=\empheqlbrace]{align}
    \Delta r_i^{(2)} &= 1-s, \label{eq:stage2_r}\\
    \gamma_i^{(2)} &= \mathrlap{M+N_{\mathrm{c}}+1-2i.}\hphantom{\frac{2T(M+N_{\mathrm{c}}+1-2i)}{2T-2i+1},} \label{eq:stage2_g}
  \end{empheq}
\end{subequations}
Sort these $2K$ segments in decreasing order of their absolute slopes as $\gamma_{(1)}\geq\gamma_{(2)}\geq\cdots\geq\gamma_{(2K)}$, and let $\Delta r_{(j)}$ denote the width associated with $\gamma_{(j)}$. Then $d^\star(\cdot,s)$ is a continuous, strictly decreasing, convex piecewise-linear function on $[0,r^\star_{\max}(s)]$ that successively connects the points
\begin{align}
  \Bigl(\sum_{j=1}^{\ell}\Delta r_{(j)},\ MN_{\mathrm{c}}-\sum_{j=1}^{\ell}\gamma_{(j)}\Delta r_{(j)}\Bigr),
  \label{eq:general_corner_points}
\end{align}
where $\ell=0,1,\ldots,2K$. For $r>r^\star_{\max}(s)$, $d^\star(r,s)=0$.
\end{corollary}
\begin{IEEEproof}
See Appendix~\ref{app:piecewise_linear_dmst}.
\end{IEEEproof}

Corollary~\ref{cor:piecewise_linear_dmst} corresponds to a greedy construction: starting from the point $(0,MN_{\mathrm{c}})$, the segments are appended one by one in decreasing order of their absolute slopes. By~\eqref{eq:stage1}--\eqref{eq:stage2}, $\gamma_i^{(1)}=\frac{2T}{2T-2i+1}\gamma_i^{(2)}>\gamma_i^{(2)}$, so the first segment of a mode is always appended before the second segment of the same mode. Segments of different modes, however, may interleave, because the relative order of $\gamma_k^{(2)}$ and $\gamma_{k+1}^{(1)}$ depends on $M$, $N_{\mathrm{c}}$, and $T$. When $T$ is sufficiently large, the factor $\frac{2T}{2T-2i+1}$ approaches $1$, $\gamma_k^{(2)}\geq\gamma_{k+1}^{(1)}$ holds for all $k$, and each mode completes both of its segments before the next one begins. In this case, the corner points of the optimal DMST admit closed-form expressions, as shown in the following corollary.
\begin{corollary}
\label{cor:closed_form_dmst}
Let $s\in[0,1]$, and suppose that the block length satisfies\footnote{This is a sufficient condition. When $K\geq 2$, the term $(M+N_{\mathrm{c}}+2)^2/16$ can be relaxed to $\max_{1\leq k<K}(2k+1)(M+N_{\mathrm{c}}+1-2k)/4$; when $K=1$, only $T\geq M+N_{\mathrm{c}}$ is needed. See Appendix~\ref{app:closed_form_dmst} for details.}
\begin{equation}
  T\geq\max\Bigl\{M+N_{\mathrm{c}},\ \frac{(M+N_{\mathrm{c}}+2)^2}{16}\Bigr\}.
  \label{eq:explicit_block_length}
\end{equation}
Then, on $[0,r^\star_{\max}(s)]$, $d^\star(\cdot,s)$ successively connects the primary corner points
\begin{align}
  r_k(s)&=k-\frac{sk^2}{2T}, \\
  d^\star\bigl(r_k(s),s\bigr)&=(M-k)(N_{\mathrm{c}}-k),
  \label{eq:primary_corner_points}
\end{align}
and the intermediate corner points
\begin{align}
  \widetilde{r}_k(s)&=k+s-\frac{s(k+1)^2}{2T}, \\
  d^\star\bigl(\widetilde{r}_k(s),s\bigr)&=(M-k)(N_{\mathrm{c}}-k)-s(M+N_{\mathrm{c}}-1-2k),
  \label{eq:intermediate_corner_points}
\end{align}
where $k=0,1,\ldots,K$ for the primary corner points and $k=0,1,\ldots,K-1$ for the intermediate corner points, and the points are connected in the order $r_0\to\widetilde{r}_0\to r_1\to\widetilde{r}_1\to\cdots\to\widetilde{r}_{K-1}\to r_K$.
\end{corollary}
\begin{IEEEproof}
See Appendix~\ref{app:closed_form_dmst}.
\end{IEEEproof}
\begin{figure}[!t]
\centering
\includegraphics[width=0.6\linewidth]{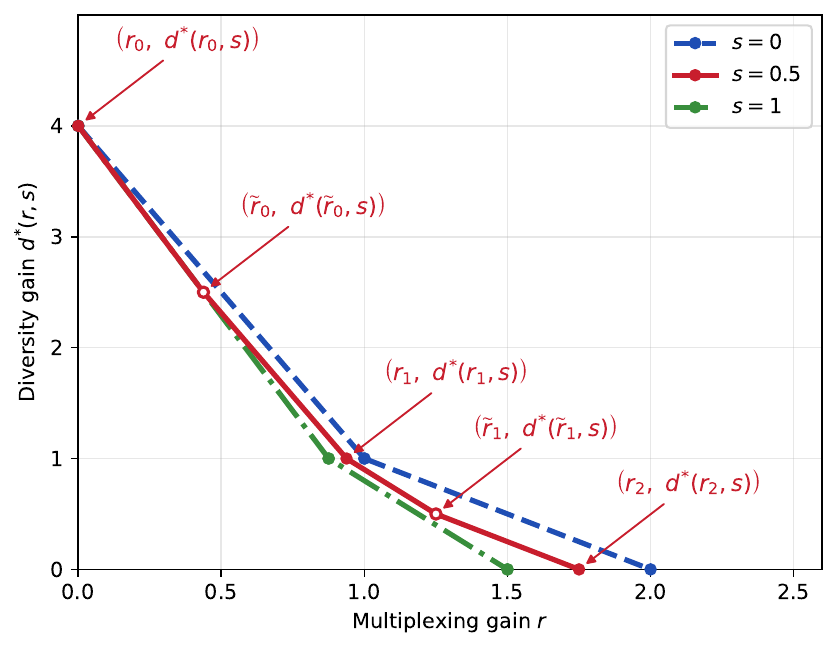}
\caption{Optimal DMST given by Corollary~\ref{cor:closed_form_dmst} for $M=N_{\mathrm{c}}=2$ and $T=4$. The cases $s=0$ and $s=1$ correspond to the classical DMT and the DMT under the sensing-optimal constraint, respectively. For $s=0.5$, the primary corner points shift left by $sk^2/(2T)$ along the multiplexing-gain axis while their diversity gains remain unchanged, and an intermediate corner point appears between every two adjacent primary corner points. Thus, the sensing gain not only reduces the maximum multiplexing gain but also changes the structure of the tradeoff between diversity and multiplexing.}
\label{fig:closed_form_dmst}
\end{figure}
\begin{remark}
It is easy to verify that $(M+N_{\mathrm{c}}+2)^2/16\leq M+N_{\mathrm{c}}$ whenever $M+N_{\mathrm{c}}\leq 11$. In this case,~\eqref{eq:explicit_block_length} reduces to $T\geq M+N_{\mathrm{c}}$, and Corollary~\ref{cor:closed_form_dmst} requires exactly the same block length as Theorem~\ref{thm:optimal_dmst}; the sufficient condition~\eqref{eq:explicit_block_length} is more stringent than that of Theorem~\ref{thm:optimal_dmst} only when $M+N_{\mathrm{c}}\geq 12$. Moreover, as $T\to\infty$, the primary corner points tend to the corner points $\bigl(k,(M-k)(N_{\mathrm{c}}-k)\bigr)$ of the classical DMT, and, for any $s\in[0,1]$, the intermediate corner points lie in the limit on the line segments connecting adjacent corner points of the classical DMT. Consequently, for any $s\in[0,\infty]$, the optimal DMST converges to the classical DMT; meanwhile, the sensing cost in the maximum multiplexing gain, $K-r_{\max}^\star(s)=\frac{K^2}{2T}\min\{s,1\}$, also vanishes. Intuitively, as the block length increases, the radial degrees of freedom restricted by the sensing constraint account for a decreasing fraction of the total degrees of freedom, so the DRT weakens and eventually vanishes.
\end{remark}
\begin{remark}
When $s=0$, we have $\widetilde{r}_k(0)=r_k(0)=k$, and Corollary~\ref{cor:closed_form_dmst} reduces to the classical DMT~\cite{Zheng2003TIT} in~\eqref{eq:zt_dmt}. When $s=1$, we have $\widetilde{r}_k(1)=r_{k+1}(1)$, i.e., each intermediate corner point coincides with the next primary corner point, and $d^\star(\cdot,1)$ successively connects the points
\begin{align}
  \Bigl(k-\frac{k^2}{2T},\ (M-k)(N_{\mathrm{c}}-k)\Bigr),
  \label{eq:endpoint_cases}
\end{align}
where $k=0,1,\ldots,K$. By~\eqref{eq:saturation}, the optimal DMST no longer varies with $s$ for $s\geq 1$. Together with the achievability construction satisfying $D=D^\star$ in Section~\ref{subsec:achievability},~\eqref{eq:endpoint_cases} also gives the optimal DMT under the sensing-optimal constraint, in agreement with the result of~\cite{Du2026SDMT}. In fact, when $s=0$ or $s\geq 1$, only one type of segment in Corollary~\ref{cor:piecewise_linear_dmst} has nonzero width, and the order of the slopes of these segments is always fixed under $T\geq M+N_{\mathrm{c}}$; hence, the closed-form expressions at these two extremes do not require the additional block-length condition in~\eqref{eq:explicit_block_length}.
\end{remark}

\subsection{Proof of the Upper Bound in Theorem~\ref{thm:optimal_dmst}}\label{subsec:converse}

In this subsection, we prove that $d^\star(r,s)\leq d_U(r,s)$, where
\begin{align}
  d_U(r,s):=\inf_{\bm{\alpha}\in\mathcal{A}(r,s)}\sum_{i=1}^{K}(M+N_{\mathrm{c}}+1-2i)\,\alpha_i
  \label{eq:diversity_upper_bound}
\end{align}
and $\mathcal{A}(r,s)$ is given by~\eqref{eq:outage_set}.

For any $s>1$, we have $d^\star(r,s)\leq d^\star(r,1)$ by Definition~\ref{def:dmst} and $\mathcal{I}_s(\bm{\alpha})=\mathcal{I}_1(\bm{\alpha})$ for $\alpha_i\geq 0$ by~\eqref{eq:outage_prelog}, so that $d_U(r,s)=d_U(r,1)$. It therefore suffices to prove $d^\star(r,s)\leq d_U(r,s)$ for $s\in[0,1]$; the case $s>1$ then follows from $d^\star(r,s)\leq d^\star(r,1)\leq d_U(r,1)=d_U(r,s)$. Hereafter, we fix $s\in[0,1]$ and begin with the following lemma.

\begin{lemma}
\label{lem:mutual_information_upper_bound}
Consider any code family that satisfies the average power constraint~\eqref{eq:power}, achieves multiplexing gain $r$, and has sensing gain at least $s\in[0,1]$, and let $\rv{X}$ be drawn uniformly from the codebook $\mathcal{C}_{\rho}$. For almost every channel realization $\rv{H}_{\mathrm{c}}=\bm{H}_{\mathrm{c}}$, let $\lambda_1\geq\cdots\geq\lambda_K>0$ be the nonzero eigenvalues of $\frac{1}{M}\bm{H}_{\mathrm{c}}\bm{R}_{\bm{X}}^{\star}\bm{H}_{\mathrm{c}}^H$, and write $\lambda_i=\rho^{-\alpha_i}$ and $\bm{\alpha}:=(\alpha_1,\ldots,\alpha_K)$. Then
\begin{align}
  I(\rv{X};\rv{Y}_{\mathrm{c}}\mid\rv{H}_{\mathrm{c}}=\bm{H}_{\mathrm{c}})\leq\mathcal{I}_s(\bm{\alpha})\log\rho+o(\log\rho),
  \label{eq:mutual_information_upper_bound}
\end{align}
where $\mathcal{I}_s(\bm{\alpha})$ is defined in~\eqref{eq:outage_prelog}, and the $o(\log\rho)$ term does not depend on $\bm{H}_{\mathrm{c}}$.
\end{lemma}
\begin{IEEEproof}
See Appendix~\ref{app:mutual_information_upper_bound}.
\end{IEEEproof}

When $r=0$, let $\bm{X}_1$ and $\bm{X}_2$ be the two codewords with the lowest energies in $\mathcal{C}_{\rho}$. It follows from~\eqref{eq:power} that $\|\bm{X}_1\|_F^2+\|\bm{X}_2\|_F^2\leq 2TM$, and hence $\|\bm{X}_1-\bm{X}_2\|_F^2\leq 4TM$. On the event $\{\|\rv{H}_{\mathrm{c}}\|_F^2\leq 1/\rho\}$, the squared distance at the receiver satisfies $\frac{\rho}{M}\|\rv{H}_{\mathrm{c}}(\bm{X}_1-\bm{X}_2)\|_F^2\leq 4T$; by binary Gaussian hypothesis testing, the conditional error probabilities of the two codewords then sum to at least $2Q(\sqrt{2T})$, where $Q(\cdot)$ denotes the Gaussian $Q$-function. Since the codewords are equiprobable,
\begin{align}
  P_e(\rho)\geq\frac{2Q(\sqrt{2T})}{|\mathcal{C}_{\rho}|}\Pr\bigl(\|\rv{H}_{\mathrm{c}}\|_F^2\leq 1/\rho\bigr).
  \label{eq:zero_rate_pe_lower}
\end{align}
Since $\|\rv{H}_{\mathrm{c}}\|_F^2$ follows a Gamma distribution with shape parameter $MN_{\mathrm{c}}$ and scale parameter $1$, we have $\Pr\bigl(\|\rv{H}_{\mathrm{c}}\|_F^2\leq 1/\rho\bigr)\asymp\rho^{-MN_{\mathrm{c}}}$; moreover, $r=0$ implies $|\mathcal{C}_{\rho}|=\rho^{o(1)}$. Therefore,
\begin{align}
  \limsup_{\rho\to\infty}\Bigl(-\frac{\log P_e(\rho)}{\log\rho}\Bigr)\leq MN_{\mathrm{c}}=d_U(0,s),
  \label{eq:zero_rate_converse}
\end{align}
and hence $d^\star(0,s)\leq d_U(0,s)$.

Now suppose that $r>0$. Fix a code family that satisfies the average power constraint~\eqref{eq:power}, achieves multiplexing gain $r$, and has sensing gain at least $s$, and let $\rv{X}$ be drawn uniformly from the codebook $\mathcal{C}_{\rho}$. Then
\begin{align}
  \log|\mathcal{C}_{\rho}|=TR(\rho)=Tr\log\rho+o(\log\rho).
  \label{eq:codebook_size}
\end{align}
Let $P_e(\bm{H}_{\mathrm{c}})$ denote the error probability given $\rv{H}_{\mathrm{c}}=\bm{H}_{\mathrm{c}}$. Since $\rv{X}$ is uniformly distributed over $\mathcal{C}_{\rho}$ and independent of $\rv{H}_{\mathrm{c}}$, we have $H(\rv{X}\mid\rv{H}_{\mathrm{c}}=\bm{H}_{\mathrm{c}})=\log|\mathcal{C}_{\rho}|$. By Fano's inequality~\cite{Cover2006},
\begin{align}
  \log|\mathcal{C}_{\rho}|-I(\rv{X};\rv{Y}_{\mathrm{c}}\mid\rv{H}_{\mathrm{c}}=\bm{H}_{\mathrm{c}})\leq\log 2+P_e(\bm{H}_{\mathrm{c}})\log|\mathcal{C}_{\rho}|.
  \label{eq:fano}
\end{align}
Combining~\eqref{eq:mutual_information_upper_bound}, \eqref{eq:codebook_size}, and~\eqref{eq:fano}, we obtain
\begin{align}
  P_e(\bm{H}_{\mathrm{c}})
  &\geq 1-\frac{I(\rv{X};\rv{Y}_{\mathrm{c}}\mid\rv{H}_{\mathrm{c}}=\bm{H}_{\mathrm{c}})+\log 2}{\log|\mathcal{C}_{\rho}|} \notag\\
  &\geq 1-\frac{\mathcal{I}_s(\bm{\alpha})\log\rho+o(\log\rho)}{Tr\log\rho+o(\log\rho)}.
  \label{eq:conditional_error_lower_bound}
\end{align}
For $\delta\in(0,r)$, define the outage region
\begin{align}
  \mathcal{A}_{\delta}(r,s):=\bigl\{\bm{\alpha}\in\mathbb{R}^K\,\big|\,0\leq\alpha_1\leq\cdots\leq\alpha_K,\ \mathcal{I}_s(\bm{\alpha})<T(r-\delta)\bigr\}.
  \label{eq:outage_region_converse}
\end{align}
By~\eqref{eq:conditional_error_lower_bound}, $P_e(\bm{H}_{\mathrm{c}})\geq\delta/r-o(1)$ whenever $\bm{\alpha}\in\mathcal{A}_{\delta}(r,s)$, where the $o(1)$ term does not depend on $\bm{H}_{\mathrm{c}}$. Therefore,
\begin{align}
  P_e(\rho)=\mathbb{E}\bigl[P_e(\rv{H}_{\mathrm{c}})\bigr]
  &\geq\mathbb{E}\bigl[P_e(\rv{H}_{\mathrm{c}})\,\mathbbm{1}\{\bm{\alpha}\in\mathcal{A}_{\delta}(r,s)\}\bigr] \notag\\
  &\geq\Bigl(\frac{\delta}{r}-o(1)\Bigr)\Pr\bigl(\bm{\alpha}\in\mathcal{A}_{\delta}(r,s)\bigr).
  \label{eq:outage_error_bound}
\end{align}

We next estimate the outage probability. By Proposition~\ref{prop:optimal_covariance}, $\frac{1}{2}\bm{I}_M\preceq\bm{R}_{\bm{X}}^{\star}$ for sufficiently large $\rho$; moreover, $\bm{R}_{\bm{X}}^{\star}\succeq\bm{0}$ and $\operatorname{tr}(\bm{R}_{\bm{X}}^{\star})\leq M$ imply $\bm{R}_{\bm{X}}^{\star}\preceq M\bm{I}_M$. Hence, $\frac{1}{2M}\bm{H}_{\mathrm{c}}\bm{H}_{\mathrm{c}}^H\preceq\frac{1}{M}\bm{H}_{\mathrm{c}}\bm{R}_{\bm{X}}^{\star}\bm{H}_{\mathrm{c}}^H\preceq\bm{H}_{\mathrm{c}}\bm{H}_{\mathrm{c}}^H$, and Weyl's monotonicity theorem~\cite{Horn2013Matrix} yields
\begin{align}
  \frac{1}{2M}\lambda_i\bigl(\bm{H}_{\mathrm{c}}\bm{H}_{\mathrm{c}}^H\bigr)\leq\lambda_i\leq\lambda_i\bigl(\bm{H}_{\mathrm{c}}\bm{H}_{\mathrm{c}}^H\bigr).
  \label{eq:ostrowski}
\end{align}
Let $\rho^{-\beta_i}$ denote the $i$th largest eigenvalue of $\bm{H}_{\mathrm{c}}\bm{H}_{\mathrm{c}}^H$ and let $\bm{\beta}:=(\beta_1,\ldots,\beta_K)^{T}$; also define $q_i:=M+N_{\mathrm{c}}+1-2i$ and $\bm{q}:=(q_1,\ldots,q_K)^T$. By~\cite[Lemma~3]{Zheng2003TIT}, the joint probability density of $\bm{\beta}$ on the ordered region $\beta_1<\cdots<\beta_K$ is
\begin{align}
  p(\bm{\beta})=C_0(\log\rho)^K\rho^{-\bm{q}^T\bm{\beta}}\exp\Bigl(-\sum_{i=1}^{K}\rho^{-\beta_i}\Bigr)\prod_{1\leq i<j\leq K}\bigl(1-\rho^{-(\beta_j-\beta_i)}\bigr)^2,
  \label{eq:eigen_density}
\end{align}
where $C_0>0$ is a constant that depends only on $(M,N_{\mathrm{c}})$. In particular, $p(\bm{\beta})\leq C_0(\log\rho)^K\rho^{-\bm{q}^T\bm{\beta}}$ for any $\beta_1<\cdots<\beta_K$. Furthermore, for any region $\mathcal{B}\subseteq\{\bm{\beta}\in\mathbb{R}^K\mid 0\leq\beta_1\leq\cdots\leq\beta_K\}$, any function $F$ satisfying $F(\bm{\beta})\geq\bm{q}^T\bm{\beta}$, and any $\zeta\in(0,1)$, we have
\begin{align}
  \int_{\mathcal{B}}\rho^{-F(\bm{\beta})}\,\mathrm{d}\bm{\beta}
  &\leq\rho^{-(1-\zeta)\inf_{\mathcal{B}}F}\int_{[0,\infty)^K}\rho^{-\zeta\bm{q}^T\bm{\beta}}\,\mathrm{d}\bm{\beta}\notag\\
  &=\rho^{-(1-\zeta)\inf_{\mathcal{B}}F}\prod_{i=1}^{K}(\zeta q_i\log\rho)^{-1}.
  \label{eq:laplace_upper_bound}
\end{align}
It follows directly from~\eqref{eq:ostrowski} that $\alpha_i\geq\beta_i$. Since $\mathcal{I}_s$ is nonincreasing in each component, $\bm{\beta}\in\mathcal{A}_{\delta}(r,s)$ implies $\bm{\alpha}\in\mathcal{A}_{\delta}(r,s)$. Hence,
\begin{align}
  \Pr\bigl(\bm{\alpha}\in\mathcal{A}_{\delta}(r,s)\bigr)
  &\overset{(a)}{\geq}\Pr\bigl(\bm{\beta}\in\mathcal{A}_{\delta}(r,s)\bigr)\notag\\
  &\overset{(b)}{\doteq}\rho^{-d_U(r-\delta,s)},
  \label{eq:outage_probability_exponent}
\end{align}
where (a) follows from the above event inclusion, and the lower and upper bounds in (b) are established as follows. For the lower bound, given any $\varepsilon>0$, choose $\bm{\alpha}^{(0)}\in\mathcal{A}(r-\delta,s)$ such that $\bm{q}^T\bm{\alpha}^{(0)}\leq d_U(r-\delta,s)+\varepsilon$, and let $\bm{v}:=(2,3,\ldots,K+1)^T$, so that $\mathcal{I}_s(\bm{v})=0$. For a sufficiently small $t\in(0,1)$, let $\bm{\beta}^{(0)}:=(1-t)\bm{\alpha}^{(0)}+t\bm{v}$. By the convexity of $\mathcal{I}_s$ and $r>\delta$, we have $\mathcal{I}_s(\bm{\beta}^{(0)})\leq(1-t)T(r-\delta)<T(r-\delta)$; moreover, the components of $\bm{\beta}^{(0)}$ are strictly positive and pairwise distinct, and $\bm{q}^T\bm{\beta}^{(0)}\leq d_U(r-\delta,s)+2\varepsilon$. Since $\mathcal{I}_s$ is continuous, there exists a sufficiently small $\eta>0$ such that the closed box $\mathcal{U}:=\prod_{i=1}^{K}[\beta_i^{(0)}-\eta,\beta_i^{(0)}+\eta]$ is contained in $\mathcal{A}_{\delta}(r,s)$, the components of every point in $\mathcal{U}$ are bounded below by a common positive constant and separated by a common positive gap, and $\bm{q}^T\bm{\beta}\leq d_U(r-\delta,s)+3\varepsilon$ on $\mathcal{U}$. On $\mathcal{U}$, the last two factors in~\eqref{eq:eigen_density} are uniformly bounded below by a positive constant for sufficiently large $\rho$; integrating $p(\bm{\beta})$ over $\mathcal{U}$ and letting first $\rho\to\infty$ and then $\varepsilon\downarrow 0$ yields $\Pr(\bm{\beta}\in\mathcal{A}_{\delta}(r,s))\,\dot{\geq}\,\rho^{-d_U(r-\delta,s)}$. For the upper bound, we combine $p(\bm{\beta})\leq C_0(\log\rho)^K\rho^{-\bm{q}^T\bm{\beta}}$ with~\eqref{eq:laplace_upper_bound}, taking $\mathcal{B}=\mathcal{A}_{\delta}(r,s)$ and $F(\bm{\beta})=\bm{q}^T\bm{\beta}$; since $\inf_{\mathcal{A}_{\delta}(r,s)}\bm{q}^T\bm{\beta}\geq d_U(r-\delta,s)$, letting first $\rho\to\infty$ and then $\zeta\downarrow 0$ yields $\Pr(\bm{\beta}\in\mathcal{A}_{\delta}(r,s))\,\dot{\leq}\,\rho^{-d_U(r-\delta,s)}$. Substituting~\eqref{eq:outage_probability_exponent} into~\eqref{eq:outage_error_bound} gives $P_e(\rho)\,\dot{\geq}\,\rho^{-d_U(r-\delta,s)}$, and thus
\begin{align}
  \limsup_{\rho\to\infty}\Bigl(-\frac{\log P_e(\rho)}{\log\rho}\Bigr)\leq d_U(r-\delta,s).
  \label{eq:d_leq_dU_delta}
\end{align}

Finally, since the joint feasible set $\{(\bm{\alpha},r)\mid\bm{\alpha}\in\mathcal{A}(r,s)\}$ is convex and the objective function is linear in $\bm{\alpha}$, $d_U(\cdot,s)$ is convex~\cite{Boyd2004}; moreover, since $\alpha_i\equiv 1$ is always feasible, $d_U(\cdot,s)$ is finite and hence continuous on $(0,\infty)$. Letting $\delta\downarrow 0$ yields $\limsup_{\rho\to\infty}\bigl(-\frac{\log P_e(\rho)}{\log\rho}\bigr)\leq d_U(r,s)$. Since this bound holds for every code family satisfying the above conditions, we conclude that
\begin{align}
  d^\star(r,s)\leq d_U(r,s).
  \label{eq:converse_result}
\end{align}

\subsection{Proof of the Lower Bound in Theorem~\ref{thm:optimal_dmst}}\label{subsec:achievability}

In this subsection, we construct a code family that satisfies the power, rate, and sensing constraints, and prove that its error probability satisfies $P_e(\rho)\,\dot{\leq}\,\rho^{-d_L(r,s)}$, where
\begin{align}
  d_L(r,s):=\inf_{0\leq\alpha_1\leq\cdots\leq\alpha_K}\Bigl\{\sum_{i=1}^{K}(M+N_{\mathrm{c}}+1-2i)\,\alpha_i+\bigl(\mathcal{I}_s(\bm{\alpha})-Tr\bigr)^+\Bigr\}.
  \label{eq:diversity_lower_bound}
\end{align}
The proof consists of three parts: we first construct a random codebook, then analyze its error probability, and finally verify that it satisfies the distortion constraint.

\subsubsection{Codebook Construction}
We begin with the following lemma.
\begin{lemma}[Polar Decomposition of Random Matrices~{\cite{Chikuse2003}}]
\label{lem:polar_decomposition}
Let $T\geq M$, and suppose that $\rv{X}\in\mathbb{C}^{M\times T}$ has full row rank with probability one, so that it has the unique polar decomposition
\begin{align}
  \rv{X}=\sqrt{T}\,\rv{R}_{\rv{X}}^{1/2}\rv{Q}_{\rv{X}},
  \label{eq:polar_decomposition}
\end{align}
where $\rv{Q}_{\rv{X}}:=\frac{1}{\sqrt{T}}\rv{R}_{\rv{X}}^{-1/2}\rv{X}\in\mathcal{S}_{T,M}$. Then the entries of $\rv{X}$ are i.i.d. $\mathcal{CN}(0,1)$ if and only if the following three conditions hold simultaneously:
\begin{itemize}
\item $\rv{R}_{\rv{X}}$ and $\rv{Q}_{\rv{X}}$ are independent;
\item $\rv{Q}_{\rv{X}}$ is Haar distributed on $\mathcal{S}_{T,M}$;
\item $T\rv{R}_{\rv{X}}$ follows the complex Wishart distribution $\mathcal{CW}_M(T,\bm{I}_M)$.
\end{itemize}
\end{lemma}

Lemma~\ref{lem:polar_decomposition} and Proposition~\ref{prop:covariance_concentration} together provide direct geometric insight into the codebook construction: the sensing constraint acts only on the radial component $\rv{R}_{\rv{X}}$ and imposes no restriction on the angular component $\rv{Q}_{\rv{X}}$. In the Gaussian codebook used to achieve the classical DMT~\cite{Zheng2003TIT}, the angular component is Haar distributed on $\mathcal{S}_{T,M}$ and independent of the radial component, whereas the Wishart-distributed radial component cannot satisfy the concentration condition required for a positive sensing gain. This suggests retaining the Haar-distributed angular component of the Gaussian codewords and confining only the radial component to a $\rho^{-s/2}$-neighborhood of $\bm{R}_{\bm{X}}^{\star}$. Accordingly, we construct the original random codeword\footnote{For $s=0$, although the radial distribution of this construction differs from the Wishart distribution of the classical Gaussian codewords~\cite{Zheng2003TIT}, the two have the same radial degrees of freedom at high SNR and hence yield the same DMT lower bound.}
\begin{align}
  \rv{X}:=\sqrt{T}\,(\bm{R}_{\bm{X}}^{\star})^{1/2}(\bm{I}_M+\rv{E})^{1/2}\rv{Q}_0,
  \label{eq:random_codeword}
\end{align}
where $\rv{Q}_0$ is Haar distributed on $\mathcal{S}_{T,M}$, and $\rv{E}$ is a random Hermitian perturbation matrix independent of $\rv{Q}_0$: for $s\in[0,1)$,
\begin{align}
  \rv{E}\sim\operatorname{Unif}\bigl\{\bm{E}\in\mathbb{C}^{M\times M}\bigm|\bm{E}=\bm{E}^H,\ \|\bm{E}\|_F\leq c\rho^{-s/2}\bigr\},
  \label{eq:hermitian_ball}
\end{align}
where $c>0$ is a sufficiently small constant independent of the SNR; for $s\geq 1$, $\rv{E}=\bm{0}$. Since $\rv{Q}_0\rv{Q}_0^H=\bm{I}_M$, we have
\begin{align}
  \rv{R}_{\rv{X}}=(\bm{R}_{\bm{X}}^{\star})^{1/2}(\bm{I}_M+\rv{E})(\bm{R}_{\bm{X}}^{\star})^{1/2}
  \label{eq:achievable_covariance_deviation}
\end{align}
and $\mathbb{E}[\rv{R}_{\rv{X}}]=\bm{R}_{\bm{X}}^{\star}$. Moreover, $\rv{Q}_{\rv{X}}$ differs from $\rv{Q}_0$ only by left multiplication by an $\rv{E}$-dependent unitary matrix; hence, by the left unitary invariance of the Haar measure, $\rv{Q}_{\rv{X}}$ remains Haar distributed and independent of $\rv{R}_{\rv{X}}$.

We now construct the random codebook. Let $N_{\rho}:=\max\{2,\lceil\rho^{Tr}\rceil\}$. We generate the original random codewords $\rv{X}_1,\ldots,\rv{X}_{N_{\rho}}$ independently according to~\eqref{eq:random_codeword}, denote the corresponding perturbations by $\rv{E}_1,\ldots,\rv{E}_{N_{\rho}}$, and, after power normalization, take the transmitted codebook as
\begin{align}
  \mathcal{C}_{\rho}:=\bigl\{\sqrt{\gamma}\,\rv{X}_m\bigr\}_{m=1}^{N_{\rho}},
  \label{eq:random_codebook}
\end{align}
where $\gamma:=\operatorname{tr}(\bm{R}_{\bm{X}}^{\star})\big/\bigl(\frac{1}{N_{\rho}}\sum_{m=1}^{N_{\rho}}\operatorname{tr}(\rv{R}_{\rv{X}_m})\bigr)$ ensures that the average power of every codebook realization equals $\operatorname{tr}(\bm{R}_{\bm{X}}^{\star})\leq M$, so that~\eqref{eq:power} is satisfied. Since $c$ is sufficiently small, we may assume $c\leq\frac{1}{2}$; moreover, since $|\operatorname{tr}(\bm{R}_{\bm{X}}^{\star}\rv{E}_m)|\leq c\rho^{-s/2}\operatorname{tr}(\bm{R}_{\bm{X}}^{\star})$, we have $\gamma\in[\frac{2}{3},2]$ and $|\gamma-1|\leq 2c\rho^{-s/2}$.

\subsubsection{Error Probability Analysis}
The following lemma bounds the probability that the noiseless channel output corresponding to the random codeword in~\eqref{eq:random_codeword} falls into an arbitrary given ball.
\begin{lemma}
\label{lem:small_ball_probability}
Let the random codeword $\rv{X}$ be given by~\eqref{eq:random_codeword}. There exists a constant $C>0$ independent of $(\rho,\bm{H}_{\mathrm{c}},\bm{Y}_0,u)$ such that, for almost every channel realization $\rv{H}_{\mathrm{c}}=\bm{H}_{\mathrm{c}}$, any center $\bm{Y}_0\in\mathbb{C}^{N_{\mathrm{c}}\times T}$, and any radius $u\geq 1$,
\begin{align}
  \Pr\Bigl(\Bigl\|\sqrt{\frac{\rho}{M}}\bm{H}_{\mathrm{c}}\rv{X}-\bm{Y}_0\Bigr\|_F\leq u\Bigr)\leq Cu^{2KT}\rho^{-\mathcal{I}_s(\bm{\alpha}^+)},
  \label{eq:small_ball_probability}
\end{align}
where $\bm{\alpha}$ is defined as in Lemma~\ref{lem:mutual_information_upper_bound} and $\bm{\alpha}^+:=(\alpha_1^+,\ldots,\alpha_K^+)$.
\end{lemma}
\begin{IEEEproof}
See Appendix~\ref{app:small_ball_probability}.
\end{IEEEproof}

We now fix a communication channel realization $\rv{H}_{\mathrm{c}}=\bm{H}_{\mathrm{c}}$ and a codebook realization, and employ maximum-likelihood (ML) decoding. When $\sqrt{\gamma}\bm{X}_1$ is transmitted, the pairwise error probability, i.e., the probability that the ML decoder prefers $\sqrt{\gamma}\bm{X}_2$ to $\sqrt{\gamma}\bm{X}_1$, satisfies
\begin{align}
  P(\sqrt{\gamma}\bm{X}_1\to\sqrt{\gamma}\bm{X}_2\mid\bm{H}_{\mathrm{c}})
  &=\Pr\Bigl(\Bigl\|\rv{Y}_{\mathrm{c}}-\sqrt{\frac{\gamma\rho}{M}}\bm{H}_{\mathrm{c}}\bm{X}_2\Bigr\|_F^2\leq\Bigl\|\rv{Y}_{\mathrm{c}}-\sqrt{\frac{\gamma\rho}{M}}\bm{H}_{\mathrm{c}}\bm{X}_1\Bigr\|_F^2\Bigr) \notag\\
  &=Q\Bigl(\sqrt{\frac{\gamma\rho}{2M}}\bigl\|\bm{H}_{\mathrm{c}}(\bm{X}_1-\bm{X}_2)\bigr\|_F\Bigr) \notag\\
  &\overset{(a)}{\leq}\exp\Bigl(-\frac{\gamma}{4}\Bigl\|\sqrt{\frac{\rho}{M}}\bm{H}_{\mathrm{c}}(\bm{X}_1-\bm{X}_2)\Bigr\|_F^2\Bigr) \notag\\
  &\overset{(b)}{\leq}\exp\Bigl(-\frac{1}{6}\Bigl\|\sqrt{\frac{\rho}{M}}\bm{H}_{\mathrm{c}}(\bm{X}_1-\bm{X}_2)\Bigr\|_F^2\Bigr),
  \label{eq:pairwise_error_probability}
\end{align}
where (a) uses $Q(x)\leq e^{-x^2/2}$, and (b) uses $\gamma\geq\frac{2}{3}$. Let $\mathbb{E}_{\mathcal{C}}[\cdot]$ denote the expectation over the random codebook. Then
\begin{align}
  \mathbb{E}_{\mathcal{C}}\bigl[P(\sqrt{\gamma}\rv{X}_1\to\sqrt{\gamma}\rv{X}_2\mid\bm{H}_{\mathrm{c}})\bigr]
  &\overset{(a)}{\leq}\mathbb{E}_{\rv{X}_1,\rv{X}_2}\Bigl[\exp\Bigl(-\frac{1}{6}\Bigl\|\sqrt{\frac{\rho}{M}}\bm{H}_{\mathrm{c}}(\rv{X}_1-\rv{X}_2)\Bigr\|_F^2\Bigr)\Bigr] \notag\\
  &\overset{(b)}{\leq}\sup_{\bm{Y}_0\in\mathbb{C}^{N_{\mathrm{c}}\times T}}\mathbb{E}_{\rv{X}}\Bigl[\exp\Bigl(-\frac{1}{6}\Bigl\|\sqrt{\frac{\rho}{M}}\bm{H}_{\mathrm{c}}\rv{X}-\bm{Y}_0\Bigr\|_F^2\Bigr)\Bigr],
  \label{eq:average_pep}
\end{align}
where (a) follows from the final upper bound in~\eqref{eq:pairwise_error_probability}, which does not involve the common normalization factor $\gamma$ and depends only on the mutually independent original random codewords $\rv{X}_1$ and $\rv{X}_2$, and (b) follows by first fixing $\rv{X}_1=\bm{X}_1$ and setting $\bm{Y}_0=\sqrt{\rho/M}\,\bm{H}_{\mathrm{c}}\bm{X}_1$. For any $\bm{Y}_0$, partitioning the received signal space into the concentric spherical shells $\{n\leq\|\sqrt{\rho/M}\,\bm{H}_{\mathrm{c}}\rv{X}-\bm{Y}_0\|_F<n+1\}$, $n\geq 0$, yields
\begin{align}
  \mathbb{E}_{\rv{X}}\Bigl[\exp\Bigl(-\frac{1}{6}\Bigl\|\sqrt{\frac{\rho}{M}}\bm{H}_{\mathrm{c}}\rv{X}-\bm{Y}_0\Bigr\|_F^2\Bigr)\Bigr]
  &\overset{(a)}{\leq}\sum_{n=0}^{\infty}e^{-n^2/6}\Pr\Bigl(\Bigl\|\sqrt{\frac{\rho}{M}}\bm{H}_{\mathrm{c}}\rv{X}-\bm{Y}_0\Bigr\|_F<n+1\Bigr) \notag\\
  &\overset{(b)}{\leq}C\rho^{-\mathcal{I}_s(\bm{\alpha}^+)}\sum_{n=0}^{\infty}e^{-n^2/6}(n+1)^{2KT} \notag\\
  &=C'\rho^{-\mathcal{I}_s(\bm{\alpha}^+)},
  \label{eq:pep_small_ball_bound}
\end{align}
where (a) uses the fact that the integrand does not exceed $e^{-n^2/6}$ on the $n$th shell, (b) follows from Lemma~\ref{lem:small_ball_probability} with $u=n+1$, and the constant $C'<\infty$ is independent of $(\rho,\bm{H}_{\mathrm{c}},\bm{Y}_0)$; without loss of generality, we take $C'\geq 1$. With $P_e(\bm{H}_{\mathrm{c}})$ still denoting the error probability of this codebook given $\rv{H}_{\mathrm{c}}=\bm{H}_{\mathrm{c}}$, we have
\begin{align}
  \mathbb{E}_{\mathcal{C}}\bigl[P_e(\bm{H}_{\mathrm{c}})\bigr]
  &\overset{(a)}{\leq}\min\bigl\{1,C'(N_{\rho}-1)\rho^{-\mathcal{I}_s(\bm{\alpha}^+)}\bigr\} \notag\\
  &\overset{(b)}{\leq}\min\bigl\{1,C'\rho^{Tr-\mathcal{I}_s(\bm{\alpha}^+)}\bigr\} \notag\\
  &\overset{(c)}{\leq}C'\rho^{-(\mathcal{I}_s(\bm{\alpha}^+)-Tr)^+},
  \label{eq:conditional_achievable_error_exponent}
\end{align}
where (a) follows from the union bound together with~\eqref{eq:average_pep} and~\eqref{eq:pep_small_ball_bound}, (b) uses $N_{\rho}-1\leq\rho^{Tr}$, and (c) uses $C'\geq 1$.

We now average over $\rv{H}_{\mathrm{c}}$. By~\eqref{eq:eigen_density}, $p(\bm{\beta})\leq C_0(\log\rho)^K\rho^{-\bm{q}^T\bm{\beta}}$ for any $\beta_1<\cdots<\beta_K$. Fix any $\delta>0$. When $\rho$ is large enough that $\log(2M)/\log\rho\leq\delta$,
\begin{align}
  \mathbb{E}_{\mathcal{C}}\bigl[P_e(\rho)\bigr]
  &=\mathbb{E}_{\rv{H}_{\mathrm{c}}}\bigl[\mathbb{E}_{\mathcal{C}}[P_e(\rv{H}_{\mathrm{c}})]\bigr] \notag\\
  &\overset{(a)}{\leq}C'\,\mathbb{E}\Bigl[\rho^{-(\mathcal{I}_s(\bm{\alpha}^+)-Tr)^+}\Bigr] \notag\\
  &\overset{(b)}{\leq}C'\Pr(\beta_1<-\delta) \notag\\
  &\quad+C'C_0(\log\rho)^K\int_{-\delta\leq\beta_1\leq\cdots\leq\beta_K}\rho^{-\bm{q}^T\bm{\beta}-(\mathcal{I}_s(\beta_1+2\delta,\ldots,\beta_K+2\delta)-Tr)^+}\,\mathrm{d}\bm{\beta} \notag\\
  &\overset{(c)}{\leq}C'\Pr(\beta_1<-\delta)+C'C_0(\log\rho)^K\rho^{2\delta MN_{\mathrm{c}}}\int_{0\leq\beta_1\leq\cdots\leq\beta_K}\rho^{-\bm{q}^T\bm{\beta}-(\mathcal{I}_s(\bm{\beta})-Tr)^+}\,\mathrm{d}\bm{\beta} \notag\\
  &\overset{(d)}{\,\dot{\leq}\,}\rho^{2\delta MN_{\mathrm{c}}-d_L(r,s)},
  \label{eq:achievable_error_exponent}
\end{align}
where (a) follows from~\eqref{eq:conditional_achievable_error_exponent}; (b) splits the expectation into two parts, $\beta_1<-\delta$ and $\beta_1\geq-\delta$: the integrand of the former does not exceed $1$, whereas, for the latter,~\eqref{eq:ostrowski} gives $\alpha_i\leq\beta_i+\log(2M)/\log\rho\leq\beta_i+\delta$, which, together with $\beta_i\geq-\delta$, yields $\alpha_i^+\leq\beta_i+2\delta$, and the bound then follows from the above upper bound on the density and the fact that $\mathcal{I}_s$ is nonincreasing in each component; (c) follows from the change of variables $\beta_i+2\delta\to\beta_i$, the identity $\sum_{i=1}^{K}q_i=MN_{\mathrm{c}}$, and the enlargement of the integration region to $\beta_1\geq 0$; and (d) holds because $\rho^{-\beta_1}\leq\|\bm{H}_{\mathrm{c}}\|_F^2$, so that $\Pr(\beta_1<-\delta)\leq\Pr(\|\rv{H}_{\mathrm{c}}\|_F^2>\rho^{\delta})$ decays superpolynomially in $\rho$, while the integral is bounded by applying~\eqref{eq:laplace_upper_bound} with $\mathcal{B}=\{0\leq\beta_1\leq\cdots\leq\beta_K\}$ and $F(\bm{\beta})=\bm{q}^T\bm{\beta}+(\mathcal{I}_s(\bm{\beta})-Tr)^+$; by~\eqref{eq:diversity_lower_bound}, $\inf_{\mathcal{B}}F=d_L(r,s)$, the factor $(\log\rho)^K$ cancels exactly, and letting first $\rho\to\infty$ and then $\zeta\downarrow 0$ yields the result. Since $\delta>0$ is arbitrary, we have
\begin{align}
  \mathbb{E}_{\mathcal{C}}\bigl[P_e(\rho)\bigr]\,\dot{\leq}\,\rho^{-d_L(r,s)}.
  \label{eq:avg_error_exponent}
\end{align}

\subsubsection{Distortion Analysis}
When $s\geq 1$, we have $\gamma=1$, and every codeword satisfies $\rv{R}_{\rv{X}_m}=\bm{R}_{\bm{X}}^{\star}$. By the discussion following~\eqref{eq:distortion_bound} and the result in Appendix~\ref{app:covariance_concentration}, $D=\Phi(\bm{R}_{\bm{X}}^{\star})=D^\star$; the sensing gain is therefore $\infty$, which is trivially at least $s$.

Now suppose that $s\in[0,1)$. By Proposition~\ref{prop:optimal_covariance}, $\frac{1}{2}\bm{I}_M\preceq\bm{R}_{\bm{X}}^{\star}\preceq 2\bm{I}_M$ for sufficiently large $\rho$. It follows from~\eqref{eq:achievable_covariance_deviation} that $\gamma\rv{R}_{\rv{X}_m}-\bm{R}_{\bm{X}}^{\star}=(\bm{R}_{\bm{X}}^{\star})^{1/2}\bigl(\gamma\rv{E}_m-(1-\gamma)\bm{I}_M\bigr)(\bm{R}_{\bm{X}}^{\star})^{1/2}$. On the one hand,
\begin{align}
  \bigl\|\gamma\rv{R}_{\rv{X}_m}-\bm{R}_{\bm{X}}^{\star}\bigr\|_F
  &\overset{(a)}{\leq}2\bigl(\gamma c\rho^{-s/2}+|\gamma-1|\sqrt{M}\bigr) \notag\\
  &\overset{(b)}{\leq}4(1+\sqrt{M})\,c\rho^{-s/2},
  \label{eq:normalized_deviation_upper}
\end{align}
where (a) uses $\lambda_{\max}(\bm{R}_{\bm{X}}^{\star})\leq 2$, the triangle inequality, and $\|\rv{E}_m\|_F\leq c\rho^{-s/2}$, and (b) uses $\gamma\leq 2$ and $|\gamma-1|\leq 2c\rho^{-s/2}$. On the other hand,
\begin{align}
  \frac{1}{N_{\rho}}\sum_{m=1}^{N_{\rho}}\bigl\|\gamma\rv{R}_{\rv{X}_m}-\bm{R}_{\bm{X}}^{\star}\bigr\|_F^2
  &\overset{(a)}{\geq}\frac{1}{4N_{\rho}}\sum_{m=1}^{N_{\rho}}\bigl\|\gamma\rv{E}_m-(1-\gamma)\bm{I}_M\bigr\|_F^2 \notag\\
  &\overset{(b)}{\geq}\frac{\gamma^2}{4}\mathsf{S},
  \label{eq:normalized_deviation_lower}
\end{align}
where $\mathsf{S}:=\frac{1}{N_{\rho}}\sum_{m=1}^{N_{\rho}}\bigl\|\rv{E}_m-\frac{1}{N_{\rho}}\sum_{k=1}^{N_{\rho}}\rv{E}_k\bigr\|_F^2$, (a) uses $\lambda_{\min}(\bm{R}_{\bm{X}}^{\star})\geq\frac{1}{2}$, and (b) uses the fact that $\sum_m\|\bm{A}_m-\bm{B}\|_F^2\geq\sum_m\bigl\|\bm{A}_m-\frac{1}{N_{\rho}}\sum_k\bm{A}_k\bigr\|_F^2$ for any $\bm{B}$, with $\bm{A}_m=\gamma\rv{E}_m$ and $\bm{B}=(1-\gamma)\bm{I}_M$.

We choose $c$ sufficiently small that the right-hand side of~\eqref{eq:normalized_deviation_upper} does not exceed $t_0$ in~\eqref{eq:local_quadratic_growth}. For a given codebook realization, the transmitted codeword $\sqrt{\gamma}\,\rv{X}_m$ has sample covariance matrix $\gamma\rv{R}_{\rv{X}_m}$. Since the codewords are equiprobable, $D=\frac{1}{N_{\rho}}\sum_{m=1}^{N_{\rho}}\Phi(\gamma\rv{R}_{\rv{X}_m})$, and the power normalization gives $\frac{1}{N_{\rho}}\sum_{m=1}^{N_{\rho}}\operatorname{tr}(\gamma\rv{R}_{\rv{X}_m})=\operatorname{tr}(\bm{R}_{\bm{X}}^{\star})$. When $\Phi$ is convex, it follows from~\eqref{eq:lagrangian_gap} and $\mu\bigl(\operatorname{tr}(\bm{R}_{\bm{X}}^{\star})-M\bigr)=0$ that $(D-D^\star)/a=\frac{1}{N_{\rho}}\sum_{m=1}^{N_{\rho}}g(\gamma\rv{R}_{\rv{X}_m})$.\footnote{For the nonconvex MMSE, we replace $g$ and~\eqref{eq:local_quadratic_growth} by $\widetilde{g}$ in Appendix~\ref{app:covariance_concentration} and~\eqref{eq:nonconvex_mmse_local}, respectively. Using $\frac{1}{N_{\rho}}\sum_{m=1}^{N_{\rho}}\operatorname{tr}(\gamma\rv{R}_{\rv{X}_m})=\operatorname{tr}(\bm{R}_{\bm{X}}^{\star})$ and $0\leq M-\operatorname{tr}(\bm{R}_{\bm{X}}^{\star})=O(\rho^{-1})$, we obtain $(D_{\mathrm{MMSE}}-D_{\mathrm{MMSE}}^\star)/D_{\mathrm{MMSE}}^\star=\frac{1}{N_{\rho}}\sum_{m=1}^{N_{\rho}}\widetilde{g}(\gamma\rv{R}_{\rv{X}_m})+O(\rho^{-1})$, and hence~\eqref{eq:achievable_sensing_bounds} still holds.} Hence, by~\eqref{eq:local_quadratic_growth}, \eqref{eq:normalized_deviation_upper}, and~\eqref{eq:normalized_deviation_lower},
\begin{align}
  \frac{\ell\gamma^2}{4}\mathsf{S}-O(\rho^{-1})\leq\frac{D-D^\star}{a}\leq 16(1+\sqrt{M})^2c^2L\rho^{-s}+O(\rho^{-1}).
  \label{eq:achievable_sensing_bounds}
\end{align}
Since the space of $M\times M$ Hermitian matrices has real dimension $M^2$ and the $\rv{E}_m$ are i.i.d. with zero mean, we have $\mathbb{E}[\mathsf{S}]=(1-\frac{1}{N_{\rho}})\frac{M^2}{M^2+2}c^2\rho^{-s}\asymp\rho^{-s}$; moreover, $\mathsf{S}\leq\frac{1}{N_{\rho}}\sum_{m=1}^{N_{\rho}}\|\rv{E}_m\|_F^2\leq c^2\rho^{-s}$. Hence, by the Paley--Zygmund inequality~\cite{Paley1932},
\begin{align}
  \Pr\Bigl(\mathsf{S}\geq\frac{1}{2}\mathbb{E}[\mathsf{S}]\Bigr)\geq\frac{(\mathbb{E}[\mathsf{S}])^2}{4\mathbb{E}[\mathsf{S}^2]}\geq\frac{(\mathbb{E}[\mathsf{S}])^2}{4c^4\rho^{-2s}}\asymp 1.
  \label{eq:paley_zygmund}
\end{align}
On the event $\{\mathsf{S}\geq\frac{1}{2}\mathbb{E}[\mathsf{S}]\}$, it follows from~\eqref{eq:achievable_sensing_bounds}, $\gamma\in[\frac{2}{3},2]$, $\ell,L=\rho^{o(1)}$, $\mathbb{E}[\mathsf{S}]\asymp\rho^{-s}$, and $\rho^{-1}=o(\rho^{-s})$ that $(D-D^\star)/a\doteq\rho^{-s}$, i.e., the sensing gain is exactly $s$.

In summary, when $s\geq 1$, we choose a codebook realization satisfying $P_e(\rho)\leq\mathbb{E}_{\mathcal{C}}[P_e(\rho)]$. When $s\in[0,1)$,~\eqref{eq:avg_error_exponent} and~\eqref{eq:paley_zygmund} give
\begin{align}
  \mathbb{E}_{\mathcal{C}}\Bigl[P_e(\rho)\Bigm|\mathsf{S}\geq\frac{1}{2}\mathbb{E}[\mathsf{S}]\Bigr]
  \leq\frac{\mathbb{E}_{\mathcal{C}}[P_e(\rho)]}{\Pr\bigl(\mathsf{S}\geq\frac{1}{2}\mathbb{E}[\mathsf{S}]\bigr)}
  \,\dot{\leq}\,\rho^{-d_L(r,s)},
  \label{eq:conditional_codebook_error}
\end{align}
and hence there exists a codebook realization with $\mathsf{S}\geq\frac{1}{2}\mathbb{E}[\mathsf{S}]$ whose error probability does not exceed the left-hand side of~\eqref{eq:conditional_codebook_error}. The resulting code family satisfies the average power constraint~\eqref{eq:power}, its rate satisfies $\log N_{\rho}/(T\log\rho)\to r$, its sensing gain is at least $s$, and its error probability satisfies $P_e(\rho)\,\dot{\leq}\,\rho^{-d_L(r,s)}$, i.e.,
\begin{align}
  \liminf_{\rho\to\infty}\Bigl(-\frac{\log P_e(\rho)}{\log\rho}\Bigr)\geq d_L(r,s).
  \label{eq:achievability_result}
\end{align}
\begin{remark}
The result in~\eqref{eq:achievability_result} bounds only the limit inferior. For any $T\geq M$, however, a slight modification of the decoder ensures that the limit defining the diversity gain exists and equals $d_L(r,s)$: on the event $\mathcal{E}_{\rho}:=\{\|\rv{H}_{\mathrm{c}}\|_F^2\leq\rho^{-d_L(r,s)/(MN_{\mathrm{c}})}\}$, the decoder outputs a fixed codeword, whereas ML decoding is still used otherwise. Since $\Pr(\mathcal{E}_{\rho})\asymp\rho^{-d_L(r,s)}$ and the conditional error probability on $\mathcal{E}_{\rho}$ is at least $\frac{1}{2}$, the average error probability of the modified decoder satisfies $P_e'(\rho)\doteq\rho^{-d_L(r,s)}$, while the average power and the sensing distortion of the codebook remain unchanged. Hence, for a general block length, $d_L(r,s)$ is still a lower bound on the optimal diversity gain.
\end{remark}

\subsection{Matching Condition for Theorem~\ref{thm:optimal_dmst}}
\label{subsec:matching}

We now prove that $d_L(r,s)=d_U(r,s)$ when $T\geq M+N_{\mathrm{c}}$. Let
\begin{align}
  F(\bm{\alpha}):=\sum_{i=1}^{K}(M+N_{\mathrm{c}}+1-2i)\,\alpha_i+\bigl(\mathcal{I}_s(\bm{\alpha})-Tr\bigr)^+,
  \label{eq:matching_objective}
\end{align}
and let $\mathcal{A}^+:=\{\bm{\alpha}\in\mathbb{R}^K\mid 0\leq\alpha_1\leq\cdots\leq\alpha_K\}$; then $d_L(r,s)=\inf_{\bm{\alpha}\in\mathcal{A}^+}F(\bm{\alpha})$ by~\eqref{eq:diversity_lower_bound}. Since $\mathcal{A}(r,s)\subseteq\mathcal{A}^+$ and $(\mathcal{I}_s(\bm{\alpha})-Tr)^+=0$ on $\mathcal{A}(r,s)$,~\eqref{eq:diversity_upper_bound} gives
\begin{align}
  \inf_{\bm{\alpha}\in\mathcal{A}(r,s)}F(\bm{\alpha})=d_U(r,s).
  \label{eq:matching_outage_part}
\end{align}
It therefore suffices to show that, for any $\bm{\alpha}\in\mathcal{A}^+\setminus\mathcal{A}(r,s)$, there exists $\bm{\alpha}^\star\in\mathcal{A}(r,s)$ such that $F(\bm{\alpha}^\star)<F(\bm{\alpha})$.

Take any $\bm{\alpha}\in\mathcal{A}^+\setminus\mathcal{A}(r,s)$, i.e., $\mathcal{I}_s(\bm{\alpha})>Tr$. We must have $\alpha_1<1$, since otherwise $\mathcal{I}_s(\bm{\alpha})=0$. For $t\in[\alpha_1,1]$, let $\bm{\alpha}(t):=(\max\{\alpha_1,t\},\ldots,\max\{\alpha_K,t\})\in\mathcal{A}^+$. Since $\mathcal{I}_s(\bm{\alpha}(t))$ is continuous in $t$, with $\mathcal{I}_s(\bm{\alpha}(\alpha_1))=\mathcal{I}_s(\bm{\alpha})>Tr$ and $\mathcal{I}_s(\bm{\alpha}(1))=0\leq Tr$, there exists $t^\star\in(\alpha_1,1]$ such that $\mathcal{I}_s(\bm{\alpha}(t^\star))=Tr$. Let $\bm{\alpha}^\star:=\bm{\alpha}(t^\star)$. Then $\bm{\alpha}^\star\in\mathcal{A}(r,s)$, $\alpha_i^\star\geq\alpha_i$, and $\alpha_1^\star=t^\star>\alpha_1$. It follows from $\mathcal{I}_s(\bm{\alpha}^\star)=Tr<\mathcal{I}_s(\bm{\alpha})$ and~\eqref{eq:matching_objective} that
\begin{align}
  F(\bm{\alpha}^\star)-F(\bm{\alpha})
  &=\sum_{i=1}^{K}(M+N_{\mathrm{c}}+1-2i)(\alpha_i^\star-\alpha_i)+\mathcal{I}_s(\bm{\alpha}^\star)-\mathcal{I}_s(\bm{\alpha}) \notag\\
  &\overset{(a)}{\leq}\sum_{i=1}^{K}\Bigl[(M+N_{\mathrm{c}}+1-2i)-\frac{2T-2i+1}{2}\Bigr](\alpha_i^\star-\alpha_i) \notag\\
  &=\sum_{i=1}^{K}\Bigl(M+N_{\mathrm{c}}-T+\frac{1}{2}-i\Bigr)(\alpha_i^\star-\alpha_i) \notag\\
  &\overset{(b)}{\leq}-\frac{1}{2}\sum_{i=1}^{K}(\alpha_i^\star-\alpha_i) \notag\\
  &\overset{(c)}{\leq}-\frac{1}{2}(t^\star-\alpha_1)<0,
  \label{eq:matching_decrease}
\end{align}
where (a) follows from~\eqref{eq:outage_prelog}: if $\alpha_i^\star=\alpha_i$, the $i$th increment is zero; if $\alpha_i^\star>\alpha_i$, then $0\leq\alpha_i<\alpha_i^\star=t^\star\leq 1$, so that $(1-\alpha_i^\star)^+-(1-\alpha_i)^+=-(\alpha_i^\star-\alpha_i)$, while $(1-s-x)^+$ is nonincreasing in $x$; (b) uses $T\geq M+N_{\mathrm{c}}$ and $i\geq 1$; and (c) uses $\alpha_i^\star\geq\alpha_i$ and $\alpha_1^\star=t^\star$. Therefore, for any $\bm{\alpha}\in\mathcal{A}^+\setminus\mathcal{A}(r,s)$,
\begin{align}
  F(\bm{\alpha})>F(\bm{\alpha}^\star)=\sum_{i=1}^{K}(M+N_{\mathrm{c}}+1-2i)\,\alpha_i^\star\geq d_U(r,s),
  \label{eq:matching_non_outage}
\end{align}
i.e., no point in the non-outage region attains a smaller value of $F$. Combining this with~\eqref{eq:matching_outage_part} gives
\begin{align}
  d_L(r,s)=\min\Bigl\{\inf_{\bm{\alpha}\in\mathcal{A}(r,s)}F(\bm{\alpha}),\inf_{\bm{\alpha}\in\mathcal{A}^+\setminus\mathcal{A}(r,s)}F(\bm{\alpha})\Bigr\}= d_U(r,s).
  \label{eq:matching_result}
\end{align}
For the code family constructed in Section~\ref{subsec:achievability}, combining the upper bound in Section~\ref{subsec:converse} with~\eqref{eq:achievability_result} and~\eqref{eq:matching_result} yields
\begin{align}
  d_U(r,s)=d_L(r,s)\leq\liminf_{\rho\to\infty}\Bigl(-\frac{\log P_e(\rho)}{\log\rho}\Bigr)\leq\limsup_{\rho\to\infty}\Bigl(-\frac{\log P_e(\rho)}{\log\rho}\Bigr)\leq d_U(r,s).
  \label{eq:limit_sandwich}
\end{align}
Hence, for this code family, the limit $-\lim_{\rho\to\infty}\frac{\log P_e(\rho)}{\log\rho}$ exists and equals $d_U(r,s)$, i.e., $d^\star(r,s)\geq d_U(r,s)$. Combining this with~\eqref{eq:converse_result}, we conclude that, when $T\geq M+N_{\mathrm{c}}$,
\begin{align}
  d^\star(r,s)=d_L(r,s)=d_U(r,s).
  \label{eq:theorem_result}
\end{align}
This completes the proof of Theorem~\ref{thm:optimal_dmst}.
\begin{remark}
The block-length condition in Theorem~\ref{thm:optimal_dmst} requires one more symbol than the random-coding condition $T\geq M+N_{\mathrm{c}}-1$ of the classical DMT~\cite{Zheng2003TIT}, and this extra symbol stems from the sensing constraint. Intuitively, errors in random coding arise from two types of events: the channel is in outage, or, in the absence of an outage, two codewords lie too close to each other at the receiver. The upper and lower bounds match only when the former dominates. When $s=0$, both the radial and the angular degrees of freedom can be used to distinguish the codewords, and $T\geq M+N_{\mathrm{c}}-1$ is sufficient. When $s>0$, the radial degrees of freedom are compressed and buried in the noise in deep fades, so that the codewords become harder to distinguish and random coding requires one more symbol. Specifically, if $T=M+N_{\mathrm{c}}-1$ and $s\in(0,1]$, the upper and lower bounds match if and only if $r\geq s-\frac{s}{2T}$; for smaller $r$, they differ by $\frac{s}{2}-\frac{Tr}{2T-1}$.
\end{remark}
\begin{remark}
The above block-length condition stems from the random-coding proof and is not always necessary for achieving the optimal DMST. For example, in the scalar case of Section~\ref{subsec:scalar}, amplitude and phase-shift keying (APSK) constellations achieve the optimal DMST with $T=1$. For the classical DMT, structured space--time codes~\cite{Elia2006TIT,Tavildar2006TIT} have already relaxed the block-length condition of random coding. In the general MIMO case, whether $T\geq M+N_{\mathrm{c}}$ can be relaxed through similar codebook designs remains to be investigated.
\end{remark}

\section{Discussion}\label{sec:discussion}
To provide an intuitive understanding of the optimal DMST, Section~\ref{subsec:scalar} specializes the system model to the scalar case and explains the impact of the sensing constraint on diversity and multiplexing from three perspectives: sphere packing, $C(D)$, and the signal constellation. Section~\ref{subsec:angle_estimation} further discusses multi-target parameter estimation and analyzes the joint effect of the ST and the DRT when the sensing-optimal covariance matrix is rank-deficient.

\subsection{The Scalar Case}
\label{subsec:scalar}

We consider the scalar case $M=N_{\mathrm{c}}=N_{\mathrm{s}}=T=1$ and set $\kappa=1$ for simplicity. The system model then reduces to
\begin{subequations}\label{eq:scalar_model}
\begin{align}
  \mathsf{y}_{\mathrm{c}}&=\sqrt{\rho}\,\mathsf{h}_{\mathrm{c}}\mathsf{x}+\mathsf{z}_{\mathrm{c}}, \label{eq:scalar_model_c}\\
  \mathsf{y}_{\mathrm{s}}&=\sqrt{\rho}\,\mathsf{h}_{\mathrm{s}}\mathsf{x}+\mathsf{z}_{\mathrm{s}}, \label{eq:scalar_model_s}
\end{align}
\end{subequations}
where $\mathsf{h}_{\mathrm{c}}$, $\mathsf{h}_{\mathrm{s}}$, $\mathsf{z}_{\mathrm{c}}$, and $\mathsf{z}_{\mathrm{s}}$ are mutually independent and all distributed as $\mathcal{CN}(0,1)$. The sample covariance is $\mathsf{R}_{\mathsf{x}}=|\mathsf{x}|^2$, the power constraint is $\mathbb{E}[\mathsf{R}_{\mathsf{x}}]\leq 1$, and the sensing distortion is $D=\mathbb{E}[\Phi(\mathsf{R}_{\mathsf{x}})]$. Under the Gaussian prior, the functions $\Phi$ corresponding to all the metrics in Table~\ref{tab:normalization} are monotonically decreasing and strictly convex; hence, $R_{x}^{\star}=1$ and $D^\star=\Phi(1)$, i.e., the sensing-optimal signals lie on the unit circle $\mathcal{S}_{1,1}$. In this case, the polar decomposition~\eqref{eq:polar_decomposition} reduces to the amplitude--phase decomposition $\mathsf{x}=\mathsf{R}_{\mathsf{x}}^{1/2}e^{\mathrm{j}\theta_{\mathsf{x}}}$, and the sensing distortion depends only on the squared amplitude $\mathsf{R}_{\mathsf{x}}$ and not on the phase $\theta_{\mathsf{x}}$.

\begin{figure}[!t]
\centering
\subfloat[Typical annulus of the transmitted codewords]{\includegraphics{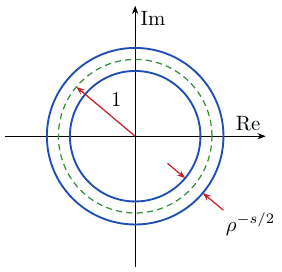}\label{fig:scalar_annulus}}
\hfil
\subfloat[Sphere packing in the unrolled received annulus]{\includegraphics{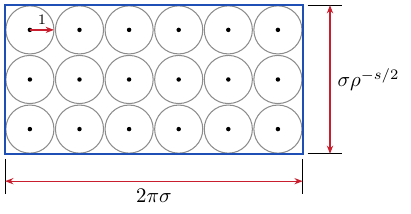}\label{fig:scalar_packing}}
\caption{Illustration of the geometric constraint and sphere packing in the scalar case, shown for $0<s\leq 1$ with annulus widths labeled on the SNR-exponent scale.}
\label{fig:scalar_sphere_packing}
\end{figure}
\subsubsection{Sphere-Packing Perspective}
\label{subsec:sphere_packing}
For $s\in(0,1]$, Proposition~\ref{prop:covariance_concentration} implies that almost all codewords lie in a typical annulus around the unit circle, with squared radii that deviate from $1$ by no more than $\rho^{-s/2}$ in the SNR-exponent sense (see Fig.~\ref{fig:scalar_annulus}). The larger $s$ is, the narrower the annulus becomes. When $s=0$, only the average power constraint is in effect, and the annulus width is of constant order. When $s>1$, the width of the annulus after channel scaling no longer exceeds the noise scale, and further narrowing does not affect the communication performance; this case can therefore be treated as $s=1$.

For a given fading state $\alpha\geq 0$, write $|h_{\mathrm{c}}|^2=\rho^{-\alpha}$ and $\sigma:=\sqrt{\rho}\,|h_{\mathrm{c}}|=\rho^{(1-\alpha)/2}$. After channel scaling, the received annulus has circumference $2\pi\sigma$ and, in the SNR-exponent sense, radial width $\sigma\rho^{-\min\{s,1\}/2}$ (see Fig.~\ref{fig:scalar_packing}), and its geometric packing number satisfies
\begin{align}
  N\asymp\max\{1,\sigma\}\cdot\max\bigl\{1,\sigma\rho^{-\min\{s,1\}/2}\bigr\}\doteq\rho^{\mathcal{I}_s(\alpha)},
  \label{eq:scalar_sphere_packing}
\end{align}
where $\mathcal{I}_s(\alpha)=\frac{1}{2}\bigl[(1-\alpha)^++(1-s-\alpha)^+\bigr]$ is exactly~\eqref{eq:outage_prelog} with $K=T=1$, and its two terms are the contributions of the phase and amplitude dimensions, respectively. Thus, the sensing constraint compresses only the amplitude dimension: when $s=0$, both dimensions can be fully exploited; when $0<s<1$, the usable range of the amplitude dimension shrinks; and when $s\geq 1$, the received annulus is no wider than the noise scale, and only the phase dimension contributes to the multiplexing gain.

\begin{figure}[!t]
\centering
\includegraphics[width=0.6\linewidth]{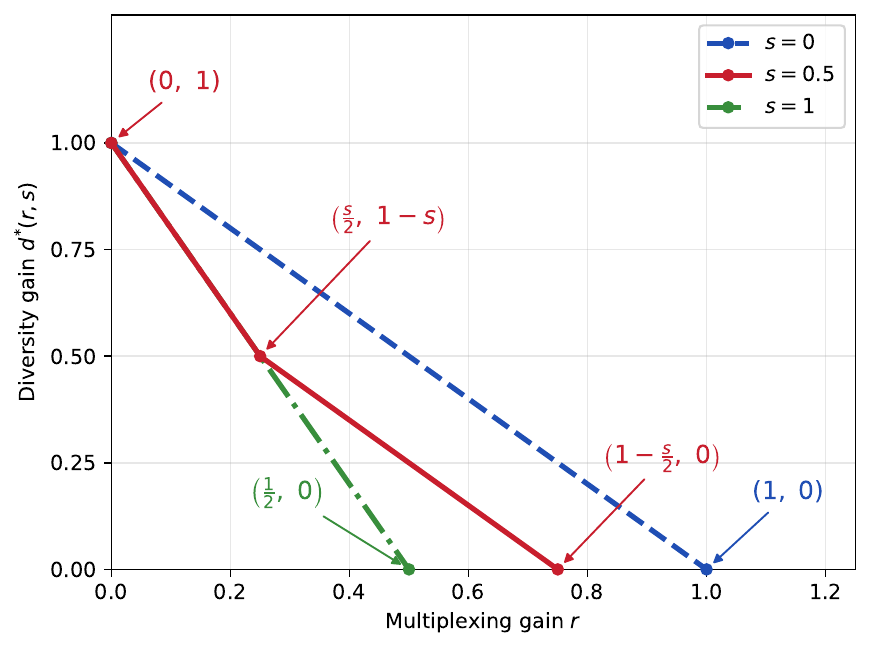}
\caption{Optimal DMST in the scalar case.}
\label{fig:scalar_dmst}
\end{figure}
\subsubsection{Optimal DMST}
\label{subsec:scalar_dmst}
By~\eqref{eq:scalar_sphere_packing}, the received annulus can accommodate $\rho^{\mathcal{I}_s(\alpha)}$ codewords in the SNR-exponent sense. For $r>0$, when $\mathcal{I}_s(\alpha)<r$, the annulus cannot accommodate all $\rho^{r}$ codewords, and an outage occurs. The outage probability is determined by the smallest $\alpha$ that causes an outage; hence,~\eqref{eq:diversity_upper_bound} reduces to
\begin{align}
  d_U(r,s)=\min\bigl\{\alpha\geq 0\bigm|\mathcal{I}_s(\alpha)\leq r\bigr\}.
  \label{eq:scalar_dmst_def}
\end{align}
Since $T=1$ does not satisfy the block-length condition of Theorem~\ref{thm:optimal_dmst}, the achievability of this upper bound needs to be established separately. For $r>0$, the APSK constellations in Section~\ref{subsec:constellation} achieve this upper bound; for $r=0$, binary antipodal signaling suffices to achieve it and also satisfies $D=D^\star$. Hence, $d^\star(r,s)=d_U(r,s)$, and solving~\eqref{eq:scalar_dmst_def} yields
\begin{align}
  d^\star(r,s)=
  \begin{cases}
    (1-r)^+, & s=0,\\[0.5ex]
    \max\bigl\{1-2r,\ 1-\frac{s}{2}-r\bigr\}^+, & 0<s<1,\\[0.5ex]
    (1-2r)^+, & s\geq 1.
  \end{cases}
  \label{eq:scalar_dmst}
\end{align}
As shown in Fig.~\ref{fig:scalar_dmst}, for $0<s<1$, the corner point $(\frac{s}{2},1-s)$ divides the curve into two regimes, which differ in whether the amplitude dimension is usable at the outage boundary:
\begin{itemize}
\item Low-rate regime $0<r\leq\frac{s}{2}$: The outage boundary is $\alpha=1-2r\geq 1-s$, i.e., an outage occurs only in deep fades. The annulus is then no wider than the noise scale, and only the phase dimension is usable; hence, $d^\star(r,s)=1-2r$ coincides with the curve for $s\geq 1$, and, for fixed $r$, further increasing the sensing gain incurs no additional communication cost.
\item High-rate regime $\frac{s}{2}<r<1-\frac{s}{2}$: The outage boundary is $\alpha=1-\frac{s}{2}-r\in(0,1-s)$, i.e., milder fades already cause an outage. The annulus is then still wider than the noise scale, and both the phase and amplitude dimensions are usable; moreover, $d^\star(r,s)+r+\frac{s}{2}=1$, i.e., each unit increase in the sensing gain costs $\frac{1}{2}$ unit of either the diversity gain or the multiplexing gain.
\end{itemize}

\subsubsection{\texorpdfstring{$C(D)$ Perspective}{C(D) Perspective}}
\label{subsec:scalar_cd}

We now heuristically establish the connection between $C(D)$ and $d^\star(r,s)$. Let $\mathcal{F}:=\bigl\{P_{\mathsf{R}_{\mathsf{x}}}\bigm|\mathbb{E}[\Phi(\mathsf{R}_{\mathsf{x}})]\leq D,\ \mathbb{E}[\mathsf{R}_{\mathsf{x}}]\leq 1\bigr\}$. Given $\mathsf{h}_{\mathrm{c}}=h_{\mathrm{c}}$, $C(D)$ is given by
\begin{align}
  C(D)
  &:=\max_{P_{\mathsf{x}}:\,P_{\mathsf{R}_{\mathsf{x}}}\in\mathcal{F}}I(\mathsf{x};\mathsf{y}_{\mathrm{c}}\mid\mathsf{h}_{\mathrm{c}}=h_{\mathrm{c}}) \notag\\
  &=\max_{P_{\mathsf{R}_{\mathsf{x}}}\in\mathcal{F}}I(\mathsf{x};\mathsf{y}_{\mathrm{c}}\mid\mathsf{h}_{\mathrm{c}}=h_{\mathrm{c}})\Big|_{\theta_{\mathsf{x}}\sim\operatorname{Unif}[0,2\pi)},
  \label{eq:scalar_cd}
\end{align}
where the second equality holds because the constraints act only on $P_{\mathsf{R}_{\mathsf{x}}}$ and because, by the circular symmetry of the noise, the optimal phase is uniformly distributed over $[0,2\pi)$ and independent of $\mathsf{R}_{\mathsf{x}}$~\cite{Shamai1995}.\footnote{This result extends to the MIMO case. By the unitary invariance of the noise, right-multiplying the codeword by any $T\times T$ unitary matrix changes neither the sample covariance matrix nor the mutual information. Hence, by the concavity of the mutual information in the input distribution, we may assume without loss of generality that $\rv{X}=\sqrt{T}\,\rv{R}_{\rv{X}}^{1/2}\rv{Q}$, where $\rv{Q}\in\mathcal{S}_{T,M}$ is Haar distributed and independent of $\rv{R}_{\rv{X}}$; this form also holds for rank-deficient $\rv{R}_{\rv{X}}$.}

Let $(D-D^\star)/a=\rho^{-s}$ and $\alpha\geq 0$. On the one hand, arguments analogous to those of Proposition~\ref{prop:covariance_concentration} and Lemma~\ref{lem:mutual_information_upper_bound} give $C(D)\leq\mathcal{I}_s(\alpha)\log\rho+o(\log\rho)$. On the other hand, inspired by the random codeword in~\eqref{eq:random_codeword}, we take an independent and uniform phase and let $\mathsf{R}_{\mathsf{x}}$ be uniformly distributed over the annulus $|\mathsf{R}_{\mathsf{x}}-1|\leq c\rho^{-s/2}$ ($\mathsf{R}_{\mathsf{x}}=1$ for $s\geq 1$), where $c$ is the same as in~\eqref{eq:hermitian_ball}. Since $\mathbb{E}[\mathsf{R}_{\mathsf{x}}]=1$, the first-order term of $\Phi$ at $\mathsf{R}_{\mathsf{x}}=1$ vanishes in expectation, and the normalized distortion gap is $O(c^2\rho^{-s})$; hence, this input satisfies the distortion constraint for sufficiently small $c$. By an argument analogous to that of Lemma~\ref{lem:small_ball_probability}, its mutual information is at least $\mathcal{I}_s(\alpha)\log\rho-o(\log\rho)$. Therefore,
\begin{align}
  C(D)=\mathcal{I}_s(\alpha)\log\rho+o(\log\rho),
  \label{eq:scalar_cd_prelog}
\end{align}
i.e., confining $\mathsf{R}_{\mathsf{x}}$ to the annulus incurs no loss of degrees of freedom in the SNR-exponent sense. Furthermore, for $r>0$, one expects that
\begin{align}
  \Pr\bigl(C(D)<r\log\rho\bigr)\doteq\Pr\bigl(\mathcal{I}_s(\alpha)<r\bigr)\doteq\rho^{-d^\star(r,s)},
  \label{eq:scalar_cd_outage}
\end{align}
i.e., the DMST can be interpreted as the outage exponent of $C(D)$, just as the classical DMT is the outage exponent of the channel capacity. A rigorous proof would further require handling the atypical part of continuous inputs and establishing remainder bounds that are uniform in the channel realization, which we do not pursue here.

\begin{figure}[!t]
\centering
\includegraphics{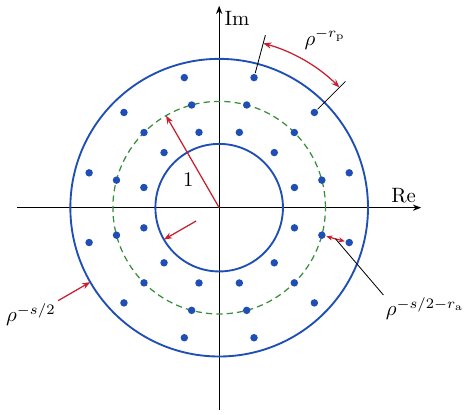}
\caption{Illustration of the APSK constellation (ring spacings are for illustration only).}
\label{fig:apsk}
\end{figure}
\subsubsection{Constellation Perspective}
\label{subsec:constellation}
As shown in Fig.~\ref{fig:apsk}, discretizing the above continuous input distribution within the annulus yields an APSK constellation. Let $r_{\mathrm{p}},r_{\mathrm{a}}\geq 0$ denote the multiplexing gains of the phase and amplitude dimensions, respectively, with $r_{\mathrm{p}}+r_{\mathrm{a}}=r$. The phase takes $\max\{2,\lceil\rho^{r_{\mathrm{p}}}\rceil\}$ equally spaced values, and all amplitude levels share the same initial phase. The squared amplitude $\mathsf{R}_{\mathsf{x}}$ takes $\lceil\rho^{r_{\mathrm{a}}}\rceil$ equally spaced values from $1-c\rho^{-s/2}$ to $1+c\rho^{-s/2}$; if there is only one level, we set $\mathsf{R}_{\mathsf{x}}=1$. All constellation points are equiprobable, and $\mathbb{E}[\mathsf{R}_{\mathsf{x}}]=1$ by symmetry.

Let $d_{\min}$ denote the minimum distance of the constellation. Then $d_{\min}\asymp\min\{\rho^{-r_{\mathrm{p}}},\rho^{-s/2-r_{\mathrm{a}}}\}$, where the two terms stem from the phase and amplitude directions, respectively, and only the first term is present in the single-level case. When $|\mathsf{z}_{\mathrm{c}}|<\sqrt{\rho}\,|\mathsf{h}_{\mathrm{c}}|d_{\min}/2$, nearest-neighbor decoding is correct, and hence
\begin{align}
  P_e(\rho)\leq\mathbb{E}\bigl[e^{-\rho|\mathsf{h}_{\mathrm{c}}|^2 d_{\min}^2/4}\bigr]=\bigl(1+\rho d_{\min}^2/4\bigr)^{-1}.
  \label{eq:apsk_pe_upper}
\end{align}
Therefore, the diversity gain is at least $\min\{1-2r_{\mathrm{p}},1-s-2r_{\mathrm{a}}\}^+$, or at least $(1-2r_{\mathrm{p}})^+$ in the single-level case. Combined with the upper bound $d_U(r,s)$, this shows that the optimal DMST is achieved by choosing the constellation as follows:
\begin{itemize}
\item When $s\geq 1$, or when $0<s<1$ and $r\leq\frac{s}{2}$, constant-modulus phase-shift keying (PSK) is used, which achieves a diversity gain of $(1-2r)^+$ with $D=D^\star$.
\item When $0\leq s<1$ and $r>\frac{s}{2}$, APSK with $r_{\mathrm{p}}=\frac{r}{2}+\frac{s}{4}$ and $r_{\mathrm{a}}=\frac{r}{2}-\frac{s}{4}$ is used, which makes the minimum distances in the two directions of the same order and achieves a diversity gain of $(1-\frac{s}{2}-r)^+$. In particular, for $s=0$, the diversity gain is $(1-r)^+$, the same as that of quadrature amplitude modulation (QAM).
\end{itemize}
Geometrically, for $0\leq s\leq 1$, the optimal DMST is the upper envelope of the DMT of PSK and the DMT of QAM shifted to the left by $\frac{s}{2}$, where the shift stems from the factor $\rho^{-s/2}$ by which the area of the annulus is reduced relative to that of the disk. As $s$ increases, the optimal constellation transitions from wide-annulus APSK to PSK.

We next verify the sensing gain of the above constellations. Since $\mathbb{E}[\mathsf{R}_{\mathsf{x}}]=1$, the first-order term in the expansion of $\Phi$ at $\mathsf{R}_{\mathsf{x}}=1$ has zero mean, while the normalized second-order coefficient is constant in the SNR-exponent sense; hence, $(D-D^\star)/a\doteq\mathbb{E}[(\mathsf{R}_{\mathsf{x}}-1)^2]$, i.e., the sensing gain equals the exponent at which the variance of the symbol energy decays with the SNR. For multi-ring APSK, this variance is of the same order as $\rho^{-s}$, and the sensing gain is $s$; for constant-modulus PSK, the variance is zero, so that $D=D^\star$ and the sensing gain is $\infty$. Therefore, both types of constellations achieve a sensing gain of at least $s$, which establishes $d^\star(r,s)=d_U(r,s)$.

The variance of the symbol energy is also consistent with the sensing metrics adopted in existing works on ISAC constellation design: the fourth moment or the kurtosis is used in~\cite{Du2024TSP,Lu2026Network,Liu2026JSAC}, and the variance of the symbol energy is used in~\cite{Shao2026APSK}. Under unit average power, $\mathbb{E}[(\mathsf{R}_{\mathsf{x}}-1)^2]=\mathbb{E}[|\mathsf{x}|^4]-1$, and these metrics are therefore equivalent. Furthermore, Y{\i}lmaz et al.~\cite{Yilmaz2026Superposition} proved from a capacity perspective that, when the kurtosis constraint is active, the optimal input consists of finitely many concentric rings, in agreement with the multi-ring structure here.

\subsection{Multi-Target Parameter Estimation}
\label{subsec:angle_estimation}
The preceding analysis concerns the estimation of the full TRM, for which $\bm{R}_{\bm{X}}^{\star}\to\bm{I}_M$ and only the DRT remains between S\&C. In parametric sensing tasks, such as the estimation of the angles and reflection coefficients of multiple targets, the sensing-optimal signal often needs to illuminate only a few spatial directions; a similar phenomenon also arises in single-target detection~\cite{Chen2026arXiv}. In this case, $\bm{R}_{\bm{X}}^{\star}$ may be rank-deficient even at high SNR, and the ST therefore reappears.

Consider $N_{\mathrm{t}}$ point targets, for which the sensing channel is
\begin{align}
  \bm{H}_{\mathrm{s}}(\bm{\xi})=\sum_{n=1}^{N_{\mathrm{t}}}b_n\,\bm{a}(\theta_n)\bm{v}^T(\theta_n),
  \label{eq:multi_target_channel}
\end{align}
where $\bm{a}(\theta)\in\mathbb{C}^{N_{\mathrm{s}}}$ and $\bm{v}(\theta)\in\mathbb{C}^{M}$ are the receive and transmit steering vectors, respectively. The parameter vector to be estimated, $\bm{\xi}\in\mathbb{R}^{3N_{\mathrm{t}}}$, consists of $\theta_n$, $\operatorname{Re}b_n$, and $\operatorname{Im}b_n$; its prior distribution is known, with prior Fisher information matrix $\bm{J}_{\bm{\xi}}\succ\bm{0}$. Adopting the BCRB as in~\cite{Xiong2023TIT}, we take $\Phi(\bm{R}):=\operatorname{tr}\bigl((\rho\mathcal{J}(\bm{R})+\bm{J}_{\bm{\xi}})^{-1}\bigr)$ and $a=D^\star$, where $\mathcal{J}(\bm{R})$ is linear in $\bm{R}$~\cite{Bekkerman2006TSP,Li2008TSP,Liu2022TSP}, with its $(i,j)$th entry given by
\begin{align}
  [\mathcal{J}(\bm{R})]_{ij}:=\frac{2\kappa T}{M}\mathbb{E}_{\bm{\xi}}\!\left[\operatorname{Re}\operatorname{tr}\!\left(\frac{\partial\bm{H}_{\mathrm{s}}}{\partial\xi_i}\bm{R}\left(\frac{\partial\bm{H}_{\mathrm{s}}}{\partial\xi_j}\right)^H\right)\right].
  \label{eq:angle_fim}
\end{align}
Hence, $\Phi$ is convex, and $D^\star=\Phi(\bm{R}_{\bm{X}}^{\star})$ still holds.

As $\rho\to\infty$, $\rho\Phi(\bm{R})$ increases monotonically and converges to $\Phi_\infty(\bm{R}):=\operatorname{tr}\bigl(\mathcal{J}(\bm{R})^{-1}\bigr)$. Suppose that the minimum of $\Phi_\infty$ over $\{\bm{R}\succeq\bm{0}\mid\operatorname{tr}(\bm{R})\leq M\}$ is finite and that the minimizer $\bm{R}_{\infty}^\star$ is unique; then $\bm{R}_{\bm{X}}^{\star}\to\bm{R}_{\infty}^\star$. In this case, $\Phi_\infty$ restricted to $\operatorname{col}(\bm{R}_{\infty}^\star)$ is locally strongly convex near $\bm{R}_{\infty}^\star$, and $\operatorname{rank}^2(\bm{R}_{\infty}^\star)\leq\frac{7N_{\mathrm{t}}^2+N_{\mathrm{t}}}{2}$.\footnote{If there were a nonzero Hermitian matrix $\bm{W}$ supported on $\operatorname{col}(\bm{R}_{\infty}^\star)$ such that $\mathcal{J}(\bm{W})=\bm{0}$, then optimality and homogeneity would give $\operatorname{tr}(\bm{W})=0$, so that $\bm{R}_{\infty}^\star+t\bm{W}$ would also be optimal for all sufficiently small $|t|$, contradicting the uniqueness. Hence, $\mathcal{J}$ is injective on this real vector space of dimension $\operatorname{rank}^2(\bm{R}_{\infty}^\star)$, and the local strong convexity follows. Moreover, since $\frac{\partial\bm{H}_{\mathrm{s}}}{\partial\operatorname{Im}b_n}=\mathrm{j}\frac{\partial\bm{H}_{\mathrm{s}}}{\partial\operatorname{Re}b_n}$, $\mathcal{J}(\bm{R})$ contains at most $\frac{7N_{\mathrm{t}}^2+N_{\mathrm{t}}}{2}$ independent real entries, which yields the upper bound on $\operatorname{rank}(\bm{R}_{\infty}^\star)$.} Therefore, $\bm{R}_{\infty}^\star$ is necessarily rank-deficient whenever $M^2>\frac{7N_{\mathrm{t}}^2+N_{\mathrm{t}}}{2}$.

In what follows, we consider the case $\operatorname{rank}(\bm{R}_{\infty}^\star)<M$ and assume that $\bm{R}_{\infty}^\star$ satisfies the strict complementarity condition; then $\operatorname{rank}(\bm{R}_{\bm{X}}^{\star})=\operatorname{rank}(\bm{R}_{\infty}^\star)$ for all sufficiently large $\rho$. Let the columns of $\bm{U}_\star$ and $\bm{U}_\perp$ form orthonormal bases of $\operatorname{col}(\bm{R}_{\bm{X}}^{\star})$ and its orthogonal complement, respectively. Unlike in the full-rank case of Proposition~\ref{prop:covariance_concentration}, $\bm{R}_{\bm{X}}^{\star}$ now lies on the boundary of the positive semidefinite cone. By the Karush--Kuhn--Tucker (KKT) conditions~\cite{Boyd2004}, the strict complementarity condition, and the convexity of $g$ in~\eqref{eq:lagrangian_gap}, there exists an SNR-independent constant $\mu_\perp>0$ such that, for all sufficiently large $\rho$,
\begin{align}
  g(\bm{R})\geq\mu_\perp\operatorname{tr}\bigl(\bm{U}_\perp^H\bm{R}\bm{U}_\perp\bigr),
  \label{eq:null_space_linear_growth}
\end{align}
i.e., the distortion excess grows at least linearly, rather than quadratically, with the transmit power leaked into the null space. Combining this with~\eqref{eq:gap_controls_g} and Markov's inequality shows that, for any $s>0$ and $\epsilon>0$, a sensing gain of at least $s$ requires
\begin{align}
  \Pr\bigl(\operatorname{tr}(\bm{U}_\perp^H\rv{R}_{\rv{X}}\bm{U}_\perp)>\rho^{-s+\epsilon}\bigr)\leq\mu_\perp^{-1}\rho^{-\epsilon+o(1)}.
  \label{eq:null_space_constraint}
\end{align}

When the ST and the DRT coexist, a rigorous characterization of the DMST is left for future work; here, we examine only its endpoints through a heuristic count of the degrees of freedom. Let $\rv{X}_{\parallel}:=\bm{U}_\star^H\rv{X}$ and $\rv{X}_{\perp}:=\bm{U}_\perp^H\rv{X}$. By~\eqref{eq:null_space_constraint}, the amplitude of $\rv{X}_{\perp}$ is compressed to the order $\rho^{-s/2}$; by the above local strong convexity, $T^{-1}\rv{X}_{\parallel}\rv{X}_{\parallel}^H$ is also expected to concentrate at the scale $\rho^{-s/2}$. Consequently, among the $2MT$ real degrees of freedom of a codeword, the $2T\operatorname{rank}(\bm{R}_{\bm{X}}^{\star})-\operatorname{rank}^2(\bm{R}_{\bm{X}}^{\star})$ angular degrees of freedom of $\rv{X}_{\parallel}$ remain at a constant scale, whereas the $\operatorname{rank}^2(\bm{R}_{\bm{X}}^{\star})$ radial degrees of freedom of $\rv{X}_{\parallel}$ and the $2T\bigl(M-\operatorname{rank}(\bm{R}_{\bm{X}}^{\star})\bigr)$ degrees of freedom of $\rv{X}_{\perp}$ are all compressed to the order $\rho^{-s/2}$. Suppose that $N_{\mathrm{c}}\geq M$. By the same sphere-packing argument as in Section~\ref{subsec:sphere_packing}, each real degree of freedom at these two scales contributes a multiplexing gain of $\frac{1}{2T}$ and $\frac{1}{2T}(1-s)^+$, respectively; hence, heuristically,
\begin{align}
  r_{\max}(s)=
  \begin{cases}
    M-\Bigl(M-\operatorname{rank}(\bm{R}_{\bm{X}}^{\star})+\dfrac{\operatorname{rank}^2(\bm{R}_{\bm{X}}^{\star})}{2T}\Bigr)s, & 0\leq s\leq 1,\\[3mm]
    \operatorname{rank}(\bm{R}_{\bm{X}}^{\star})-\dfrac{\operatorname{rank}^2(\bm{R}_{\bm{X}}^{\star})}{2T}, & s>1.
  \end{cases}
  \label{eq:angle_rmax}
\end{align}
When $r=0$, if the codeword difference has $\operatorname{rank}(\bm{R}_{\bm{X}}^{\star})$ singular values of order $1$ and $M-\operatorname{rank}(\bm{R}_{\bm{X}}^{\star})$ singular values of order $\rho^{-s/2}$, then each of the corresponding spatial modes contributes a diversity gain of $N_{\mathrm{c}}$ and $N_{\mathrm{c}}(1-s)^+$, respectively; hence, heuristically,
\begin{align}
  d_{\max}(s)=
  \begin{cases}
    MN_{\mathrm{c}}-N_{\mathrm{c}}\bigl(M-\operatorname{rank}(\bm{R}_{\bm{X}}^{\star})\bigr)s, & 0\leq s\leq 1,\\[2mm]
    N_{\mathrm{c}}\operatorname{rank}(\bm{R}_{\bm{X}}^{\star}), & s>1.
  \end{cases}
  \label{eq:angle_dmax}
\end{align}
When $\operatorname{rank}(\bm{R}_{\bm{X}}^{\star})=M$,~\eqref{eq:angle_rmax}--\eqref{eq:angle_dmax} reduce to the endpoints in~\eqref{eq:max_diversity} and~\eqref{eq:max_gains}.

Equations~\eqref{eq:angle_rmax}--\eqref{eq:angle_dmax} show that the losses caused by the ST and the DRT are clearly separable. For example, for $s\geq 1$,
\begin{align}
  r_{\max}&=M-\underbrace{\bigl(M-\operatorname{rank}(\bm{R}_{\bm{X}}^{\star})\bigr)}_{\text{ST}}-\underbrace{\frac{\operatorname{rank}^2(\bm{R}_{\bm{X}}^{\star})}{2T}}_{\text{DRT}}, \label{eq:angle_loss_rmax}\\
  d_{\max}&=MN_{\mathrm{c}}-\underbrace{N_{\mathrm{c}}\bigl(M-\operatorname{rank}(\bm{R}_{\bm{X}}^{\star})\bigr)}_{\text{ST}}. \label{eq:angle_loss_dmax}
\end{align}
Hence, the ST reduces both the maximum multiplexing gain and the maximum diversity gain, whereas the DRT reduces only the maximum multiplexing gain, and this loss vanishes as $T\to\infty$; both types of loss saturate at $s=1$. For comparison, Du et al.~\cite[Th.~4]{Du2026SDMT} rigorously characterized the three-way tradeoff involving the ST, but only under the deterministic sample covariance constraint and the condition $T\geq M+N_{\mathrm{c}}$.

In particular, when $D=D^\star$ is required,~\eqref{eq:gap_controls_g},~\eqref{eq:null_space_linear_growth}, and the local strong convexity imply that $\rv{R}_{\rv{X}}=\bm{R}_{\bm{X}}^{\star}$ almost surely for all sufficiently large $\rho$; at high SNR, the system is then equivalent to a channel with $\operatorname{rank}(\bm{R}_{\bm{X}}^{\star})$ transmit antennas in which only the angular degrees of freedom are available. By~\eqref{eq:endpoint_cases} (see also~\cite[Cor.~2]{Du2026SDMT}), when $T\geq\operatorname{rank}(\bm{R}_{\bm{X}}^{\star})+N_{\mathrm{c}}$, the optimal DMST is the piecewise-linear function connecting the points
\begin{align}
  (r_k,d_k)=\Bigl(k-\frac{k^2}{2T},\ \bigl(\operatorname{rank}(\bm{R}_{\bm{X}}^{\star})-k\bigr)(N_{\mathrm{c}}-k)\Bigr),
  \label{eq:angle_infinite_gain}
\end{align}
where $k=0,1,\ldots,\min\{\operatorname{rank}(\bm{R}_{\bm{X}}^{\star}),N_{\mathrm{c}}\}$. That is, the ST reduces the effective number of transmit antennas from $M$ to $\operatorname{rank}(\bm{R}_{\bm{X}}^{\star})$, whereas the DRT shifts the $k$th corner point to the left by $\frac{k^2}{2T}$.

\section{Conclusion}
\label{sec:conclusion}

By introducing the sensing gain, we have established a high-SNR theory of the DMST for MIMO ISAC systems: we derived upper and lower bounds on the DMST, identified the condition under which they match, and characterized the optimal tradeoff explicitly. The results show that, for sensing tasks based on TRM estimation, increasing the sensing gain does not reduce the maximum diversity gain, but lowers the maximum multiplexing gain and alters the piecewise-linear tradeoff curve between diversity and multiplexing; this effect saturates once the sensing gain reaches $1$ and gradually vanishes as the block length grows. We have also provided a preliminary analysis of parametric sensing tasks such as multi-target parameter estimation, which heuristically reveals the ST induced by a rank-deficient sensing-optimal covariance matrix and its joint impact on the diversity and multiplexing gains. These results offer a unified perspective on the fundamental S\&C performance limits of MIMO ISAC systems.

\appendices

\section{Proof of Proposition~\ref{prop:optimal_covariance}}
\label{app:optimal_covariance}
\begin{IEEEproof}
Let $\mathcal{R}:=\{\bm{R}\succeq\bm{0}\mid\operatorname{tr}(\bm{R})\leq M\}$, which is a compact set. We treat the estimation-error metrics and the mutual-information metrics separately.

\textit{1) MMSE, Linear MMSE (LMMSE), and BCRB:} Let $\Phi_{\mathrm{LMMSE}}(\bm{R})$ denote the normalized mean-squared error (MSE) of the complex-linear MMSE estimator based on $\rv{Y}_{\mathrm{s}}$. For any prior and any $\bm{R}\succeq\bm{0}$, the Bayesian information inequality~\cite{VanTrees2007} and the optimality of the MMSE estimator give
\begin{align}
  \Phi_{\mathrm{BCRB}}(\bm{R}) \leq \Phi_{\mathrm{MMSE}}(\bm{R}) \leq \Phi_{\mathrm{LMMSE}}(\bm{R}).
  \label{eq:mse_sandwich}
\end{align}
The prior Fisher information matrix $\bm{J}_{\mathrm{P}}$ is computed with respect to the real vector obtained by stacking the real and imaginary parts of $\operatorname{vec}(\rv{H}_{\mathrm{s}})$. Since the real and imaginary parts of the complex Gaussian noise $\rv{Z}_{\mathrm{s}}$ are i.i.d. $\mathcal{N}(0,1/2)$, the noise variance of the real-valued observation model is $1/2$, which introduces a factor of $2$ into the likelihood information matrix. Hence, by~\eqref{eq:phi_bcrb} and $\rho_{\mathrm{s}}=\kappa\rho$, the BCRB is $\Phi_{\mathrm{BCRB}}(\bm{R})=\frac{1}{MN_{\mathrm{s}}}\operatorname{tr}\bigl[\bigl(\bm{J}_{\mathrm{P}}+\frac{2\kappa\rho T}{M}\mathcal{L}(\bm{R})\bigr)^{-1}\bigr]$, where
\begin{align}
  \mathcal{L}(\bm{R}) :=
  \begin{bmatrix}
    \operatorname{Re}(\bm{R}^{T})\otimes\bm{I}_{N_{\mathrm{s}}} & -\operatorname{Im}(\bm{R}^{T})\otimes\bm{I}_{N_{\mathrm{s}}}\\
    \operatorname{Im}(\bm{R}^{T})\otimes\bm{I}_{N_{\mathrm{s}}} & \operatorname{Re}(\bm{R}^{T})\otimes\bm{I}_{N_{\mathrm{s}}}
  \end{bmatrix}
  \label{eq:real_representation}
\end{align}
is the real-valued representation of $\bm{R}^{T}\otimes\bm{I}_{N_{\mathrm{s}}}$, whose eigenvalues are those of $\bm{R}$, each repeated $2N_{\mathrm{s}}$ times. Since $\bm{J}_{\mathrm{P}}$ is finite, there exists a constant $C>0$, independent of $\rho$, such that $\bm{J}_{\mathrm{P}}\preceq 2C\bm{I}_{2MN_{\mathrm{s}}}$. By the monotonicity of the matrix inverse, for any $\bm{R}\succeq\bm{0}$,
\begin{align}
  \Phi_{\mathrm{BCRB}}(\bm{R})
  &\geq \frac{1}{MN_{\mathrm{s}}}\operatorname{tr}\Bigl[\Bigl(2C\bm{I}_{2MN_{\mathrm{s}}}+\frac{2\kappa\rho T}{M}\mathcal{L}(\bm{R})\Bigr)^{-1}\Bigr] \notag\\
  &= \frac{1}{MN_{\mathrm{s}}}\cdot 2N_{\mathrm{s}}\sum_{i=1}^{M}\frac{1}{2C+\frac{2\kappa\rho T}{M}\lambda_i(\bm{R})} \notag\\
  &= \frac{1}{\kappa\rho T}\sum_{i=1}^{M}\frac{1}{\lambda_i(\bm{R})+\epsilon_{\rho}},
  \label{eq:bcrb_lower_bound}
\end{align}
where $\epsilon_{\rho}:=CM/(\kappa\rho T)$. On the other hand, for any $\bm{R}\succ\bm{0}$ and any transmitted signal $\bm{X}$ satisfying $\bm{X}\bm{X}^{H}=T\bm{R}$, the least-squares estimate $\sqrt{M/(\kappa\rho)}\,\rv{Y}_{\mathrm{s}}\bm{X}^{H}(\bm{X}\bm{X}^{H})^{-1}=\rv{H}_{\mathrm{s}}+\widetilde{\rv{Z}}_{\mathrm{s}}$ is complex-linear in $\rv{Y}_{\mathrm{s}}$, and its normalized MSE is $\frac{1}{\kappa\rho T}\operatorname{tr}(\bm{R}^{-1})$. Hence, for any $\bm{R}\succ\bm{0}$,
\begin{align}
  \Phi_{\mathrm{LMMSE}}(\bm{R}) \leq \frac{\operatorname{tr}(\bm{R}^{-1})}{\kappa\rho T}.
  \label{eq:ls_bound}
\end{align}

Let $\Phi\in\{\Phi_{\mathrm{BCRB}},\Phi_{\mathrm{MMSE}},\Phi_{\mathrm{LMMSE}}\}$, and let $\bm{R}_{\bm{X}}^{\star}$ be any minimizer of $\Phi$ over $\mathcal{R}$. By~\eqref{eq:mse_sandwich}, the optimality of $\bm{R}_{\bm{X}}^{\star}$, and~\eqref{eq:ls_bound} with $\bm{R}=\bm{I}_M$, we have
\begin{align}
  \Phi_{\mathrm{BCRB}}(\bm{R}_{\bm{X}}^{\star})
  &\leq \Phi(\bm{R}_{\bm{X}}^{\star}) \notag\\
  &\leq \Phi(\bm{I}_M) \notag\\
  &\leq \Phi_{\mathrm{LMMSE}}(\bm{I}_M) \notag\\
  &\leq \frac{M}{\kappa\rho T}.
  \label{eq:mse_chain}
\end{align}
Combining this with~\eqref{eq:bcrb_lower_bound} yields
\begin{align}
  \sum_{i=1}^{M}\frac{1}{\lambda_i(\bm{R}_{\bm{X}}^{\star})+\epsilon_{\rho}} \leq M.
  \label{eq:mse_eigenvalue_bound}
\end{align}
Since all the terms are positive, $\lambda_{\min}(\bm{R}_{\bm{X}}^{\star})\geq\frac{1}{M}-\epsilon_{\rho}$, and hence $\bm{R}_{\bm{X}}^{\star}$ is uniformly positive definite at high SNR. By compactness, $\bm{R}_{\bm{X}}^{\star}$ has limit points as $\rho\to\infty$. Let $\bm{R}_{\infty}$ be any limit point; then $\lambda_{\min}(\bm{R}_{\infty})\geq\frac{1}{M}$. Taking the limit in~\eqref{eq:mse_eigenvalue_bound} along the corresponding subsequence and using $\operatorname{tr}(\bm{R}_{\infty})\leq M$, we obtain
\begin{align}
  M \geq \operatorname{tr}\bigl(\bm{R}_{\infty}^{-1}\bigr) \overset{(a)}{\geq} \frac{M^2}{\operatorname{tr}(\bm{R}_{\infty})} \geq M,
  \label{eq:mse_limit}
\end{align}
where (a) follows from the arithmetic--harmonic mean inequality applied to the eigenvalues of $\bm{R}_{\infty}$. Equality holds throughout if and only if the eigenvalues of $\bm{R}_{\infty}$ are all equal and $\operatorname{tr}(\bm{R}_{\infty})=M$, i.e., $\bm{R}_{\infty}=\bm{I}_M$. Therefore, every limit point of $\bm{R}_{\bm{X}}^{\star}$ is $\bm{I}_M$, and hence $\bm{R}_{\bm{X}}^{\star}\to\bm{I}_M$.

\textit{2) Sensing Mutual Information and Logarithmic Loss:} For a transmitted signal $\bm{X}$ with $\bm{R}_{\bm{X}}=\bm{R}\succ\bm{0}$, the matrix $\bm{X}\bm{X}^{H}=T\bm{R}$ is invertible, and the least-squares estimate
\begin{align}
  \widetilde{\rv{Y}}_{\mathrm{s}} := \sqrt{\frac{M}{\kappa\rho}}\,\rv{Y}_{\mathrm{s}}\bm{X}^{H}(\bm{X}\bm{X}^{H})^{-1} = \rv{H}_{\mathrm{s}}+\widetilde{\rv{Z}}_{\mathrm{s}}
  \label{eq:equiv_model}
\end{align}
is a sufficient statistic for $\rv{H}_{\mathrm{s}}$: when the observation $\rv{Y}_{\mathrm{s}}$ is orthogonally projected onto the row space of $\bm{X}$ and onto its orthogonal complement, the former component can be reconstructed from $\sqrt{\kappa\rho/M}\,\widetilde{\rv{Y}}_{\mathrm{s}}\bm{X}$, whereas the latter is pure Gaussian noise that does not contain $\rv{H}_{\mathrm{s}}$ and is independent of $(\rv{H}_{\mathrm{s}},\widetilde{\rv{Y}}_{\mathrm{s}})$. Here, $\widetilde{\rv{Z}}_{\mathrm{s}}$ is independent of $\rv{H}_{\mathrm{s}}$, and its rows, converted into column vectors by the ordinary transpose, are i.i.d. $\mathcal{CN}\bigl(\bm{0},\frac{M}{\kappa\rho T}\bm{R}^{-T}\bigr)$. Therefore,
\begin{align}
  -\Phi_{\mathrm{MI}}(\bm{R})
  &= \frac{1}{MN_{\mathrm{s}}}\Bigl[h\bigl(\rv{H}_{\mathrm{s}}+\widetilde{\rv{Z}}_{\mathrm{s}}\bigr)-h\bigl(\widetilde{\rv{Z}}_{\mathrm{s}}\bigr)\Bigr] \notag\\
  &= \frac{1}{MN_{\mathrm{s}}}h\bigl(\rv{H}_{\mathrm{s}}+\widetilde{\rv{Z}}_{\mathrm{s}}\bigr)-\frac{1}{M}\log\det\Bigl(\frac{\pi eM}{\kappa\rho T}\bm{R}^{-1}\Bigr) \notag\\
  &= \log\frac{\kappa\rho T}{\pi eM}+\frac{1}{M}\log\det\bm{R}+\frac{1}{MN_{\mathrm{s}}}h\bigl(\rv{H}_{\mathrm{s}}+\widetilde{\rv{Z}}_{\mathrm{s}}\bigr).
  \label{eq:mi_expansion}
\end{align}
We next show that $h(\rv{H}_{\mathrm{s}})$ is finite and that the differential-entropy remainder in~\eqref{eq:mi_expansion} is $O(\rho^{-1})$ uniformly in $\bm{R}$. Let $\rv{u}\in\mathbb{R}^{2MN_{\mathrm{s}}}$ be the real vector obtained by stacking the real and imaginary parts of $\operatorname{vec}(\rv{H}_{\mathrm{s}})$, and let $p_{\rv{u}}$ denote its probability density. By the finite second moment $\mathbb{E}[\|\rv{u}\|_2^2]=\mathbb{E}[\|\rv{H}_{\mathrm{s}}\|_F^2]<\infty$ and the maximum-entropy property of the Gaussian distribution, $h(\rv{H}_{\mathrm{s}})=h(\rv{u})<\infty$. On the other hand, the relative Fisher information of the prior with respect to the standard real Gaussian distribution $\mathcal{N}(\bm{0},\bm{I}_{2MN_{\mathrm{s}}})$ satisfies $\mathbb{E}[\|\nabla\log p_{\rv{u}}(\rv{u})+\rv{u}\|_2^2]\leq 2\operatorname{tr}(\bm{J}_{\mathrm{P}})+2\mathbb{E}[\|\rv{u}\|_2^2]<\infty$; by the Gaussian logarithmic Sobolev inequality, the corresponding relative entropy $-h(\rv{u})+MN_{\mathrm{s}}\log(2\pi)+\frac{1}{2}\mathbb{E}[\|\rv{u}\|_2^2]$ does not exceed half the relative Fisher information, and hence $h(\rv{H}_{\mathrm{s}})>-\infty$.

Furthermore, let $\bm{C}_{\bm{R}}:=\frac{M}{2\kappa\rho T}\mathcal{L}(\bm{R})^{-1}$ denote the covariance matrix of the real-valued representation of $\widetilde{\rv{Z}}_{\mathrm{s}}$ in~\eqref{eq:equiv_model}. When $\lambda_{\min}(\bm{R})\geq c>0$, we have $\|\bm{C}_{\bm{R}}\|_2=\frac{M}{2\kappa\rho T\lambda_{\min}(\bm{R})}\leq\frac{M}{2\kappa cT\rho}$. Let $\rv{z}\sim\mathcal{N}(\bm{0},\bm{I}_{2MN_{\mathrm{s}}})$ be independent of $\rv{u}$. By the integral form of the multivariate de Bruijn identity~\cite{Guo2005TIT,Palomar2006TIT},
\begin{align}
  0
  &\leq h\bigl(\rv{H}_{\mathrm{s}}+\widetilde{\rv{Z}}_{\mathrm{s}}\bigr)-h(\rv{H}_{\mathrm{s}})
  = h\bigl(\rv{u}+\bm{C}_{\bm{R}}^{1/2}\rv{z}\bigr)-h(\rv{u}) \notag\\
  &= \frac{1}{2}\int_0^1 \operatorname{tr}(\bm{C}_{\bm{R}}\bm{J}_t)\,\mathrm{d}t
  \leq \frac{M\operatorname{tr}(\bm{J}_{\mathrm{P}})}{4\kappa cT\rho},
  \label{eq:debruijn_uniform}
\end{align}
where $\bm{J}_t$ is the Fisher information matrix of $\rv{u}+\sqrt{t}\,\bm{C}_{\bm{R}}^{1/2}\rv{z}$, and the last step uses $\bm{J}_t\preceq\bm{J}_{\mathrm{P}}$, which follows from the conditional-expectation identity for the score function of a convolution and Jensen's inequality, together with $\|\bm{C}_{\bm{R}}\|_2\leq\frac{M}{2\kappa cT\rho}$. Consequently, for any fixed $c>0$, $h(\rv{H}_{\mathrm{s}}+\widetilde{\rv{Z}}_{\mathrm{s}})=h(\rv{H}_{\mathrm{s}})+O(\rho^{-1})$ uniformly over $\{\bm{R}\mid\lambda_{\min}(\bm{R})\geq c\}$. Hence,
\begin{align}
  -\Phi_{\mathrm{MI}}(\bm{R}) = \log\rho+\frac{1}{M}\log\det\bm{R}+c_0+O(\rho^{-1}),
  \label{eq:mi_asymptotic}
\end{align}
where $c_0:=h(\rv{H}_{\mathrm{s}})/(MN_{\mathrm{s}})+\log\bigl(\kappa T/(\pi eM)\bigr)$ depends on neither $\bm{R}$ nor $\rho$.

We first show that $\bm{R}_{\bm{X}}^{\star}$ is uniformly positive definite. Since $\operatorname{Cov}(\operatorname{vec}(\rv{H}_{\mathrm{s}}))\preceq\mathbb{E}[\|\rv{H}_{\mathrm{s}}\|_F^2]\,\bm{I}_{MN_{\mathrm{s}}}$, applying the maximum-entropy property of the complex Gaussian distribution~\cite{Neeser1993TIT} to the original observation $\operatorname{vec}(\rv{Y}_{\mathrm{s}})$ gives, for any $\bm{R}\in\mathcal{R}$,
\begin{align}
  -\Phi_{\mathrm{MI}}(\bm{R})
  &\leq \frac{1}{MN_{\mathrm{s}}}\log\det\!\Bigl(\bm{I}_{N_{\mathrm{s}}T}+\frac{\kappa\rho\,\mathbb{E}[\|\rv{H}_{\mathrm{s}}\|_F^2]}{M}(\bm{X}^{T}\bm{X}^{*})\otimes\bm{I}_{N_{\mathrm{s}}}\Bigr) \notag\\
  &= \frac{1}{M}\log\det\bigl(\bm{I}_M+C_1\rho\bm{R}\bigr),
  \label{eq:mi_upper_singular}
\end{align}
where $C_1:=\kappa T\,\mathbb{E}[\|\rv{H}_{\mathrm{s}}\|_F^2]/M>0$ does not depend on $\rho$, and the equality follows from the determinant property of the Kronecker product, Sylvester's determinant identity, and $\det(\bm{I}_M+C_1\rho\bm{R}^T)=\det(\bm{I}_M+C_1\rho\bm{R})$. Using the optimality of $\bm{R}_{\bm{X}}^{\star}$, the value of~\eqref{eq:mi_asymptotic} at $\bm{I}_M$, and $\lambda_i(\bm{R}_{\bm{X}}^{\star})\leq M$, we have
\begin{align}
  \log\rho+O(1)
  &= -\Phi_{\mathrm{MI}}(\bm{I}_M) \notag\\
  &\leq -\Phi_{\mathrm{MI}}(\bm{R}_{\bm{X}}^{\star}) \notag\\
  &\leq \frac{1}{M}\log\det\bigl(\bm{I}_M+C_1\rho\bm{R}_{\bm{X}}^{\star}\bigr) \notag\\
  &\leq \frac{M-1}{M}\log\bigl(1+C_1M\rho\bigr)+\frac{1}{M}\log\bigl(1+C_1\rho\lambda_{\min}(\bm{R}_{\bm{X}}^{\star})\bigr).
  \label{eq:mi_chain}
\end{align}
Multiplying both sides by $M$ and using $\log(1+C_1M\rho)=\log\rho+O(1)$, we obtain
\begin{align}
  \log\bigl(1+C_1\rho\lambda_{\min}(\bm{R}_{\bm{X}}^{\star})\bigr) \geq \log\rho+O(1),
  \label{eq:mi_min_eigenvalue}
\end{align}
and thus $\liminf_{\rho\to\infty}\lambda_{\min}(\bm{R}_{\bm{X}}^{\star})>0$. Consequently,~\eqref{eq:mi_asymptotic} holds for both $\bm{R}_{\bm{X}}^{\star}$ and $\bm{I}_M$. Combining this with $\Phi_{\mathrm{MI}}(\bm{R}_{\bm{X}}^{\star})\leq\Phi_{\mathrm{MI}}(\bm{I}_M)$ and the arithmetic--geometric mean inequality yields
\begin{align}
  -O(\rho^{-1}) \leq \frac{1}{M}\log\det\bm{R}_{\bm{X}}^{\star} \leq \log\frac{\operatorname{tr}(\bm{R}_{\bm{X}}^{\star})}{M} \leq 0.
  \label{eq:mi_amgm}
\end{align}
Let $\bm{R}_{\infty}$ be any limit point of $\bm{R}_{\bm{X}}^{\star}$. Then $\bm{R}_{\infty}\succ\bm{0}$ and $\frac{1}{M}\log\det\bm{R}_{\infty}=\log\bigl(\operatorname{tr}(\bm{R}_{\infty})/M\bigr)=0$. By the equality condition of the arithmetic--geometric mean inequality, all eigenvalues of $\bm{R}_{\infty}$ equal $1$, i.e., $\bm{R}_{\infty}=\bm{I}_M$. Therefore, $\bm{R}_{\bm{X}}^{\star}\to\bm{I}_M$.

Finally, since $h(\rv{H}_{\mathrm{s}})$ in~\eqref{eq:log_loss} does not depend on $\bm{R}$, minimizing the logarithmic loss is equivalent to minimizing $\Phi_{\mathrm{MI}}(\bm{R})$, and the two metrics have the same sensing-optimal covariance matrix.
\end{IEEEproof}

\section{Proof of Proposition~\ref{prop:covariance_concentration}}
\label{app:covariance_concentration}
\begin{IEEEproof}
\textit{1) Globally convex distortion function $\Phi$:} Let $\mu\geq 0$ be the optimal Lagrange multiplier associated with the constraint $\operatorname{tr}(\bm{R})\leq M$ in the minimization problem in~\eqref{eq:distortion_bound} when the objective is normalized to $\Phi(\bm{R})/a$, and define
\begin{align}
  g(\bm{R}) := \frac{\Phi(\bm{R})-\Phi(\bm{R}_{\bm{X}}^{\star})}{a}+\mu\bigl(\operatorname{tr}(\bm{R})-M\bigr).
  \label{eq:lagrangian_gap}
\end{align}
Since $\Phi$ is convex, $g$ is convex; by the KKT conditions~\cite{Boyd2004} and $\mu\bigl(\operatorname{tr}(\bm{R}_{\bm{X}}^{\star})-M\bigr)=0$, for any $\bm{R}\succeq\bm{0}$,
\begin{align}
  g(\bm{R})\geq g(\bm{R}_{\bm{X}}^{\star})=0.
  \label{eq:lagrangian_nonneg}
\end{align}

First, we show that there exist $t_0>0$ and $\ell,L=\rho^{o(1)}$ such that, for sufficiently large $\rho$,
\begin{align}
  \ell\|\bm{R}-\bm{R}_{\bm{X}}^{\star}\|_F^2-O(\rho^{-1})\leq g(\bm{R})\leq L\|\bm{R}-\bm{R}_{\bm{X}}^{\star}\|_F^2+O(\rho^{-1})
  \label{eq:local_quadratic_growth}
\end{align}
for every Hermitian matrix $\bm{R}$ with $\|\bm{R}-\bm{R}_{\bm{X}}^{\star}\|_F\leq t_0$, where the $O(\rho^{-1})$ terms are uniform in $\bm{R}$. Take $t_0=\frac{1}{4}$. By Proposition~\ref{prop:optimal_covariance}, for sufficiently large $\rho$, every such $\bm{R}$ satisfies $\frac{1}{4}\bm{I}_M\preceq\bm{R}\preceq\frac{9}{4}\bm{I}_M$, and, uniformly over these $\bm{R}$,
\begin{align}
  \frac{\Phi(\bm{R})-\Phi(\bm{R}_{\bm{X}}^{\star})}{b_{\rho}}=f(\bm{R})-f(\bm{R}_{\bm{X}}^{\star})+O(\rho^{-1}),
  \label{eq:phi_expansion}
\end{align}
where, for the MMSE and the BCRB, $b_{\rho}=\frac{1}{\kappa\rho T}$ and $f(\bm{R})=\operatorname{tr}(\bm{R}^{-1})$, because~\eqref{eq:mse_sandwich},~\eqref{eq:bcrb_lower_bound}, and~\eqref{eq:ls_bound} give $\sum_{i}\frac{1}{\lambda_i(\bm{R})+\epsilon_{\rho}}\leq\kappa\rho T\Phi(\bm{R})\leq\operatorname{tr}(\bm{R}^{-1})$, and the difference between the two ends does not exceed $\epsilon_{\rho}\operatorname{tr}(\bm{R}^{-2})=O(\rho^{-1})$; for the sensing mutual information and the logarithmic loss, $b_{\rho}=1$ and $f(\bm{R})=-\frac{1}{M}\log\det\bm{R}$, and~\eqref{eq:phi_expansion} follows from~\eqref{eq:mi_asymptotic}. In the former case, $a/b_{\rho}\to M$, and in the latter case, $a\asymp\log\rho$; hence, $b_{\rho}/a$ is bounded and $b_{\rho}/a=\rho^{o(1)}$. Moreover, since $\frac{1}{4}\bm{I}_M\preceq\bm{R}\preceq\frac{9}{4}\bm{I}_M$, $f$ is $m$-strongly convex with an $m'$-Lipschitz gradient in this neighborhood, where $0<m\leq m'$ are independent of $\rho$. Let $\bm{\Gamma}:=\nabla f(\bm{R}_{\bm{X}}^{\star})+\frac{a\mu}{b_{\rho}}\bm{I}_M$. Then, by~\eqref{eq:lagrangian_gap}, \eqref{eq:phi_expansion}, $\mu\bigl(\operatorname{tr}(\bm{R}_{\bm{X}}^{\star})-M\bigr)=0$, and a Taylor expansion,
\begin{align}
  &\operatorname{tr}\bigl(\bm{\Gamma}(\bm{R}-\bm{R}_{\bm{X}}^{\star})\bigr)+\frac{m}{2}\|\bm{R}-\bm{R}_{\bm{X}}^{\star}\|_F^2-O(\rho^{-1})\notag\\
  &\leq\frac{a}{b_{\rho}}g(\bm{R})\notag\\
  &\leq\operatorname{tr}\bigl(\bm{\Gamma}(\bm{R}-\bm{R}_{\bm{X}}^{\star})\bigr)+\frac{m'}{2}\|\bm{R}-\bm{R}_{\bm{X}}^{\star}\|_F^2+O(\rho^{-1}).
  \label{eq:g_taylor}
\end{align}
If $\bm{\Gamma}\neq\bm{0}$, setting $\bm{R}=\bm{R}_{\bm{X}}^{\star}-\rho^{-1/2}\bm{\Gamma}/\|\bm{\Gamma}\|_F$ on the right-hand side and using~\eqref{eq:lagrangian_nonneg} gives $0\leq-\rho^{-1/2}\|\bm{\Gamma}\|_F+O(\rho^{-1})$, i.e., $\|\bm{\Gamma}\|_F=O(\rho^{-1/2})$, which holds trivially if $\bm{\Gamma}=\bm{0}$. Then, by Young's inequality, $|\operatorname{tr}(\bm{\Gamma}(\bm{R}-\bm{R}_{\bm{X}}^{\star}))|\leq\frac{m}{4}\|\bm{R}-\bm{R}_{\bm{X}}^{\star}\|_F^2+O(\rho^{-1})$. Substituting this bound into~\eqref{eq:g_taylor} and multiplying by $b_{\rho}/a$ yields~\eqref{eq:local_quadratic_growth} with $\ell=\frac{mb_{\rho}}{4a}$ and $L=\frac{m'b_{\rho}}{a}$.

Second, since $D^\star=\Phi(\bm{R}_{\bm{X}}^{\star})$, $\mu\geq 0$, and $\mathbb{E}_{\rv{X}}[\operatorname{tr}(\rv{R}_{\rv{X}})]\leq M$, we have
\begin{align}
  \frac{D-D^\star}{a}
  &= \mathbb{E}_{\rv{X}}\Bigl[\frac{\Phi(\rv{R}_{\rv{X}})-\Phi(\bm{R}_{\bm{X}}^{\star})}{a}\Bigr] \notag\\
  &\geq \mathbb{E}_{\rv{X}}\Bigl[\frac{\Phi(\rv{R}_{\rv{X}})-\Phi(\bm{R}_{\bm{X}}^{\star})}{a}\Bigr]+\mu\bigl(\mathbb{E}_{\rv{X}}[\operatorname{tr}(\rv{R}_{\rv{X}})]-M\bigr) \notag\\
  &= \mathbb{E}_{\rv{X}}\bigl[g(\rv{R}_{\rv{X}})\bigr].
  \label{eq:gap_controls_g}
\end{align}

Third, for $t\in(0,t_0]$ and $\|\bm{R}-\bm{R}_{\bm{X}}^{\star}\|_F>t$, let $\theta:=t/\|\bm{R}-\bm{R}_{\bm{X}}^{\star}\|_F\in(0,1)$, so that $(1-\theta)\bm{R}_{\bm{X}}^{\star}+\theta\bm{R}$ is at distance $t$ from $\bm{R}_{\bm{X}}^{\star}$. By~\eqref{eq:local_quadratic_growth}, the convexity of $g$, and~\eqref{eq:lagrangian_nonneg}, we have
\begin{align}
  \ell t^2-O(\rho^{-1}) \leq g\bigl((1-\theta)\bm{R}_{\bm{X}}^{\star}+\theta\bm{R}\bigr) \leq (1-\theta)g(\bm{R}_{\bm{X}}^{\star})+\theta g(\bm{R}) = \theta g(\bm{R}) \leq g(\bm{R}),
  \label{eq:convexity_chain}
\end{align}
that is,
\begin{align}
  \|\bm{R}-\bm{R}_{\bm{X}}^{\star}\|_F>t \;\Longrightarrow\; g(\bm{R})\geq\ell t^2-O(\rho^{-1}).
  \label{eq:global_growth}
\end{align}

Finally, let $s\in(0,1]$ and take $t=\rho^{-s/2+\epsilon}$. Since $\epsilon<s/2$, we have $t\leq t_0$ for sufficiently large $\rho$; moreover, since $-s+2\epsilon>-1$ and $\ell=\rho^{o(1)}$, the $O(\rho^{-1})$ term in~\eqref{eq:global_growth} does not exceed $\frac{1}{2}\ell t^2$ for sufficiently large $\rho$. Hence,
\begin{align}
  \Pr\bigl(\|\rv{R}_{\rv{X}}-\bm{R}_{\bm{X}}^{\star}\|_F>\rho^{-s/2+\epsilon}\bigr)
  &\overset{(a)}{\leq} \Pr\Bigl(g(\rv{R}_{\rv{X}})\geq\frac{1}{2}\ell\rho^{-s+2\epsilon}\Bigr) \notag\\
  &\overset{(b)}{\leq} \frac{2\,\mathbb{E}_{\rv{X}}[g(\rv{R}_{\rv{X}})]}{\ell\rho^{-s+2\epsilon}} \notag\\
  &\overset{(c)}{\leq} \frac{2(D-D^\star)/a}{\ell\rho^{-s+2\epsilon}} \notag\\
  &\overset{(d)}{\leq} \frac{\rho^{-s+o(1)}}{\rho^{o(1)}\rho^{-s+2\epsilon}} \notag\\
  &= \rho^{-2\epsilon+o(1)},
  \label{eq:markov_chain}
\end{align}
where (a) follows from~\eqref{eq:global_growth}, (b) follows from Markov's inequality and~\eqref{eq:lagrangian_nonneg}, (c) follows from~\eqref{eq:gap_controls_g}, and (d) follows from the definition of the sensing gain and $\ell=\rho^{o(1)}$.

\textit{2) Nonconvex MMSE:} When $\Phi=\Phi_{\mathrm{MMSE}}$ is not necessarily convex, we reuse the notation $\epsilon_{\rho}=CM/(\kappa\rho T)=O(\rho^{-1})$ of~\eqref{eq:bcrb_lower_bound} in Appendix~\ref{app:optimal_covariance} and define, on $\{\bm{R}\succeq\bm{0}\}$, the convex function $\Phi_0(\bm{R}):=\frac{1}{\kappa\rho T}\operatorname{tr}\bigl((\bm{R}+\epsilon_{\rho}\bm{I}_M)^{-1}\bigr)$ and
\begin{align}
  g_0(\bm{R})
  &:=\frac{1}{M}\Bigl[\operatorname{tr}\bigl((\bm{R}+\epsilon_{\rho}\bm{I}_M)^{-1}\bigr)-\frac{M}{1+\epsilon_{\rho}}+\frac{1}{(1+\epsilon_{\rho})^2}\bigl(\operatorname{tr}(\bm{R})-M\bigr)\Bigr] \notag\\
  &=\frac{1}{M(1+\epsilon_{\rho})^2}\sum_{i=1}^{M}\frac{(\lambda_i(\bm{R})-1)^2}{\lambda_i(\bm{R})+\epsilon_{\rho}}\geq 0,
  \label{eq:nonconvex_mmse_g0}
\end{align}
where the second equality follows by combining the terms associated with each eigenvalue over a common denominator. Clearly, $g_0$ is convex on $\{\bm{R}\succeq\bm{0}\}$ and $g_0(\bm{I}_M)=0$. By~\eqref{eq:mse_sandwich} and~\eqref{eq:bcrb_lower_bound}, $\Phi_0(\bm{R})\leq\Phi_{\mathrm{BCRB}}(\bm{R})\leq\Phi_{\mathrm{MMSE}}(\bm{R})\leq\Phi_{\mathrm{LMMSE}}(\bm{R})$ for any $\bm{R}\succeq\bm{0}$. For any distribution satisfying $\mathbb{E}[\operatorname{tr}(\rv{R}_{\rv{X}})]\leq M$, $g_0\geq 0$ gives $\mathbb{E}[\Phi_{\mathrm{MMSE}}(\rv{R}_{\rv{X}})]\geq\mathbb{E}[\Phi_0(\rv{R}_{\rv{X}})]\geq\Phi_0(\bm{I}_M)=\frac{M}{\kappa\rho T(1+\epsilon_{\rho})}$. Combining this with $\Phi_{\mathrm{MMSE}}(\bm{R}_{\bm{X}}^{\star})\leq\Phi_{\mathrm{LMMSE}}(\bm{I}_M)\leq\frac{M}{\kappa\rho T}$, which follows from~\eqref{eq:ls_bound} with $\bm{R}=\bm{I}_M$, yields
\begin{align}
  \frac{M}{\kappa\rho T(1+\epsilon_{\rho})}\leq D_{\mathrm{MMSE}}^\star\leq\Phi_{\mathrm{MMSE}}(\bm{R}_{\bm{X}}^{\star})\leq\frac{M}{\kappa\rho T},
  \label{eq:nonconvex_mmse_dstar}
\end{align}
and hence $0\leq\bigl(\Phi_{\mathrm{MMSE}}(\bm{R}_{\bm{X}}^{\star})-D_{\mathrm{MMSE}}^\star\bigr)/D_{\mathrm{MMSE}}^\star\leq\epsilon_{\rho}=O(\rho^{-1})$. Furthermore, by~\eqref{eq:nonconvex_mmse_g0}, \eqref{eq:nonconvex_mmse_dstar}, and $\mathbb{E}[\operatorname{tr}(\rv{R}_{\rv{X}})]\leq M$, we have
\begin{align}
  \mathbb{E}\bigl[g_0(\rv{R}_{\rv{X}})\bigr]
  &\leq\frac{\kappa\rho T}{M}D_{\mathrm{MMSE}}-\frac{1}{1+\epsilon_{\rho}} \notag\\
  &=\frac{\kappa\rho T}{M}\bigl(D_{\mathrm{MMSE}}-D_{\mathrm{MMSE}}^\star\bigr)+\frac{\kappa\rho T}{M}D_{\mathrm{MMSE}}^\star-\frac{1}{1+\epsilon_{\rho}} \notag\\
  &\leq\frac{D_{\mathrm{MMSE}}-D_{\mathrm{MMSE}}^\star}{D_{\mathrm{MMSE}}^\star}+\epsilon_{\rho}.
  \label{eq:nonconvex_mmse_g0_bound}
\end{align}
Taking the deterministic choice $\rv{R}_{\rv{X}}=\bm{R}_{\bm{X}}^{\star}$ in the first line of~\eqref{eq:nonconvex_mmse_g0_bound} and using~\eqref{eq:nonconvex_mmse_dstar}, we obtain $g_0(\bm{R}_{\bm{X}}^{\star})\leq\epsilon_{\rho}$, which, together with $\lambda_i(\bm{R}_{\bm{X}}^{\star})\leq M$, gives $\|\bm{R}_{\bm{X}}^{\star}-\bm{I}_M\|_F=O(\rho^{-1/2})$. Moreover, by~\eqref{eq:mse_eigenvalue_bound} and the arithmetic--harmonic mean inequality, $M^2/(\operatorname{tr}(\bm{R}_{\bm{X}}^{\star})+M\epsilon_{\rho})\leq M$, and thus $0\leq M-\operatorname{tr}(\bm{R}_{\bm{X}}^{\star})\leq M\epsilon_{\rho}=O(\rho^{-1})$.

When $\rho$ is large enough that $\epsilon_{\rho}\leq\frac{1}{4}$, every $\bm{R}\succeq\bm{0}$ with $\|\bm{R}-\bm{I}_M\|_F=t\leq\frac{1}{4}$ satisfies $\lambda_i(\bm{R})\leq\frac{5}{4}$ and hence $(1+\epsilon_{\rho})^2(\lambda_i(\bm{R})+\epsilon_{\rho})\leq 4$, so that~\eqref{eq:nonconvex_mmse_g0} gives $g_0(\bm{R})\geq t^2/(4M)$. By the convexity of $g_0$ and $g_0(\bm{I}_M)=0$, the same argument as in~\eqref{eq:convexity_chain} yields $\|\bm{R}-\bm{I}_M\|_F>t\Rightarrow g_0(\bm{R})\geq t^2/(4M)$. For any $s\in(0,1]$ and $\epsilon\in(0,s/2)$, take $t:=\frac{1}{2}\rho^{-s/2+\epsilon}$. Since $-\frac{1}{2}<-s/2+\epsilon<0$, we have $t\to 0$; moreover, the bound $\|\bm{R}_{\bm{X}}^{\star}-\bm{I}_M\|_F=O(\rho^{-1/2})$ obtained above implies $\|\bm{R}_{\bm{X}}^{\star}-\bm{I}_M\|_F=o(t)$. Thus, $t\leq\frac{1}{4}$ and $\|\bm{R}_{\bm{X}}^{\star}-\bm{I}_M\|_F\leq t$ for sufficiently large $\rho$. It then follows from the triangle inequality, Markov's inequality, and~\eqref{eq:nonconvex_mmse_g0_bound} that
\begin{align}
  \Pr\bigl(\|\rv{R}_{\rv{X}}-\bm{R}_{\bm{X}}^{\star}\|_F>\rho^{-s/2+\epsilon}\bigr)
  &\leq\Pr\bigl(\|\rv{R}_{\rv{X}}-\bm{I}_M\|_F>t\bigr)
  \leq\frac{4M\,\mathbb{E}[g_0(\rv{R}_{\rv{X}})]}{t^2} \notag\\
  &\leq 16M\,\frac{\rho^{-s+o(1)}+\epsilon_{\rho}}{\rho^{-s+2\epsilon}}
  =\rho^{-2\epsilon+o(1)},
  \label{eq:nonconvex_mmse_markov}
\end{align}
i.e., Proposition~\ref{prop:covariance_concentration} still holds. Finally, for use in the achievability analysis of Section~\ref{subsec:achievability}, define $\widetilde{g}(\bm{R}):=\bigl(\Phi_{\mathrm{MMSE}}(\bm{R})-D_{\mathrm{MMSE}}^\star\bigr)/D_{\mathrm{MMSE}}^\star+\frac{1}{M}\bigl(\operatorname{tr}(\bm{R})-M\bigr)$. On $\|\bm{R}-\bm{R}_{\bm{X}}^{\star}\|_F\leq t_0=\frac{1}{4}$ (where $\frac{1}{4}\bm{I}_M\preceq\bm{R}\preceq\frac{9}{4}\bm{I}_M$ for sufficiently large $\rho$), we have $\kappa\rho T\Phi_{\mathrm{MMSE}}(\bm{R})=\operatorname{tr}(\bm{R}^{-1})+O(\rho^{-1})$ and $\kappa\rho T D_{\mathrm{MMSE}}^\star=M+O(\rho^{-1})$ without requiring the convexity of $\Phi_{\mathrm{MMSE}}$, and hence, uniformly, $\widetilde{g}(\bm{R})=\frac{1}{M}\sum_{i=1}^{M}\frac{(\lambda_i(\bm{R})-1)^2}{\lambda_i(\bm{R})}+O(\rho^{-1})$. Combining this with $\frac{1}{4}\leq\lambda_i(\bm{R})\leq\frac{9}{4}$ and $\|\bm{R}_{\bm{X}}^{\star}-\bm{I}_M\|_F=O(\rho^{-1/2})$ gives
\begin{align}
  \frac{2}{9M}\|\bm{R}-\bm{R}_{\bm{X}}^{\star}\|_F^2-O(\rho^{-1})\leq\widetilde{g}(\bm{R})\leq\frac{8}{M}\|\bm{R}-\bm{R}_{\bm{X}}^{\star}\|_F^2+O(\rho^{-1}),
  \label{eq:nonconvex_mmse_local}
\end{align}
where the $O(\rho^{-1})$ terms are uniform in $\bm{R}$.

Moreover, if, for all sufficiently large $\rho$, $\Phi_{\mathrm{MMSE}}$ is convex in the fixed neighborhood $\mathcal{B}_{\delta_0}:=\{\bm{R}\succeq\bm{0}\mid\|\bm{R}-\bm{I}_M\|_F\leq\delta_0\}$ with $\delta_0\in(0,\frac{1}{4}]$, then $D_{\mathrm{MMSE}}^\star=\Phi_{\mathrm{MMSE}}(\bm{R}_{\bm{X}}^{\star})$ still holds for sufficiently large $\rho$. Indeed, for sufficiently large $\rho$, we have $\bm{R}_{\bm{X}}^{\star}\in\mathcal{B}_{\delta_0}$, and this neighborhood contains positive definite matrices that strictly satisfy the trace constraint. By strong duality for convex optimization, there exists $\mu_\rho\geq 0$ with $\mu_\rho\bigl(\operatorname{tr}(\bm{R}_{\bm{X}}^{\star})-M\bigr)=0$ such that $\Phi_{\mathrm{MMSE}}(\bm{R})+\mu_\rho\bigl(\operatorname{tr}(\bm{R})-M\bigr)\geq\Phi_{\mathrm{MMSE}}(\bm{R}_{\bm{X}}^{\star})$ for all $\bm{R}\in\mathcal{B}_{\delta_0}$. Taking $\bm{R}=(1\pm t)\bm{R}_{\bm{X}}^{\star}\in\mathcal{B}_{\delta_0}$, using $\kappa\rho T\Phi_{\mathrm{MMSE}}(\bm{R})=\operatorname{tr}(\bm{R}^{-1})+O(\rho^{-1})$, which holds uniformly on $\mathcal{B}_{\delta_0}$, and letting first $\rho\to\infty$ and then $t\downarrow 0$, we obtain $\alpha_\rho:=\kappa\rho T\mu_\rho\to 1$. For any $\bm{R}\succeq\bm{0}$ with $\|\bm{R}-\bm{I}_M\|_F>\delta_0$, $\kappa\rho T\Phi_{\mathrm{MMSE}}(\bm{R})\geq\operatorname{tr}\bigl((\bm{R}+\epsilon_\rho\bm{I}_M)^{-1}\bigr)$ and~\eqref{eq:nonconvex_mmse_dstar} give
\begin{align}
  \kappa\rho T\bigl[\Phi_{\mathrm{MMSE}}(\bm{R})-\Phi_{\mathrm{MMSE}}(\bm{R}_{\bm{X}}^{\star})+\mu_\rho\bigl(\operatorname{tr}(\bm{R})-M\bigr)\bigr]\geq\sum_{i=1}^{M}h_\rho\bigl(\lambda_i(\bm{R})\bigr),
  \label{eq:local_convex_support}
\end{align}
where $h_\rho(\lambda):=(\lambda+\epsilon_\rho)^{-1}-1+\alpha_\rho(\lambda-1)$ is convex on $[0,\infty)$, and its minimum value satisfies $h_\rho(\alpha_\rho^{-1/2}-\epsilon_\rho)=-(1-\alpha_\rho^{1/2})^2-\alpha_\rho\epsilon_\rho\to 0$. Moreover, at least one eigenvalue satisfies $|\lambda_i(\bm{R})-1|>\delta_0/\sqrt{M}$, and, by convexity, the limit inferior of the corresponding term is at least $\frac{\delta_0^2/M}{1+\delta_0/\sqrt{M}}>0$. Hence, the right-hand side of~\eqref{eq:local_convex_support} is positive for sufficiently large $\rho$. The above supporting inequality therefore holds for all $\bm{R}\succeq\bm{0}$, and taking expectations over any feasible input distribution yields $D_{\mathrm{MMSE}}^\star=\Phi_{\mathrm{MMSE}}(\bm{R}_{\bm{X}}^{\star})$.
\end{IEEEproof}

\section{Proof of Corollary~\ref{cor:piecewise_linear_dmst}}
\label{app:piecewise_linear_dmst}
\begin{IEEEproof}
By the truncation argument in Section~\ref{sec:main}, we may assume $\alpha_i\in[0,1]$. Let $u_i:=1-\alpha_i$ and note that $\sum_{i=1}^{K}(M+N_{\mathrm{c}}+1-2i)=MN_{\mathrm{c}}$. Then the optimization problem in Theorem~\ref{thm:optimal_dmst} is equivalent to
\begin{subequations}\label{eq:dmst_equivalent_optimization}
\begin{align}
  d^\star(r,s)=MN_{\mathrm{c}}-\max_{\bm{u}}\ &\sum_{i=1}^{K}(M+N_{\mathrm{c}}+1-2i)\,u_i \\
  \mathrm{s.t.}\ &\sum_{i=1}^{K}\psi_i(u_i)\leq Tr, \\
  &1\geq u_1\geq\cdots\geq u_K\geq 0.
\end{align}
\end{subequations}
Introduce
\begin{subequations}\label{eq:z_def}
\begin{align}
  z_i^{(1)}&:=\frac{2T-2i+1}{2T}\min\{u_i,s\}\in\bigl[0,\Delta r_i^{(1)}\bigr], \\
  z_i^{(2)}&:=(u_i-s)^+\in\bigl[0,\Delta r_i^{(2)}\bigr].
\end{align}
\end{subequations}
Then, by~\eqref{eq:psi_piecewise}, \eqref{eq:stage1}, and~\eqref{eq:stage2},
\begin{subequations}\label{eq:z_identity}
\begin{align}
  \frac{\psi_i(u_i)}{T}&=z_i^{(1)}+z_i^{(2)}, \\
  (M+N_{\mathrm{c}}+1-2i)\,u_i&=\gamma_i^{(1)}z_i^{(1)}+\gamma_i^{(2)}z_i^{(2)}.
\end{align}
\end{subequations}
Dropping the ordering constraint $u_1\geq\cdots\geq u_K$ and the coupling condition $z_i^{(2)}>0\Rightarrow z_i^{(1)}=\Delta r_i^{(1)}$ relaxes the maximization in~\eqref{eq:dmst_equivalent_optimization} to the linear program
\begin{subequations}\label{eq:dmst_relaxed_lp}
\begin{align}
  \max_{\{z_i^{(1)},z_i^{(2)}\}}\ &\sum_{i=1}^{K}\Bigl(\gamma_i^{(1)}z_i^{(1)}+\gamma_i^{(2)}z_i^{(2)}\Bigr) \\
  \mathrm{s.t.}\ &\sum_{i=1}^{K}\bigl(z_i^{(1)}+z_i^{(2)}\bigr)\leq r, \\
  &0\leq z_i^{(m)}\leq\Delta r_i^{(m)},
\end{align}
\end{subequations}
where $m=1,2$. Since~\eqref{eq:dmst_relaxed_lp} has a single budget constraint, it is solved by the greedy algorithm that raises the variables to their upper bounds one at a time in decreasing order of $\gamma$ until the budget $r$ is exhausted or all segments are filled.

We now show that this relaxation is tight. By~\eqref{eq:stage1}, \eqref{eq:stage2}, and $T\geq M+N_{\mathrm{c}}$, we have
\begin{align}
  \gamma_i^{(1)}-\gamma_i^{(2)}&=\frac{(2i-1)(M+N_{\mathrm{c}}+1-2i)}{2T-2i+1}>0, \label{eq:gamma_order_1}\\
  \gamma_i^{(1)}-\gamma_{i+1}^{(1)}&=\frac{4T(2T-M-N_{\mathrm{c}})}{(2T-2i+1)(2T-2i-1)}>0, \label{eq:gamma_order_2}\\
  \gamma_i^{(2)}-\gamma_{i+1}^{(2)}&=2>0, \label{eq:gamma_order_3}
\end{align}
where~\eqref{eq:gamma_order_2}--\eqref{eq:gamma_order_3} hold for $i=1,\ldots,K-1$. Let $\{z_i^{(m)\star}\}$ be the greedy solution of~\eqref{eq:dmst_relaxed_lp}, and define $u_i^\star:=\frac{2T}{2T-2i+1}z_i^{(1)\star}+z_i^{(2)\star}$. By~\eqref{eq:gamma_order_1} and the greedy rule, $z_i^{(2)\star}>0$ necessarily implies $z_i^{(1)\star}=\Delta r_i^{(1)}$; hence, the variables recovered from $u_i^\star$ via~\eqref{eq:z_def} are exactly $z_i^{(m)\star}$. Furthermore, by the slope monotonicity in~\eqref{eq:gamma_order_1}--\eqref{eq:gamma_order_3}, for any $i<j$,
\begin{align}
  z_j^{(2)\star}>0&\;\Longrightarrow\;z_i^{(1)\star}=\Delta r_i^{(1)},\ z_i^{(2)\star}=\Delta r_i^{(2)}\;\Longrightarrow\;u_i^\star=1\geq u_j^\star, \label{eq:greedy_order_1}\\
  z_j^{(1)\star}>0,\ z_j^{(2)\star}=0&\;\Longrightarrow\;z_i^{(1)\star}=\Delta r_i^{(1)}\;\Longrightarrow\;u_i^\star\geq s\geq u_j^\star, \label{eq:greedy_order_2}\\
  z_j^{(1)\star}=z_j^{(2)\star}=0&\;\Longrightarrow\;u_i^\star\geq 0=u_j^\star. \label{eq:greedy_order_3}
\end{align}
Hence, $1\geq u_1^\star\geq\cdots\geq u_K^\star\geq 0$. Moreover, by~\eqref{eq:z_identity}, $\{u_i^\star\}$ satisfies the budget constraint, and its objective value equals the optimal value of the relaxed problem. Therefore, $\{u_i^\star\}$ is feasible and optimal for~\eqref{eq:dmst_equivalent_optimization}, and the relaxation is tight.

Consequently, as $r$ increases, each filled segment increases the multiplexing gain by $\Delta r_{(j)}$ and decreases the diversity gain by $\gamma_{(j)}\Delta r_{(j)}$, so that $d^\star(\cdot,s)$ successively connects the points in~\eqref{eq:general_corner_points}. When all segments are filled,
\begin{align}
  \sum_{j=1}^{2K}\Delta r_{(j)}&=\sum_{i=1}^{K}\bigl(\Delta r_i^{(1)}+\Delta r_i^{(2)}\bigr)\notag\\
  &=\sum_{i=1}^{K}\Bigl(1-\frac{s(2i-1)}{2T}\Bigr)\notag\\
  &=K-\frac{K^2}{2T}s=r^\star_{\max}(s),
  \label{eq:endpoint}
\end{align}
and the corresponding diversity gain is $MN_{\mathrm{c}}-\sum_{j=1}^{2K}\gamma_{(j)}\Delta r_{(j)}=MN_{\mathrm{c}}-\sum_{i=1}^{K}(M+N_{\mathrm{c}}+1-2i)=0$. Since $-\gamma_{(1)}\leq-\gamma_{(2)}\leq\cdots\leq-\gamma_{(2K)}<0$, $d^\star(\cdot,s)$ is a continuous, strictly decreasing, convex piecewise-linear function on $[0,r^\star_{\max}(s)]$; moreover, $d^\star(r,s)=0$ for $r>r^\star_{\max}(s)$. This completes the proof of Corollary~\ref{cor:piecewise_linear_dmst}.
\end{IEEEproof}

\section{Proof of Corollary~\ref{cor:closed_form_dmst}}
\label{app:closed_form_dmst}
\begin{IEEEproof}
By~\eqref{eq:gamma_order_1}, $\gamma_i^{(1)}>\gamma_i^{(2)}$ for $i=1,\ldots,K$. Under $T\geq M+N_{\mathrm{c}}$, the nonstrict slope ordering
\begin{align}
  \gamma_1^{(1)}>\gamma_1^{(2)}\geq\gamma_2^{(1)}>\gamma_2^{(2)}\geq\cdots\geq\gamma_K^{(1)}>\gamma_K^{(2)}
  \label{eq:ordered_slopes}
\end{align}
holds automatically for $K=1$; for $K\geq 2$, it holds if and only if $\gamma_k^{(2)}\geq\gamma_{k+1}^{(1)}$ for $k=1,\ldots,K-1$. By~\eqref{eq:stage1}, \eqref{eq:stage2}, and $2T-2k-1>0$, we have
\begin{align}
  \gamma_k^{(2)}\geq\gamma_{k+1}^{(1)}&\iff M+N_{\mathrm{c}}+1-2k\geq\frac{2T(M+N_{\mathrm{c}}-1-2k)}{2T-2k-1} \notag\\
  &\iff 4T\geq(2k+1)(M+N_{\mathrm{c}}+1-2k).
  \label{eq:slope_ordering_condition}
\end{align}
By the arithmetic--geometric mean inequality,
\begin{align}
  (2k+1)(M+N_{\mathrm{c}}+1-2k)&\leq\Bigl(\frac{(2k+1)+(M+N_{\mathrm{c}}+1-2k)}{2}\Bigr)^2 \notag\\
  &=\frac{(M+N_{\mathrm{c}}+2)^2}{4}.
  \label{eq:amgm_bound}
\end{align}
Therefore, under $T\geq M+N_{\mathrm{c}}$ and for $K\geq 2$,~\eqref{eq:ordered_slopes} holds if and only if $T\geq\max_{1\leq k<K}(2k+1)(M+N_{\mathrm{c}}+1-2k)/4$; in particular,~\eqref{eq:explicit_block_length} suffices to guarantee the ordering in~\eqref{eq:ordered_slopes}.

Under this ordering, for $k=0,1,\ldots,K$, when both segments of the first $k$ spatial modes are filled, the achieved multiplexing gain is
\begin{align}
  r_k(s)&=\sum_{i=1}^{k}\bigl(\Delta r_i^{(1)}+\Delta r_i^{(2)}\bigr)\notag\\
  &=\sum_{i=1}^{k}\Bigl(\frac{s(2T-2i+1)}{2T}+1-s\Bigr) \notag\\
  &=\sum_{i=1}^{k}\Bigl(1-\frac{s(2i-1)}{2T}\Bigr)=k-\frac{sk^2}{2T}.
  \label{eq:rk_value}
\end{align}
Since $\gamma_i^{(1)}\Delta r_i^{(1)}=s(M+N_{\mathrm{c}}+1-2i)$ and $\gamma_i^{(2)}\Delta r_i^{(2)}=(1-s)(M+N_{\mathrm{c}}+1-2i)$, the corresponding diversity gain is
\begin{align}
  d^\star\bigl(r_k(s),s\bigr)&=MN_{\mathrm{c}}-\sum_{i=1}^{k}\bigl(\gamma_i^{(1)}\Delta r_i^{(1)}+\gamma_i^{(2)}\Delta r_i^{(2)}\bigr) \notag\\
  &=MN_{\mathrm{c}}-\sum_{i=1}^{k}(M+N_{\mathrm{c}}+1-2i) \notag\\
  &=(M-k)(N_{\mathrm{c}}-k).
  \label{eq:dk_value}
\end{align}

Furthermore, for $k=0,1,\ldots,K-1$, when both segments of the first $k$ spatial modes and the first segment of the $(k+1)$th spatial mode are filled, the achieved multiplexing gain is
\begin{align}
  \widetilde{r}_k(s)&=r_k(s)+\Delta r_{k+1}^{(1)}\notag\\
  &=k-\frac{sk^2}{2T}+\frac{s(2T-2k-1)}{2T} \notag\\
  &=k+s-\frac{s(k+1)^2}{2T},
  \label{eq:rk_tilde_value}
\end{align}
and the corresponding diversity gain is
\begin{align}
  d^\star\bigl(\widetilde{r}_k(s),s\bigr)&=d^\star\bigl(r_k(s),s\bigr)-\gamma_{k+1}^{(1)}\Delta r_{k+1}^{(1)} \notag\\
  &=(M-k)(N_{\mathrm{c}}-k)-s(M+N_{\mathrm{c}}-1-2k).
  \label{eq:dk_tilde_value}
\end{align}

By Corollary~\ref{cor:piecewise_linear_dmst}, the optimal DMST curve is obtained by alternately connecting the above two groups of points with line segments. When $s=0$ or $s=1$, segments of zero width can simply be ignored, so that the above cross-mode slope-ordering condition is not needed; when adjacent segments have equal slopes, the corresponding corner points are collinear, and the corresponding line segments can be merged. This completes the proof of Corollary~\ref{cor:closed_form_dmst}.
\end{IEEEproof}

\section{Proof of Lemma~\ref{lem:mutual_information_upper_bound}}
\label{app:mutual_information_upper_bound}
\begin{IEEEproof}
Throughout this appendix, we fix $\rv{H}_{\mathrm{c}}=\bm{H}_{\mathrm{c}}$ and omit this conditioning from the notation. We use $C_1,C_2,\ldots$ to denote positive constants independent of $(\rho,\bm{H}_{\mathrm{c}})$, and let $\tau_i:=2T-2i+1$ and $\nu_i:=2i-1$, so that $\tau_i+\nu_i=2T$ and $\sum_{i=1}^{K}\nu_i=K^2$. By Proposition~\ref{prop:optimal_covariance}, $\frac{1}{2}\bm{I}_M\preceq\bm{R}_{\bm{X}}^{\star}\preceq 2\bm{I}_M$ for sufficiently large $\rho$.

\textit{Case $s=0$:} Let $\rv{x}_t$ and $\rv{y}_t$ denote the $t$th columns of $\rv{X}$ and $\rv{Y}_{\mathrm{c}}$, respectively, and let $\bm{K}_t:=\operatorname{Cov}(\rv{x}_t)$. Since $\frac{1}{T}\sum_{t=1}^{T}\bm{K}_t\preceq\mathbb{E}[\rv{R}_{\rv{X}}]\preceq M\bm{I}_M$, we have
\begin{align}
  I(\rv{X};\rv{Y}_{\mathrm{c}})
  &\overset{(a)}{\leq}\sum_{t=1}^{T}I(\rv{x}_t;\rv{y}_t) \notag\\
  &\overset{(b)}{\leq}\sum_{t=1}^{T}\log\det\Bigl(\bm{I}_{N_{\mathrm{c}}}+\frac{\rho}{M}\bm{H}_{\mathrm{c}}\bm{K}_t\bm{H}_{\mathrm{c}}^H\Bigr) \notag\\
  &\overset{(c)}{\leq}T\log\det\Bigl(\bm{I}_{N_{\mathrm{c}}}+\frac{\rho}{M}\bm{H}_{\mathrm{c}}\Bigl(\frac{1}{T}\sum_{t=1}^{T}\bm{K}_t\Bigr)\bm{H}_{\mathrm{c}}^H\Bigr) \notag\\
  &\leq T\log\det\bigl(\bm{I}_{N_{\mathrm{c}}}+\rho\bm{H}_{\mathrm{c}}\bm{H}_{\mathrm{c}}^H\bigr) \notag\\
  &\overset{(d)}{\leq}T\sum_{i=1}^{K}\log\bigl(1+2M\rho\lambda_i\bigr) \notag\\
  &\leq T\sum_{i=1}^{K}(1-\alpha_i)^+\log\rho+TK\log(1+2M) \notag\\
  &\overset{(e)}{=}\mathcal{I}_0(\bm{\alpha})\log\rho+O(1),
  \label{eq:app_mi_s0}
\end{align}
where (a) follows from the memorylessness of the channel, (b) from the maximum-entropy property of the Gaussian distribution~\cite{Neeser1993TIT}, (c) from the concavity of $\log\det(\cdot)$, (d) from~\eqref{eq:ostrowski}, and (e) from $\tau_i+\nu_i=2T$.

\textit{Step 1 (Equivalent channel):} Now suppose that $s\in(0,1]$, fix $\epsilon\in(0,s/2)$, and define the indicator $\mathsf{A}:=\mathbbm{1}\{\|\rv{R}_{\rv{X}}-\bm{R}_{\bm{X}}^{\star}\|_F\leq\rho^{-s/2+\epsilon}\}$. Since $\rv{X}$ is independent of $\rv{H}_{\mathrm{c}}$, Proposition~\ref{prop:covariance_concentration} gives $\Pr(\mathsf{A}=0)\leq\rho^{-2\epsilon+o(1)}$, and this bound does not depend on $\bm{H}_{\mathrm{c}}$; in particular, $\Pr(\mathsf{A}=1)>0$ for sufficiently large $\rho$, so that the mutual information conditioned on $\mathsf{A}=1$ is well defined (if $\Pr(\mathsf{A}=0)=0$, the terms weighted by $\Pr(\mathsf{A}=0)$ below are zero by convention). Hence,
\begin{align}
  I(\rv{X};\rv{Y}_{\mathrm{c}})
  &\overset{(a)}{=}I(\rv{X},\mathsf{A};\rv{Y}_{\mathrm{c}}) \notag\\
  &\overset{(b)}{=}I(\mathsf{A};\rv{Y}_{\mathrm{c}})+\Pr(\mathsf{A}=1)\,I(\rv{X};\rv{Y}_{\mathrm{c}}\mid\mathsf{A}=1)+\Pr(\mathsf{A}=0)\,I(\rv{X};\rv{Y}_{\mathrm{c}}\mid\mathsf{A}=0) \notag\\
  &\overset{(c)}{\leq}H(\mathsf{A})+I(\rv{X};\rv{Y}_{\mathrm{c}}\mid\mathsf{A}=1)+\Pr(\mathsf{A}=0)\,H(\rv{X}\mid\mathsf{A}=0) \notag\\
  &\overset{(d)}{\leq}\log 2+I(\rv{X};\rv{Y}_{\mathrm{c}}\mid\mathsf{A}=1)+\rho^{-2\epsilon+o(1)}\log|\mathcal{C}_{\rho}| \notag\\
  &\overset{(e)}{=}I(\rv{X};\rv{Y}_{\mathrm{c}}\mid\mathsf{A}=1)+O(1),
  \label{eq:app_mi_conditioning}
\end{align}
where (a) holds because $\mathsf{A}$ is a function of $\rv{X}$; (b) follows from the chain rule of mutual information; (c) uses $I(\mathsf{A};\rv{Y}_{\mathrm{c}})\leq H(\mathsf{A})$, $\Pr(\mathsf{A}=1)\leq 1$, and $I(\rv{X};\rv{Y}_{\mathrm{c}}\mid\mathsf{A}=0)\leq H(\rv{X}\mid\mathsf{A}=0)$; (d) uses $H(\mathsf{A})\leq\log 2$, $H(\rv{X}\mid\mathsf{A}=0)\leq\log|\mathcal{C}_{\rho}|$, and Proposition~\ref{prop:covariance_concentration}; and (e) uses $\log|\mathcal{C}_{\rho}|=O(\log\rho)$. In what follows, all mutual information and entropy terms are conditioned on $\mathsf{A}=1$, under which $\|\rv{R}_{\rv{X}}-\bm{R}_{\bm{X}}^{\star}\|_F\leq\rho^{-s/2+\epsilon}$.

Next, we reduce the channel to an equivalent diagonal channel. Consider the compact singular value decomposition
\begin{align}
  \frac{1}{\sqrt{M}}\bm{H}_{\mathrm{c}}(\bm{R}_{\bm{X}}^{\star})^{1/2}=\bm{V}\operatorname{diag}\bigl(\sqrt{\lambda_1},\ldots,\sqrt{\lambda_K}\bigr)\bm{U}^H,
  \label{eq:app_svd}
\end{align}
where $\bm{V}\in\mathbb{C}^{N_{\mathrm{c}}\times K}$ and $\bm{U}\in\mathbb{C}^{M\times K}$ satisfy $\bm{V}^H\bm{V}=\bm{U}^H\bm{U}=\bm{I}_K$. Let $\bm{\Sigma}:=\operatorname{diag}(\sigma_1,\ldots,\sigma_K)$ with $\sigma_i:=\sqrt{\rho T\lambda_i}=\sqrt{T}\rho^{\frac{1-\alpha_i}{2}}$, so that $\sigma_1\geq\cdots\geq\sigma_K$. Furthermore, let $\widetilde{\rv{X}}:=\frac{1}{\sqrt{T}}\bm{U}^H(\bm{R}_{\bm{X}}^{\star})^{-1/2}\rv{X}$, $\widetilde{\rv{Y}}:=\bm{V}^H\rv{Y}_{\mathrm{c}}$, and $\widetilde{\rv{Z}}:=\bm{V}^H\rv{Z}_{\mathrm{c}}$. Then the entries of $\widetilde{\rv{Z}}$ are i.i.d. $\mathcal{CN}(0,1)$, and
\begin{align}
  \widetilde{\rv{Y}}
  &=\bm{V}^H\Bigl(\sqrt{\frac{\rho}{M}}\bm{H}_{\mathrm{c}}\rv{X}+\rv{Z}_{\mathrm{c}}\Bigr) \notag\\
  &\overset{(a)}{=}\sqrt{\rho}\,\bm{V}^H\Bigl(\frac{1}{\sqrt{M}}\bm{H}_{\mathrm{c}}(\bm{R}_{\bm{X}}^{\star})^{1/2}\Bigr)(\bm{R}_{\bm{X}}^{\star})^{-1/2}\rv{X}+\widetilde{\rv{Z}} \notag\\
  &\overset{(b)}{=}\sqrt{\rho}\operatorname{diag}\bigl(\sqrt{\lambda_1},\ldots,\sqrt{\lambda_K}\bigr)\bm{U}^H(\bm{R}_{\bm{X}}^{\star})^{-1/2}\rv{X}+\widetilde{\rv{Z}} \notag\\
  &\overset{(c)}{=}\bm{\Sigma}\widetilde{\rv{X}}+\widetilde{\rv{Z}},
  \label{eq:app_diagonal_channel}
\end{align}
where (a) inserts $(\bm{R}_{\bm{X}}^{\star})^{1/2}(\bm{R}_{\bm{X}}^{\star})^{-1/2}=\bm{I}_M$, (b) follows from~\eqref{eq:app_svd} and $\bm{V}^H\bm{V}=\bm{I}_K$, and (c) moves the factor $\sqrt{T}$ into the diagonal matrix. Furthermore,
\begin{align}
  I(\rv{X};\rv{Y}_{\mathrm{c}})
  &\overset{(a)}{=}I\bigl(\rv{X};\widetilde{\rv{Y}},(\bm{I}-\bm{V}\bm{V}^H)\rv{Y}_{\mathrm{c}}\bigr) \notag\\
  &\overset{(b)}{=}I(\rv{X};\widetilde{\rv{Y}})+I\bigl(\rv{X};(\bm{I}-\bm{V}\bm{V}^H)\rv{Y}_{\mathrm{c}}\bigm|\widetilde{\rv{Y}}\bigr) \notag\\
  &\overset{(c)}{=}I(\rv{X};\widetilde{\rv{Y}}) \notag\\
  &\overset{(d)}{=}I(\widetilde{\rv{X}};\widetilde{\rv{Y}}),
  \label{eq:app_mi_equivalence}
\end{align}
where (a) holds because the map $\rv{Y}_{\mathrm{c}}\mapsto\bigl(\bm{V}^H\rv{Y}_{\mathrm{c}},(\bm{I}-\bm{V}\bm{V}^H)\rv{Y}_{\mathrm{c}}\bigr)$ is invertible; (b) follows from the chain rule; (c) holds because the column space of $\bm{H}_{\mathrm{c}}$ coincides with that of $\bm{V}$, so that $(\bm{I}-\bm{V}\bm{V}^H)\rv{Y}_{\mathrm{c}}=(\bm{I}-\bm{V}\bm{V}^H)\rv{Z}_{\mathrm{c}}$, which is independent of $(\rv{X},\widetilde{\rv{Y}})$; and (d) holds because $\widetilde{\rv{X}}$ is a function of $\rv{X}$ and, by~\eqref{eq:app_diagonal_channel}, $\widetilde{\rv{Y}}$ depends on $\rv{X}$ only through $\widetilde{\rv{X}}$.

\textit{Step 2 (LQ decomposition):} We perform an LQ decomposition of $\widetilde{\rv{X}}$. When $\mathsf{A}=1$,
\begin{align}
  \bigl\|\widetilde{\rv{X}}\widetilde{\rv{X}}^H-\bm{I}_K\bigr\|_F
  &\overset{(a)}{=}\bigl\|\bm{U}^H(\bm{R}_{\bm{X}}^{\star})^{-1/2}(\rv{R}_{\rv{X}}-\bm{R}_{\bm{X}}^{\star})(\bm{R}_{\bm{X}}^{\star})^{-1/2}\bm{U}\bigr\|_F \notag\\
  &\overset{(b)}{\leq}\bigl\|(\bm{R}_{\bm{X}}^{\star})^{-1}\bigr\|_2\,\|\rv{R}_{\rv{X}}-\bm{R}_{\bm{X}}^{\star}\|_F \notag\\
  &\overset{(c)}{\leq}2\rho^{-s/2+\epsilon},
  \label{eq:app_gram_deviation}
\end{align}
where (a) uses $\widetilde{\rv{X}}\widetilde{\rv{X}}^H=\bm{U}^H(\bm{R}_{\bm{X}}^{\star})^{-1/2}\rv{R}_{\rv{X}}(\bm{R}_{\bm{X}}^{\star})^{-1/2}\bm{U}$ and $\bm{U}^H\bm{U}=\bm{I}_K$; (b) uses $\|\bm{U}^H\bm{B}\bm{U}\|_F\leq\|\bm{B}\|_F$ and $\|\bm{A}\bm{B}\bm{C}\|_F\leq\|\bm{A}\|_2\|\bm{B}\|_F\|\bm{C}\|_2$; and (c) uses $\mathsf{A}=1$ and $\lambda_{\min}(\bm{R}_{\bm{X}}^{\star})\geq\frac{1}{2}$. Let $\operatorname{Chol}(\cdot)$ denote the lower-triangular Cholesky factor with positive diagonal entries. Since $\operatorname{Chol}(\cdot)$ is Lipschitz continuous in a neighborhood of $\bm{I}_K$~\cite{Stewart1997IMA}, there exists $C_1$ such that $\|\operatorname{Chol}(\bm{I}_K+\bm{B})-\bm{I}_K\|_F\leq C_1\|\bm{B}\|_F$ for any Hermitian matrix $\bm{B}$ with $\|\bm{B}\|_F\leq\frac{1}{2}$. Hence, for sufficiently large $\rho$, letting $\bm{\Delta}:=\operatorname{Chol}(\widetilde{\rv{X}}\widetilde{\rv{X}}^H)-\bm{I}_K$ and $\rv{Q}:=(\bm{I}_K+\bm{\Delta})^{-1}\widetilde{\rv{X}}$, we have $\rv{Q}\rv{Q}^H=(\bm{I}_K+\bm{\Delta})^{-1}\widetilde{\rv{X}}\widetilde{\rv{X}}^H(\bm{I}_K+\bm{\Delta})^{-H}=\bm{I}_K$ and
\begin{align}
  \widetilde{\rv{X}}=(\bm{I}_K+\bm{\Delta})\rv{Q},
  \label{eq:app_lq}
\end{align}
where $\rv{Q}\in\mathcal{S}_{T,K}$, $\bm{\Delta}\in\mathcal{D}_{\Delta}:=\{\bm{D}\in\mathcal{T}\mid\|\bm{D}\|_F\leq C_2\rho^{-s/2+\epsilon}\}$ with $C_2:=2C_1$, and $\mathcal{T}$ denotes the set of $K\times K$ complex lower-triangular matrices with real diagonal entries. It follows that $\widetilde{\rv{Y}}=\bm{\Sigma}(\bm{I}_K+\bm{\Delta})\rv{Q}+\widetilde{\rv{Z}}$. The $i$th row of $\bm{\Delta}$ contains $i-1$ complex entries and one real diagonal entry, i.e., $\nu_i$ real degrees of freedom; given the first $i-1$ rows of $\rv{Q}$, its $i$th row lies on the unit sphere in the orthogonal complement (of complex dimension $T-i+1$) of the span of the first $i-1$ rows, i.e., it has $2(T-i+1)-1=\tau_i$ real degrees of freedom.

\textit{Step 3 (Mutual information bound via covering nets):} We quantize $(\bm{\Delta},\rv{Q})$. Let $K_0:=\sqrt{K}+\frac{1}{2}$. Suppose that finite sets $\mathcal{N}_{\Delta}\subset\mathcal{D}_{\Delta}$ and $\mathcal{N}_Q\subset\mathcal{S}_{T,K}$ and a quantization map $(\bm{\Delta},\bm{Q})\mapsto(\widehat{\bm{\Delta}},\widehat{\bm{Q}})\in\mathcal{N}_{\Delta}\times\mathcal{N}_Q$ satisfy, for any $(\bm{\Delta},\bm{Q})\in\mathcal{D}_{\Delta}\times\mathcal{S}_{T,K}$,
\begin{align}
  \bigl\|\bm{\Sigma}(\bm{\Delta}-\widehat{\bm{\Delta}})\bigr\|_F&\leq\frac{1}{2},
  \label{eq:app_quantization_normal}\\
  \bigl\|\bm{\Sigma}(\bm{Q}-\widehat{\bm{Q}})\bigr\|_F&\leq\frac{1}{2K_0}.
  \label{eq:app_quantization_tangent}
\end{align}
These two sets will be constructed below. Let $\widetilde{\bm{X}}:=(\bm{I}_K+\bm{\Delta})\bm{Q}$ and $\widehat{\bm{X}}:=(\bm{I}_K+\widehat{\bm{\Delta}})\widehat{\bm{Q}}$. Since $\bm{I}_K+\widehat{\bm{\Delta}}$ is lower triangular and $\sigma_i/\sigma_j\leq 1$ for $i\geq j$, each entry of $\bm{\Sigma}(\bm{I}_K+\widehat{\bm{\Delta}})\bm{\Sigma}^{-1}$ is obtained by multiplying the corresponding entry of $\bm{I}_K+\widehat{\bm{\Delta}}$ by a factor not exceeding $1$; moreover, $\|\widehat{\bm{\Delta}}\|_F\leq C_2\rho^{-s/2+\epsilon}\leq\frac{1}{2}$ for sufficiently large $\rho$. Therefore,
\begin{align}
  \bigl\|\bm{\Sigma}(\widetilde{\bm{X}}-\widehat{\bm{X}})\bigr\|_F
  &\overset{(a)}{=}\Bigl\|\bm{\Sigma}(\bm{\Delta}-\widehat{\bm{\Delta}})\bm{Q}+\bigl(\bm{\Sigma}(\bm{I}_K+\widehat{\bm{\Delta}})\bm{\Sigma}^{-1}\bigr)\bm{\Sigma}(\bm{Q}-\widehat{\bm{Q}})\Bigr\|_F \notag\\
  &\overset{(b)}{\leq}\bigl\|\bm{\Sigma}(\bm{\Delta}-\widehat{\bm{\Delta}})\bigr\|_F+\bigl\|\bm{I}_K+\widehat{\bm{\Delta}}\bigr\|_F\,\bigl\|\bm{\Sigma}(\bm{Q}-\widehat{\bm{Q}})\bigr\|_F \notag\\
  &\overset{(c)}{\leq}\frac{1}{2}+K_0\cdot\frac{1}{2K_0}=1,
  \label{eq:app_total_quantization_error}
\end{align}
where (a) follows by direct expansion from the definitions; (b) uses the triangle inequality, $\|\bm{Q}\|_2=1$, and the above entrywise scaling property; and (c) follows from~\eqref{eq:app_quantization_normal}, \eqref{eq:app_quantization_tangent}, and $\|\bm{I}_K+\widehat{\bm{\Delta}}\|_F\leq\sqrt{K}+\frac{1}{2}=K_0$.

Let $(\widehat{\bm{\Delta}},\widehat{\rv{Q}})$ denote the quantized value of $(\bm{\Delta},\rv{Q})$, and define $\widehat{\rv{X}}$ as above. Since $(\widehat{\bm{\Delta}},\widehat{\rv{Q}})$ is a deterministic function of $\widetilde{\rv{X}}$, we have
\begin{align}
  I(\widetilde{\rv{X}};\widetilde{\rv{Y}})
  &\overset{(a)}{=}I(\widehat{\bm{\Delta}},\widehat{\rv{Q}};\widetilde{\rv{Y}})+I(\widetilde{\rv{X}};\widetilde{\rv{Y}}\mid\widehat{\bm{\Delta}},\widehat{\rv{Q}}) \notag\\
  &\overset{(b)}{\leq}H(\widehat{\bm{\Delta}},\widehat{\rv{Q}})+h(\widetilde{\rv{Y}}\mid\widehat{\bm{\Delta}},\widehat{\rv{Q}})-h(\widetilde{\rv{Y}}\mid\widetilde{\rv{X}},\widehat{\bm{\Delta}},\widehat{\rv{Q}}) \notag\\
  &\overset{(c)}{=}H(\widehat{\bm{\Delta}},\widehat{\rv{Q}})+h\bigl(\bm{\Sigma}(\widetilde{\rv{X}}-\widehat{\rv{X}})+\widetilde{\rv{Z}}\bigm|\widehat{\bm{\Delta}},\widehat{\rv{Q}}\bigr)-h(\widetilde{\rv{Z}}) \notag\\
  &\overset{(d)}{\leq}\log|\mathcal{N}_{\Delta}|+\log|\mathcal{N}_Q|+\log\det\Bigl(\bm{I}+\operatorname{Cov}\bigl(\operatorname{vec}(\bm{\Sigma}(\widetilde{\rv{X}}-\widehat{\rv{X}}))\bigr)\Bigr) \notag\\
  &\overset{(e)}{\leq}\log|\mathcal{N}_{\Delta}|+\log|\mathcal{N}_Q|+\mathbb{E}\bigl\|\bm{\Sigma}(\widetilde{\rv{X}}-\widehat{\rv{X}})\bigr\|_F^2 \notag\\
  &\overset{(f)}{\leq}\log|\mathcal{N}_{\Delta}|+\log|\mathcal{N}_Q|+1,
  \label{eq:app_mi_covering_bound}
\end{align}
where (a) follows from the chain rule; (b) uses the nonnegativity of the discrete conditional entropy; (c) subtracts the known term $\bm{\Sigma}\widehat{\rv{X}}$ given $(\widehat{\bm{\Delta}},\widehat{\rv{Q}})$ and uses the independence of $\widetilde{\rv{Z}}$ and $\widetilde{\rv{X}}$; (d) uses the cardinality bound on the discrete entropy, the fact that conditioning reduces entropy, and the maximum-entropy property of the Gaussian distribution~\cite{Neeser1993TIT}; (e) uses $\log\det(\bm{I}+\bm{B})\leq\operatorname{tr}(\bm{B})$ and $\operatorname{tr}\operatorname{Cov}(\cdot)\leq\mathbb{E}\|\cdot\|^2$; and (f) follows from~\eqref{eq:app_total_quantization_error}.

\textit{Step 4 (Construction of the radial net $\mathcal{N}_{\Delta}$):} After the deterministic zero coordinates are removed, the $i$th row of $\bm{\Sigma}\bm{\Delta}$ can be represented by its first $i$ coordinates $\sigma_i(\Delta_{i1},\ldots,\Delta_{ii})\in\mathbb{C}^{i-1}\times\mathbb{R}\cong\mathbb{R}^{\nu_i}$, whose norm does not exceed $\sigma_i\|\bm{\Delta}\|_F\leq C_2\sigma_i\rho^{-s/2+\epsilon}$. Hence,
\begin{align}
  \bm{\Sigma}\mathcal{D}_{\Delta}\subset\prod_{i=1}^{K}\mathcal{B}^{\nu_i}\bigl(C_2\sigma_i\rho^{-s/2+\epsilon}\bigr),
  \label{eq:app_normal_product}
\end{align}
where $\mathcal{B}^d(R)$ denotes the Euclidean ball of radius $R$ in $\mathbb{R}^d$. Let $\mathcal{N}_{\Delta}$ be the preimage under $\bm{\Sigma}$ of a minimal $\frac{1}{2}$-net of $\bm{\Sigma}\mathcal{D}_{\Delta}$ with centers in $\bm{\Sigma}\mathcal{D}_{\Delta}$ (the centers are restricted to this set to ensure that $\mathcal{N}_{\Delta}\subset\mathcal{D}_{\Delta}$), and quantize $\bm{\Delta}$ to the net point $\widehat{\bm{\Delta}}\in\mathcal{N}_{\Delta}$ that minimizes $\|\bm{\Sigma}(\bm{\Delta}-\widehat{\bm{\Delta}})\|_F$ (here and in the quantizers below, ties are broken in favor of the first point in a prescribed enumeration order); then~\eqref{eq:app_quantization_normal} holds. Let $N_{\mathrm{int}}$ and $N_{\mathrm{ext}}$ denote the covering numbers with centers restricted to the set and with arbitrary centers, respectively. Then
\begin{align}
  |\mathcal{N}_{\Delta}|=N_{\mathrm{int}}\Bigl(\bm{\Sigma}\mathcal{D}_{\Delta},\frac{1}{2}\Bigr)
  &\overset{(a)}{\leq}N_{\mathrm{ext}}\Bigl(\bm{\Sigma}\mathcal{D}_{\Delta},\frac{1}{4}\Bigr) \notag\\
  &\overset{(b)}{\leq}\prod_{i=1}^{K}N_{\mathrm{ext}}\Bigl(\mathcal{B}^{\nu_i}\bigl(C_2\sigma_i\rho^{-s/2+\epsilon}\bigr),\frac{1}{4\sqrt{K}}\Bigr) \notag\\
  &\overset{(c)}{\leq}\prod_{i=1}^{K}\bigl(1+8\sqrt{K}C_2\sigma_i\rho^{-s/2+\epsilon}\bigr)^{\nu_i},
  \label{eq:app_normal_covering}
\end{align}
where (a) uses $N_{\mathrm{int}}(\mathcal{S},2\eta)\leq N_{\mathrm{ext}}(\mathcal{S},\eta)$~\cite{Vershynin2018}; (b) follows from~\eqref{eq:app_normal_product} by covering each factor of the product space with precision $\frac{1}{4\sqrt{K}}$, so that the total error does not exceed $\frac{1}{4}$; and (c) uses the volumetric covering bound $N_{\mathrm{ext}}(\mathcal{B}^d(R),\eta)\leq(1+2R/\eta)^d$ for Euclidean balls~\cite{Vershynin2018}. Using $1+bx\leq(1+b)\max\{1,x\}$ and $\sum_{i=1}^{K}\nu_i=K^2$, we further obtain
\begin{align}
  \log|\mathcal{N}_{\Delta}|\leq\sum_{i=1}^{K}\nu_i\log\max\bigl\{1,\sigma_i\rho^{-s/2+\epsilon}\bigr\}+K^2\log\bigl(1+8\sqrt{K}C_2\bigr).
  \label{eq:app_normal_covering_exponent}
\end{align}

\textit{Step 5 (Construction of the angular tree net $\mathcal{N}_Q$):} Let $\bm{q}_i$ denote the conjugate transpose of the $i$th row of $\bm{Q}$, i.e., $\bm{Q}=[\bm{q}_1,\ldots,\bm{q}_K]^H$, and let
\begin{align}
  \theta_i:=\min\Bigl\{2,\frac{C_3}{\sigma_i}\Bigr\},
  \label{eq:app_tangent_resolution}
\end{align}
where $C_3:=1/(2K_0 5^K)$. For orthonormal vectors $\widehat{\bm{q}}_{<i}:=(\widehat{\bm{q}}_1,\ldots,\widehat{\bm{q}}_{i-1})$, let $\mathcal{N}_i(\widehat{\bm{q}}_{<i})$ be a maximal $\theta_i$-separated set on the unit sphere (of real dimension $\tau_i$) in $\operatorname{span}(\widehat{\bm{q}}_{<i})^\perp$; such a set is also a $\theta_i$-net. Since the open spherical caps of chordal radius $\theta_i/2$ centered at its points are pairwise disjoint and each cap has normalized measure at least $c(\tau_i)\theta_i^{\tau_i}$~\cite{Li2011Cap}, we have $|\mathcal{N}_i|\leq C(\tau_i)\theta_i^{-\tau_i}$ with $C(\tau_i):=1/c(\tau_i)$. Let
\begin{align}
  \mathcal{N}_Q:=\bigl\{[\widehat{\bm{q}}_1,\ldots,\widehat{\bm{q}}_K]^H\bigm|\widehat{\bm{q}}_i\in\mathcal{N}_i(\widehat{\bm{q}}_{<i}),\ i=1,\ldots,K\bigr\}\subset\mathcal{S}_{T,K}.
  \label{eq:app_tree_net}
\end{align}
Then $|\mathcal{N}_Q|\leq\prod_{i=1}^{K}C(\tau_i)\theta_i^{-\tau_i}$. The quantizer selects $\widehat{\bm{q}}_1,\widehat{\bm{q}}_2,\ldots$ sequentially: let $\widehat{\bm{P}}_i$ denote the orthogonal projection onto $\operatorname{span}(\widehat{\bm{q}}_{<i})^\perp$; if $\|\widehat{\bm{P}}_i\bm{q}_i\|_2\geq\frac{1}{2}$, let $\widehat{\bm{q}}_i$ be the point in $\mathcal{N}_i(\widehat{\bm{q}}_{<i})$ closest to $\widehat{\bm{P}}_i\bm{q}_i/\|\widehat{\bm{P}}_i\bm{q}_i\|_2$, and otherwise let $\widehat{\bm{q}}_i$ be the first point of this finite net. Let $e_i:=\|\bm{q}_i-\widehat{\bm{q}}_i\|_2$. Since $\bm{q}_j^H\bm{q}_i=0$ for $j<i$,
\begin{align}
  \bigl\|\bm{q}_i-\widehat{\bm{P}}_i\bm{q}_i\bigr\|_2
  =\Bigl\|\sum_{j<i}\widehat{\bm{q}}_j\widehat{\bm{q}}_j^H\bm{q}_i\Bigr\|_2
  =\Bigl\|\sum_{j<i}\widehat{\bm{q}}_j(\widehat{\bm{q}}_j-\bm{q}_j)^H\bm{q}_i\Bigr\|_2
  \leq\sum_{j<i}e_j.
  \label{eq:app_projection_error}
\end{align}
If $\sum_{j<i}e_j\leq\frac{1}{2}$, then $\|\widehat{\bm{P}}_i\bm{q}_i\|_2\geq\frac{1}{2}$ and
\begin{align}
  e_i
  &\leq\Bigl\|\bm{q}_i-\frac{\widehat{\bm{P}}_i\bm{q}_i}{\|\widehat{\bm{P}}_i\bm{q}_i\|_2}\Bigr\|_2+\theta_i \notag\\
  &\leq\bigl\|\bm{q}_i-\widehat{\bm{P}}_i\bm{q}_i\bigr\|_2+\bigl|1-\|\widehat{\bm{P}}_i\bm{q}_i\|_2\bigr|+\theta_i \notag\\
  &\leq 2\sum_{j<i}e_j+\theta_i;
  \label{eq:app_case_small}
\end{align}
otherwise, $e_i\leq 2<4\sum_{j<i}e_j$. Multiplying both sides by $\sigma_i$ and using $\sigma_i\leq\sigma_j$ for $j<i$ and $\sigma_i\theta_i\leq C_3$, we obtain in both cases
\begin{align}
  \sigma_ie_i\leq 4\sum_{j<i}\sigma_je_j+C_3.
  \label{eq:app_weighted_error_recursion}
\end{align}
By induction, $\sigma_ie_i\leq 5^{i-1}C_3$, and hence
\begin{align}
  \bigl\|\bm{\Sigma}(\bm{Q}-\widehat{\bm{Q}})\bigr\|_F=\Bigl(\sum_{i=1}^{K}\sigma_i^2e_i^2\Bigr)^{1/2}\leq\Bigl(\sum_{i=1}^{K}25^{i-1}\Bigr)^{1/2}C_3\leq 5^KC_3=\frac{1}{2K_0},
  \label{eq:app_tangent_error}
\end{align}
i.e.,~\eqref{eq:app_quantization_tangent} holds. Moreover, since $\theta_i^{-1}\leq\max\{1,\sigma_i\}/C_3$, we have
\begin{align}
  \log|\mathcal{N}_Q|\leq\sum_{i=1}^{K}\tau_i\log\max\{1,\sigma_i\}+\sum_{i=1}^{K}\Bigl[\log C(\tau_i)+\tau_i\log\frac{1}{C_3}\Bigr].
  \label{eq:app_tangent_covering_exponent}
\end{align}

\textit{Step 6 (Combination):} Since $\sigma_i=\sqrt{T}\rho^{\frac{1-\alpha_i}{2}}$ and $\log\max\{1,\sqrt{T}\rho^{x/2}\}\leq\frac{x^+}{2}\log\rho+\frac{1}{2}\log T$ for any $x\in\mathbb{R}$, we have
\begin{align}
  \log\max\{1,\sigma_i\}&\leq\frac{(1-\alpha_i)^+}{2}\log\rho+\frac{1}{2}\log T, \label{eq:app_exponent_bound_1}\\
  \log\max\bigl\{1,\sigma_i\rho^{-s/2+\epsilon}\bigr\}&\leq\frac{(1-s+2\epsilon-\alpha_i)^+}{2}\log\rho+\frac{1}{2}\log T \notag\\
  &\leq\Bigl[\frac{(1-s-\alpha_i)^+}{2}+\epsilon\Bigr]\log\rho+\frac{1}{2}\log T.
  \label{eq:app_exponent_bound_2}
\end{align}
Substituting~\eqref{eq:app_exponent_bound_1} and~\eqref{eq:app_exponent_bound_2} into~\eqref{eq:app_tangent_covering_exponent} and~\eqref{eq:app_normal_covering_exponent}, respectively, and combining the results with~\eqref{eq:app_mi_conditioning}, \eqref{eq:app_mi_equivalence}, and~\eqref{eq:app_mi_covering_bound}, we obtain
\begin{align}
  I(\rv{X};\rv{Y}_{\mathrm{c}})
  &\leq\frac{1}{2}\sum_{i=1}^{K}\Bigl[\tau_i(1-\alpha_i)^++\nu_i(1-s-\alpha_i)^+\Bigr]\log\rho+\epsilon\sum_{i=1}^{K}\nu_i\log\rho+C_{\epsilon} \notag\\
  &=\bigl[\mathcal{I}_s(\bm{\alpha})+\epsilon K^2\bigr]\log\rho+C_{\epsilon},
  \label{eq:app_final_bound}
\end{align}
where $C_{\epsilon}$ depends on $\epsilon$ but not on $\bm{H}_{\mathrm{c}}$, and~\eqref{eq:app_final_bound} holds uniformly for all sufficiently large $\rho$ and almost every $\bm{H}_{\mathrm{c}}$. Letting first $\rho\to\infty$ for fixed $\epsilon\in(0,s/2)$ and then $\epsilon\downarrow 0$ yields~\eqref{eq:mutual_information_upper_bound}, where the $o(\log\rho)$ term is uniform in $\bm{H}_{\mathrm{c}}$. This completes the proof of Lemma~\ref{lem:mutual_information_upper_bound}.
\end{IEEEproof}

\section{Proof of Lemma~\ref{lem:small_ball_probability}}
\label{app:small_ball_probability}
\begin{IEEEproof}
Fix $\rv{H}_{\mathrm{c}}=\bm{H}_{\mathrm{c}}$. We adopt the notation $\tau_i$, $\nu_i$, $\mathcal{T}$, and $\widetilde{\rv{X}}$ and the constant $C_1$ from Appendix~\ref{app:mutual_information_upper_bound}, as well as the singular value decomposition in~\eqref{eq:app_svd} and $\bm{\Sigma}=\operatorname{diag}(\sigma_1,\ldots,\sigma_K)$, and use $C_0,C_2,\ldots$ to denote other positive constants independent of $(\rho,\bm{H}_{\mathrm{c}},\bm{Y}_0,u)$. We first assume that $s\in[0,1)$, in which case $\rv{E}$ is uniformly distributed as in~\eqref{eq:hermitian_ball}. Let $\eta:=c\rho^{-s/2}$; since $c$ is sufficiently small, we may assume that $\eta\leq c\leq\frac{1}{2}$. The case $s\geq 1$ is treated at the end of this appendix.

\textit{Step 1 (Lower-triangular--row-orthonormal decomposition):} As in Appendix~\ref{app:mutual_information_upper_bound}, we write the received codeword in a lower-triangular--row-orthonormal form over the equivalent diagonal channel. By~\eqref{eq:random_codeword}, $\widetilde{\rv{X}}=\frac{1}{\sqrt{T}}\bm{U}^H(\bm{R}_{\bm{X}}^{\star})^{-1/2}\rv{X}=\bm{U}^H(\bm{I}_M+\rv{E})^{1/2}\rv{Q}_0$. With $\rv{E}':=\bm{U}^H\rv{E}\bm{U}$, we have
\begin{align}
  \widetilde{\rv{X}}\widetilde{\rv{X}}^H=\bm{U}^H(\bm{I}_M+\rv{E})\bm{U}=\bm{I}_K+\rv{E}'.
  \label{eq:app_sb_gram}
\end{align}
Since $\|\rv{E}'\|_F\leq\|\rv{E}\|_F\leq\eta\leq\frac{1}{2}$, we can define $\bm{I}_K+\bm{\Delta}:=\operatorname{Chol}(\bm{I}_K+\rv{E}')$ and $\rv{Q}:=(\bm{I}_K+\bm{\Delta})^{-1}\widetilde{\rv{X}}$. Then $\bm{\Delta}\in\mathcal{T}$ and $\rv{Q}\in\mathcal{S}_{T,K}$, and the Lipschitz continuity of the Cholesky factor~\cite{Stewart1997IMA} gives
\begin{align}
  \|\bm{\Delta}\|_F\leq C_1\|\rv{E}'\|_F\leq C_1\eta.
  \label{eq:app_sb_delta_bound}
\end{align}
Hence,
\begin{align}
  \sqrt{\frac{\rho}{M}}\bm{H}_{\mathrm{c}}\rv{X}
  &\overset{(a)}{=}\bm{V}\bm{\Sigma}\widetilde{\rv{X}} \notag\\
  &\overset{(b)}{=}\bm{V}\bm{\Sigma}(\bm{I}_K+\bm{\Delta})\rv{Q},
  \label{eq:app_sb_channel}
\end{align}
where (a) follows from~\eqref{eq:app_svd} and the definition of $\widetilde{\rv{X}}$, as in the derivation of~\eqref{eq:app_diagonal_channel}, and (b) follows from the definition of $\rv{Q}$. Moreover, by~\eqref{eq:app_sb_gram}, $\bm{\Delta}$ depends only on $\rv{E}$, whereas $\rv{Q}=\rv{G}\rv{Q}_0$ with $\rv{G}:=(\bm{I}_K+\bm{\Delta})^{-1}\bm{U}^H(\bm{I}_M+\rv{E})^{1/2}$. Since $\rv{Q}_0\rv{Q}_0^H=\bm{I}_M$, we have $\rv{G}\rv{G}^H=\rv{Q}\rv{Q}^H=\bm{I}_K$, i.e., $\rv{G}$ has orthonormal rows.

\textit{Step 2 (Statistical decoupling of $\rv{Q}$ and $\bm{\Delta}$):} Given $\rv{E}=\bm{E}$, $\rv{G}=\bm{G}$ is a deterministic matrix with orthonormal rows. By the right unitary invariance of the Haar measure, for any $T\times T$ unitary matrix $\bm{B}$, we have, conditioned on $\rv{E}=\bm{E}$,
\begin{align}
  \rv{Q}\bm{B}=\bm{G}\rv{Q}_0\bm{B}\overset{d}{=}\bm{G}\rv{Q}_0=\rv{Q}.
  \label{eq:app_sb_right_invariance}
\end{align}
By the uniqueness of the right-unitarily invariant probability measure on $\mathcal{S}_{T,K}$, $\rv{Q}$ is Haar distributed on $\mathcal{S}_{T,K}$ conditioned on $\rv{E}=\bm{E}$. Since this conditional distribution does not depend on $\bm{E}$ and $\bm{\Delta}$ is a function of $\rv{E}$, $\rv{Q}$ is Haar distributed and independent of $\bm{\Delta}$. We complete $\bm{U}$ to an $M\times M$ unitary matrix $[\bm{U},\bm{U}_{\perp}]$. The unitary invariance of the Hermitian ball in~\eqref{eq:hermitian_ball} gives $[\bm{U},\bm{U}_{\perp}]^H\rv{E}[\bm{U},\bm{U}_{\perp}]\overset{d}{=}\rv{E}$, and $\rv{E}'$ is the upper-left $K\times K$ block of the former; hence, the joint distribution of $(\bm{\Delta},\rv{Q})$ does not depend on $\bm{H}_{\mathrm{c}}$. Moreover, let $\rv{q}_i$ denote the conjugate transpose of the $i$th row of $\rv{Q}$. The unitary transformations that fix $\operatorname{span}(\bm{q}_{<i})$ pointwise act transitively on the unit sphere of $\operatorname{span}(\bm{q}_{<i})^\perp$, and the Haar distribution is invariant under these transformations; hence, conditioned on $\rv{q}_{<i}=\bm{q}_{<i}$, $\rv{q}_i$ is uniformly distributed on
\begin{align}
  \mathbb{S}_i:=\bigl\{\bm{q}\in\operatorname{span}(\bm{q}_{<i})^\perp\bigm|\|\bm{q}\|_2=1\bigr\},
  \label{eq:app_sb_sphere}
\end{align}
where $\mathbb{S}_i$ has real dimension $\tau_i$.

\textit{Step 3 (Upper bound on the density of $\bm{\Delta}$):} Consider the Frobenius-isometric real coordinates consisting of the diagonal coordinates $(E_{ii})_{i=1}^{M}$ and the off-diagonal coordinates $(\sqrt{2}\operatorname{Re}E_{ij},\allowbreak\sqrt{2}\operatorname{Im}E_{ij})_{1\leq j<i\leq M}$. In these coordinates, the Hermitian ball in~\eqref{eq:hermitian_ball} is a ball of radius $\eta$ in $\mathbb{R}^{M^2}$, and, after a permutation of the coordinates, $\rv{E}'$ corresponds to the first $K^2$ of them. Let $v_d$ denote the volume of the unit ball in $\mathbb{R}^d$, with $v_0:=1$. Given the first $K^2$ coordinates, the remaining $M^2-K^2$ coordinates lie in an $(M^2-K^2)$-dimensional ball of radius at most $\eta$; integrating over them gives
\begin{align}
  p_{\rv{E}'}(\bm{E}')\leq\frac{v_{M^2-K^2}\,\eta^{M^2-K^2}}{v_{M^2}\,\eta^{M^2}}=\frac{v_{M^2-K^2}}{v_{M^2}}\,\eta^{-K^2}.
  \label{eq:app_sb_projected_density}
\end{align}
We next compute the Jacobian of the map $\bm{\Delta}\mapsto\bm{E}'=(\bm{I}_K+\bm{\Delta})(\bm{I}_K+\bm{\Delta})^H-\bm{I}_K$. With $\bm{L}:=\bm{I}_K+\bm{\Delta}$, for $j<i$,
\begin{subequations}\label{eq:app_sb_cholesky_entries}
\begin{align}
  E'_{ij}&=L_{ij}L_{jj}+\sum_{k<j}L_{ik}L_{jk}^*, \\
  E'_{ii}&=L_{ii}^2+\sum_{k<i}|L_{ik}|^2-1.
\end{align}
\end{subequations}
For both the input $\bm{\Delta}$ and the unscaled output $\bm{E}'$, we arrange the real coordinates row by row in the order $i=1,\ldots,K$ and place the diagonal entry last within the $i$th row, i.e., as $(\operatorname{Re}\Delta_{i1},\operatorname{Im}\Delta_{i1},\ldots,\operatorname{Re}\Delta_{i,i-1},\operatorname{Im}\Delta_{i,i-1},\Delta_{ii})$ and $(\operatorname{Re}E'_{i1},\operatorname{Im}E'_{i1},\ldots,\operatorname{Re}E'_{i,i-1},\operatorname{Im}E'_{i,i-1},E'_{ii})$, respectively. By~\eqref{eq:app_sb_cholesky_entries}, the $i$th row of $\bm{E}'$ depends only on the first $i$ rows of $\bm{L}$; within the $i$th row, $E'_{ij}$ ($j<i$) depends only on $L_{ik}$ with $k\leq j$ and is linear in $L_{ij}$ with the real coefficient $L_{jj}$, while $E'_{ii}$ depends on the preceding entries of the row and on $L_{ii}$, and its derivative with respect to $L_{ii}$ is $2L_{ii}$. Hence, the real Jacobian matrix $\bm{J}(\bm{\Delta})$ of this map is lower triangular with diagonal entries $L_{jj}$ (each complex entry $\Delta_{ij}$ contributes a real determinant of $L_{jj}^2$) and $2L_{ii}$, and thus~\cite{Mathai1997}
\begin{align}
  |\det\bm{J}(\bm{\Delta})|=\prod_{i=1}^{K}\Bigl(2L_{ii}\prod_{j<i}L_{jj}^2\Bigr)=2^K\prod_{i=1}^{K}(1+\Delta_{ii})^{2(K-i)+1}.
  \label{eq:app_sb_cholesky_jacobian}
\end{align}
Since $c$ is sufficiently small, we may assume that $c\leq 1/(2C_1)$; then, by~\eqref{eq:app_sb_delta_bound}, $\frac{1}{2}\leq 1+\Delta_{ii}\leq\frac{3}{2}$, and the real coordinates of the $i$th row of $\bm{\Delta}$, namely $\bm{\Delta}_i:=(\Delta_{i1},\ldots,\Delta_{ii})\in\mathbb{C}^{i-1}\times\mathbb{R}\cong\mathbb{R}^{\nu_i}$, lie in $[-C_1\eta,C_1\eta]^{\nu_i}$. On the Cholesky branch with $1+\Delta_{ii}>0$ for all $i$, the above map is bijective, whereas $p_{\bm{\Delta}}(\bm{\Delta})=0$ outside this branch. Therefore, on this branch,
\begin{align}
  p_{\bm{\Delta}}(\bm{\Delta})
  &\overset{(a)}{=}2^{K(K-1)/2}\,p_{\rv{E}'}\bigl((\bm{I}_K+\bm{\Delta})(\bm{I}_K+\bm{\Delta})^H-\bm{I}_K\bigr)\,|\det\bm{J}(\bm{\Delta})| \notag\\
  &\overset{(b)}{\leq}2^{K(K+1)/2}\Bigl(\frac{3}{2}\Bigr)^{K^2}\frac{v_{M^2-K^2}}{v_{M^2}}\,\eta^{-K^2}=:C_0\eta^{-K^2},
  \label{eq:app_sb_triangular_density}
\end{align}
where (a) follows from the change-of-variables formula, with the factor $2^{K(K-1)/2}$ arising from the scaling between the unscaled output coordinates and the Frobenius-isometric coordinates, and (b) follows from~\eqref{eq:app_sb_projected_density}, \eqref{eq:app_sb_cholesky_jacobian}, and $1+\Delta_{ii}\leq\frac{3}{2}$ (outside the support, $p_{\bm{\Delta}}=0$ and the bound holds trivially).

\textit{Step 4 (Row-by-row decomposition of the small-ball probability):} Let $\widetilde{\bm{Y}}_0:=\bm{V}^H\bm{Y}_0$, and let $\widetilde{\bm{y}}_i$ denote the conjugate transpose of its $i$th row. Since $\bm{Y}_0=\bm{V}\widetilde{\bm{Y}}_0+(\bm{I}_{N_{\mathrm{c}}}-\bm{V}\bm{V}^H)\bm{Y}_0$,~\eqref{eq:app_sb_channel} gives
\begin{align}
  \Bigl\|\sqrt{\frac{\rho}{M}}\bm{H}_{\mathrm{c}}\rv{X}-\bm{Y}_0\Bigr\|_F^2
  &\overset{(a)}{=}\bigl\|\bm{V}\bigl(\bm{\Sigma}(\bm{I}_K+\bm{\Delta})\rv{Q}-\widetilde{\bm{Y}}_0\bigr)\bigr\|_F^2+\bigl\|(\bm{I}_{N_{\mathrm{c}}}-\bm{V}\bm{V}^H)\bm{Y}_0\bigr\|_F^2 \notag\\
  &\overset{(b)}{\geq}\bigl\|\bm{\Sigma}(\bm{I}_K+\bm{\Delta})\rv{Q}-\widetilde{\bm{Y}}_0\bigr\|_F^2,
  \label{eq:app_sb_projection}
\end{align}
where (a) holds because the two terms lie in the column space of $\bm{V}$ and its orthogonal complement, respectively, and (b) uses $\bm{V}^H\bm{V}=\bm{I}_K$. Since $\bm{I}_K+\bm{\Delta}$ is lower triangular, the $i$th row of the matrix on the right-hand side is
\begin{align}
  \bigl[\bm{\Sigma}(\bm{I}_K+\bm{\Delta})\rv{Q}-\widetilde{\bm{Y}}_0\bigr]_{i,:}=\sigma_i\Bigl(\sum_{j<i}\Delta_{ij}\rv{q}_j^H+(1+\Delta_{ii})\rv{q}_i^H\Bigr)-\widetilde{\bm{y}}_i^H,
  \label{eq:app_sb_row}
\end{align}
which depends only on $(\bm{\Delta}_i,\rv{q}_{\leq i})$. With $\mathcal{E}_i:=\{\|[\bm{\Sigma}(\bm{I}_K+\bm{\Delta})\rv{Q}-\widetilde{\bm{Y}}_0]_{i,:}\|_2\leq u\}$, we have
\begin{align}
  \Pr\Bigl(\Bigl\|\sqrt{\frac{\rho}{M}}\bm{H}_{\mathrm{c}}\rv{X}-\bm{Y}_0\Bigr\|_F\leq u\Bigr)
  &\overset{(a)}{\leq}\Pr\Bigl(\bigcap_{i=1}^{K}\mathcal{E}_i\Bigr) \notag\\
  &\overset{(b)}{=}\int p_{\bm{\Delta}}(\bm{\Delta})\,\mathbb{E}_{\rv{Q}}\Bigl[\prod_{i=1}^{K}\mathbbm{1}_{\mathcal{E}_i}\Bigr]\mathrm{d}\bm{\Delta} \notag\\
  &\overset{(c)}{\leq}C_0\eta^{-K^2}\int_{\prod_{i=1}^{K}[-C_1\eta,C_1\eta]^{\nu_i}}\mathbb{E}_{\rv{Q}}\Bigl[\prod_{i=1}^{K}\mathbbm{1}_{\mathcal{E}_i}\Bigr]\mathrm{d}\bm{\Delta} \notag\\
  &\overset{(d)}{=}C_0\eta^{-K^2}\,\mathbb{E}_{\rv{Q}}\Bigl[\prod_{i=1}^{K}g_i(\rv{q}_{\leq i})\Bigr],
  \label{eq:app_sb_product_integral}
\end{align}
where $g_i(\bm{q}_{\leq i}):=\int_{[-C_1\eta,C_1\eta]^{\nu_i}}\mathbbm{1}_{\mathcal{E}_i}\,\mathrm{d}\bm{\Delta}_i$; (a) holds because, by~\eqref{eq:app_sb_projection}, a sum of squared row norms not exceeding $u^2$ implies that each squared row norm does not exceed $u^2$; (b) follows from the independence of $\rv{Q}$ and $\bm{\Delta}$ and Fubini's theorem; (c) follows from~\eqref{eq:app_sb_triangular_density} and the support of $\bm{\Delta}$; and (d) follows by using Fubini's theorem to interchange the integral and the expectation and by noting that, for a fixed $\bm{Q}$, $\mathbbm{1}_{\mathcal{E}_i}$ depends on $\bm{\Delta}$ only through $\bm{\Delta}_i$, so that the integral factorizes. Since $g_i\geq 0$, we take conditional expectations layer by layer starting from $i=K$; using the regular conditional distribution in~\eqref{eq:app_sb_sphere} (for any orthonormal prefix $\bm{q}_{<i}$, $\rv{q}_i$ is uniformly distributed on $\mathbb{S}_i$) and bounding each conditional expectation by its supremum over the orthonormal prefixes $\bm{q}_{<i}$, we obtain
\begin{align}
  \mathbb{E}_{\rv{Q}}\Bigl[\prod_{i=1}^{K}g_i(\rv{q}_{\leq i})\Bigr]
  &=\mathbb{E}\Bigl[g_1(\rv{q}_1)\,\mathbb{E}\Bigl[g_2(\rv{q}_{\leq 2})\cdots\mathbb{E}\bigl[g_K(\rv{q}_{\leq K})\bigm|\rv{q}_{<K}\bigr]\cdots\Bigm|\rv{q}_1\Bigr]\Bigr] \notag\\
  &\leq\prod_{i=1}^{K}\sup_{\bm{q}_{<i}}\mathbb{E}\bigl[g_i(\rv{q}_{\leq i})\bigm|\rv{q}_{<i}=\bm{q}_{<i}\bigr].
  \label{eq:app_sb_peeling}
\end{align}

\textit{Step 5 (Bound on the single-row conditional integral):} Fix an orthonormal prefix $\bm{q}_{<i}$ and decompose $\widetilde{\bm{y}}_i$ as $\widetilde{\bm{y}}_i^H=\sum_{j<i}a_j\bm{q}_j^H+(\widetilde{\bm{y}}_i^\perp)^H$, where $a_j:=\widetilde{\bm{y}}_i^H\bm{q}_j$ and $\widetilde{\bm{y}}_i^\perp\in\operatorname{span}(\bm{q}_{<i})^\perp$. Since $\bm{q}_1,\ldots,\bm{q}_{i-1}$ are mutually orthogonal and $\bm{q}_i,\widetilde{\bm{y}}_i^\perp\in\operatorname{span}(\bm{q}_{<i})^\perp$,~\eqref{eq:app_sb_row} gives
\begin{align}
  \bigl\|\bigl[\bm{\Sigma}(\bm{I}_K+\bm{\Delta})\bm{Q}-\widetilde{\bm{Y}}_0\bigr]_{i,:}\bigr\|_2^2
  &=\Bigl\|\sum_{j<i}(\sigma_i\Delta_{ij}-a_j)\bm{q}_j^H+\bigl(\sigma_i(1+\Delta_{ii})\bm{q}_i-\widetilde{\bm{y}}_i^\perp\bigr)^H\Bigr\|_2^2 \notag\\
  &=\sum_{j<i}|\sigma_i\Delta_{ij}-a_j|^2+\bigl\|\sigma_i(1+\Delta_{ii})\bm{q}_i-\widetilde{\bm{y}}_i^\perp\bigr\|_2^2.
  \label{eq:app_sb_row_split}
\end{align}
Therefore, by the reverse triangle inequality and $\|\bm{q}_i\|_2=1$, $\mathcal{E}_i$ implies that $|\sigma_i\Delta_{ij}-a_j|\leq u$ for $j<i$, that $|\sigma_i(1+\Delta_{ii})-\|\widetilde{\bm{y}}_i^\perp\|_2|\leq u$, and that $\bm{q}_i\in\mathcal{Q}_i$, where
\begin{align}
  \mathcal{Q}_i:=\bigl\{\bm{q}\in\mathbb{S}_i\bigm|\|\sigma_i(1+\Delta_{ii})\bm{q}-\widetilde{\bm{y}}_i^\perp\|_2\leq u\bigr\}.
  \label{eq:app_sb_admissible_direction}
\end{align}
The first two conditions do not involve $\bm{q}_i$ and imply that each real coordinate of $\sigma_i\bm{\Delta}_i$ lies in an interval of length $2u$; hence, $\bm{\Delta}_i$ lies in the intersection of two $\nu_i$-dimensional cubes with side lengths $2C_1\eta$ and $2u/\sigma_i$, respectively. Let
\begin{align}
  \mathcal{D}_i:=\Bigl\{\bm{\Delta}_i\in[-C_1\eta,C_1\eta]^{\nu_i}\Bigm|
  |\sigma_i\Delta_{ij}-a_j|\leq u,\ j<i;
  \bigl|\sigma_i(1+\Delta_{ii})-\|\widetilde{\bm{y}}_i^\perp\|_2\bigr|\leq u\Bigr\}.
  \label{eq:app_sb_normal_volume}
\end{align}
Then $\operatorname{Leb}(\mathcal{D}_i)\leq\min\bigl\{2C_1\eta,\frac{2u}{\sigma_i}\bigr\}^{\nu_i}$. Relaxing $\mathcal{E}_i$ to the intersection of the above three conditions and interchanging the conditional expectation and the integral over $\bm{\Delta}_i$ by Fubini's theorem, we obtain
\begin{align}
  \mathbb{E}\bigl[g_i(\rv{q}_{\leq i})\bigm|\rv{q}_{<i}=\bm{q}_{<i}\bigr]
  &\leq\int_{\mathcal{D}_i}\Pr\bigl(\rv{q}_i\in\mathcal{Q}_i\bigm|\rv{q}_{<i}=\bm{q}_{<i}\bigr)\,\mathrm{d}\bm{\Delta}_i \notag\\
  &\leq\min\Bigl\{2C_1\eta,\frac{2u}{\sigma_i}\Bigr\}^{\nu_i}\sup_{|\Delta_{ii}|\leq C_1\eta}\Pr\bigl(\rv{q}_i\in\mathcal{Q}_i\bigm|\rv{q}_{<i}=\bm{q}_{<i}\bigr).
  \label{eq:app_sb_row_bound}
\end{align}
For the latter factor, if $\mathcal{Q}_i\neq\emptyset$, choose any $\bm{q}_i^\circ\in\mathcal{Q}_i$. Then, for any $\bm{q}_i\in\mathcal{Q}_i$, the triangle inequality and $1+\Delta_{ii}\geq\frac{1}{2}$ give
\begin{align}
  \frac{\sigma_i}{2}\|\bm{q}_i-\bm{q}_i^\circ\|_2
  \leq\bigl\|\sigma_i(1+\Delta_{ii})\bm{q}_i-\widetilde{\bm{y}}_i^\perp\bigr\|_2+\bigl\|\sigma_i(1+\Delta_{ii})\bm{q}_i^\circ-\widetilde{\bm{y}}_i^\perp\bigr\|_2
  \leq 2u,
  \label{eq:app_sb_cap_radius}
\end{align}
i.e., $\mathcal{Q}_i$ is contained in the spherical cap on $\mathbb{S}_i$ centered at $\bm{q}_i^\circ$ with chordal radius $4u/\sigma_i$. Let $\mu_d$ and $\omega_d$ denote the normalized uniform measure and the surface area of the $d$-dimensional unit sphere, respectively. For a chordal radius $\theta\in(0,2]$, the geodesic radius satisfies $\vartheta=2\arcsin(\theta/2)\leq\pi\theta/2$, and hence, by the area formula for spherical caps~\cite{Li2011Cap},
\begin{align}
  \mu_d\bigl(\operatorname{Cap}(\theta)\bigr)=\frac{\omega_{d-1}}{\omega_d}\int_0^{\vartheta}\sin^{d-1}\phi\,\mathrm{d}\phi\leq\frac{\omega_{d-1}}{d\,\omega_d}\vartheta^d\leq\frac{\omega_{d-1}}{d\,\omega_d}\Bigl(\frac{\pi}{2}\Bigr)^d\theta^d;
  \label{eq:app_sb_cap_measure}
\end{align}
for $\theta>2$, $\mu_d\leq 1$ holds trivially. Therefore, since $\mathbb{S}_i$ has real dimension $\tau_i$, there exists $C_2$ such that, uniformly over $\bm{q}_{<i}$, $\Delta_{ii}$, and $\widetilde{\bm{y}}_i^\perp$,
\begin{align}
  \Pr\bigl(\rv{q}_i\in\mathcal{Q}_i\bigm|\rv{q}_{<i}=\bm{q}_{<i}\bigr)\leq C_2\min\Bigl\{1,\frac{4u}{\sigma_i}\Bigr\}^{\tau_i}.
  \label{eq:app_sb_angular_probability}
\end{align}
Substituting~\eqref{eq:app_sb_angular_probability} into~\eqref{eq:app_sb_row_bound}, and noting that the resulting bound holds uniformly over $a_j$, $\widetilde{\bm{y}}_i^\perp$, and orthonormal prefixes $\bm{q}_{<i}$, we obtain
\begin{align}
  \sup_{\bm{q}_{<i}}\mathbb{E}\bigl[g_i(\rv{q}_{\leq i})\bigm|\rv{q}_{<i}=\bm{q}_{<i}\bigr]\leq C_2\min\Bigl\{2C_1\eta,\frac{2u}{\sigma_i}\Bigr\}^{\nu_i}\min\Bigl\{1,\frac{4u}{\sigma_i}\Bigr\}^{\tau_i}.
  \label{eq:app_sb_single_row_bound}
\end{align}

\textit{Step 6 (Combination of the rows):} Substituting~\eqref{eq:app_sb_single_row_bound} into~\eqref{eq:app_sb_peeling} and~\eqref{eq:app_sb_product_integral} gives
\begin{align}
  \Pr\Bigl(\Bigl\|\sqrt{\frac{\rho}{M}}\bm{H}_{\mathrm{c}}\rv{X}-\bm{Y}_0\Bigr\|_F\leq u\Bigr)
  &\leq C_0\eta^{-K^2}\prod_{i=1}^{K}C_2\min\Bigl\{2C_1\eta,\frac{2u}{\sigma_i}\Bigr\}^{\nu_i}\min\Bigl\{1,\frac{4u}{\sigma_i}\Bigr\}^{\tau_i} \notag\\
  &\overset{(a)}{=}C_0C_2^K\prod_{i=1}^{K}\min\Bigl\{2C_1,\frac{2u}{c\,\sigma_i\rho^{-s/2}}\Bigr\}^{\nu_i}\min\Bigl\{1,\frac{4u}{\sigma_i}\Bigr\}^{\tau_i} \notag\\
  &\overset{(b)}{\leq}Cu^{2KT}\prod_{i=1}^{K}\min\Bigl\{1,\frac{1}{\sigma_i\rho^{-s/2}}\Bigr\}^{\nu_i}\min\Bigl\{1,\frac{1}{\sigma_i}\Bigr\}^{\tau_i} \notag\\
  &\overset{(c)}{\leq}Cu^{2KT}\rho^{-\frac{1}{2}\sum_{i=1}^{K}\left[\tau_i(1-\alpha_i^+)^++\nu_i(1-s-\alpha_i^+)^+\right]} \notag\\
  &\overset{(d)}{=}Cu^{2KT}\rho^{-\mathcal{I}_s(\bm{\alpha}^+)},
  \label{eq:app_sb_assembled}
\end{align}
where $C:=C_0C_2^K\max\{2C_1,2/c\}^{K^2}4^{\sum_{i=1}^{K}\tau_i}$; (a) distributes $\eta^{-K^2}=\prod_{i=1}^{K}\eta^{-\nu_i}$ over the rows by using $\sum_{i=1}^{K}\nu_i=K^2$ and then uses $\eta=c\rho^{-s/2}$; (b) uses $\min\{2C_1,\frac{2u}{c\,\sigma_i\rho^{-s/2}}\}\leq\max\{2C_1,\frac{2}{c}\}\,u\min\{1,\frac{1}{\sigma_i\rho^{-s/2}}\}$ and $\min\{1,\frac{4u}{\sigma_i}\}\leq 4u\min\{1,\frac{1}{\sigma_i}\}$, both of which hold because $u\geq 1$, together with $\nu_i+\tau_i=2T$; (c) holds because $\sigma_i=\sqrt{T}\rho^{(1-\alpha_i)/2}$, $T\geq 1$, and $\alpha_i\leq\alpha_i^+$ imply $\sigma_i\geq\rho^{(1-\alpha_i^+)/2}$, so that $\min\{1,1/\sigma_i\}\leq\rho^{-(1-\alpha_i^+)^+/2}$ and $\min\{1,1/(\sigma_i\rho^{-s/2})\}\leq\rho^{-(1-s-\alpha_i^+)^+/2}$; and (d) follows from~\eqref{eq:outage_prelog}.

\textit{Case $s\geq 1$:} In this case, $\rv{E}=\bm{0}$ and hence $\bm{\Delta}=\bm{0}$. By~\eqref{eq:app_sb_channel}, $\sqrt{\rho/M}\,\bm{H}_{\mathrm{c}}\rv{X}=\bm{V}\bm{\Sigma}\rv{Q}$, where $\rv{Q}=\bm{U}^H\rv{Q}_0$ is Haar distributed on $\mathcal{S}_{T,K}$. We repeat the arguments of~\eqref{eq:app_sb_projection}--\eqref{eq:app_sb_peeling}, now without integrating over $\bm{\Delta}$. By~\eqref{eq:app_sb_row_split}, $\mathcal{E}_i$ implies $\|\sigma_i\bm{q}_i-\widetilde{\bm{y}}_i^\perp\|_2\leq u$, so that $\bm{q}_i$ lies in a spherical cap of chordal radius $2u/\sigma_i$. Hence, by~\eqref{eq:app_sb_cap_measure},
\begin{align}
  \Pr\Bigl(\Bigl\|\sqrt{\frac{\rho}{M}}\bm{H}_{\mathrm{c}}\rv{X}-\bm{Y}_0\Bigr\|_F\leq u\Bigr)
  &\leq\prod_{i=1}^{K}C_2\min\Bigl\{1,\frac{2u}{\sigma_i}\Bigr\}^{\tau_i} \notag\\
  &\overset{(a)}{\leq}Cu^{2KT}\prod_{i=1}^{K}\min\Bigl\{1,\frac{1}{\sigma_i}\Bigr\}^{\tau_i} \notag\\
  &\overset{(b)}{\leq}Cu^{2KT}\rho^{-\mathcal{I}_s(\bm{\alpha}^+)},
  \label{eq:app_sb_strict}
\end{align}
where (a) uses $u\geq 1$ and $\sum_{i=1}^{K}\tau_i\leq 2KT$, with $C$ enlarged if necessary, and (b) follows from the same argument as steps (c) and (d) in~\eqref{eq:app_sb_assembled}, noting that $(1-s-\alpha_i^+)^+=0$ because $s\geq 1$ and $\alpha_i^+\geq 0$. This completes the proof of Lemma~\ref{lem:small_ball_probability}.
\end{IEEEproof}

\section*{Note on Concurrent Work}
The concurrent and independent work~\cite{Du2026SDMT}, which partially overlaps with our results, appeared on arXiv on December~18, 2026. On the same day, we submitted the first version of this paper to arXiv (arXiv:2612.30676v1).

\section*{Acknowledgment}
Lemma~\ref{lem:mutual_information_upper_bound}, which is used to prove the upper bound in Theorem~\ref{thm:optimal_dmst}, was obtained with the aid of suggestions from Gemini~4 Argon (Google). Claude Opus~5.6 (Anthropic) was used to polish the language of the article and to formally verify its main theoretical results in Lean~4, excluding Section~\ref{sec:discussion}. The authors take full responsibility for the content of the article.

\end{document}